\pdfoutput=1
\documentclass[11pt]{article}
\usepackage[letterpaper,margin=1in]{geometry}
\usepackage{amsmath, amssymb, amsthm}
\usepackage[dvipsnames]{xcolor}
\usepackage{placeins}
\usepackage{booktabs, array, float}
\usepackage{tikz}
\usetikzlibrary{arrows.meta, positioning, shapes.misc, calc, decorations.pathreplacing}
\usepackage{forest}
\usepackage{algorithm}
\usepackage{algpseudocode}
\usepackage{thmtools, thm-restate}
\makeatletter
\@ifundefined{newcounteralias}{}{%
  \renewcommand\thmt@autorefsetup{%
    \@xa\def\csname\thmt@envname autorefname\@xa\endcsname\@xa{\thmt@thmname}%
  }%
}
\makeatother
\usepackage{hyperref}
\usepackage{cleveref}
\theoremstyle{plain}
\newtheorem{theorem}{Theorem}[section]
\newtheorem{lemma}[theorem]{Lemma}
\newtheorem{claim}[theorem]{Claim}
\newtheorem{proposition}[theorem]{Proposition}

\newtheorem{observation}[theorem]{Observation}
\newtheorem{fact}[theorem]{Fact}
\theoremstyle{definition}
\newtheorem{definition}[theorem]{Definition}
\newtheorem{example}[theorem]{Example}
\theoremstyle{remark}
\newtheorem{remark}[theorem]{Remark}

\crefname{fact}{Fact}{Facts}
\Crefname{fact}{Fact}{Facts}
\crefname{claim}{Claim}{Claims}
\Crefname{claim}{Claim}{Claims}
\crefname{observation}{Observation}{Observations}
\Crefname{observation}{Observation}{Observations}

\newcommand{\PNOI}{\textsf{PNOI}}
\newcommand{\kPNOI}{$k$-\textsf{PNOI}}

\newcommand{\inst}{\mathcal{I}}            %
\newcommand{\M}{\mathcal{M}}               %
\newcommand{\U}{\mathcal{U}}               %
\newcommand{\hk}{\hat{k}}                  %

\newcommand{\av}{\boldsymbol{\alpha}}      %
\newcommand{\avp}{\boldsymbol{\alpha}'}
\newcommand{\zv}{\mathbf{0}}               %
\DeclareMathOperator{\topop}{top}
\newcommand{\topk}{\topop_k}              %
\DeclareMathOperator{\sortop}{sort}
\newcommand{\sort}{\sortop}            %

\newcommand{\E}{\mathbb{E}}
\newcommand{\OPT}{\mathrm{OPT}}
\newcommand{\Wz}{W}                       %
\newcommand{\MAX}{\mathrm{MAX}}            %
\newcommand{\util}{u}                      %

\newcommand{\R}{\mathbb{R}}
\newcommand{\NN}{\mathbb{N}}
\newcommand{\1}{\mathbf{1}}
\newcommand{\MaxV}{\mathrm{MaxV}}

\tikzset{
  pbox/.style={draw, rounded corners=2pt, minimum width=2.6cm, minimum height=1.5cm,
               align=center, font=\small, fill=gray!7},
  bar/.style={draw, minimum height=0.42cm, inner sep=0pt, font=\footnotesize},
}

\title{\Large Multi-Selection Pandora's Problem with Nonobligatory Inspection:\\ A PTAS and a Structural Separation}
\author{Hedyeh Beyhaghi\thanks{University of Massachusetts Amherst. Email: \texttt{hbeyhaghi@umass.edu}.} \and Tianyang Han\thanks{University of Oxford. Email: \texttt{tianyang.han@cs.ox.ac.uk}.} \and Ahmed Luqman\thanks{University of Massachusetts Amherst. Email: \texttt{aluqman@umass.edu}.}}
\date{}

\begin{document}
\maketitle
\thispagestyle{empty}

\begin{abstract}

Pandora's box problem with nonobligatory inspection is a model of costly search in which a searcher may open boxes at a cost to learn their random values, but may also select a box unopened and receive its expected value. For a single selection, the problem lies in NP and admits a polynomial-time approximation scheme (PTAS). These results are closely tied to a two-phase structure of the optimal policy: it follows only two orders of inspection fixed in advance, switching from the first to the second once an observed value exceeds a threshold, and the box it may select unopened is the same on every realization of the values.

We study the problem in which the searcher selects up to $k$ boxes, for which only constant-factor approximations were known, and give the first PTAS beyond a single selection: for every $k$ and every fixed $\varepsilon > 0$, a policy with expected utility at least a $(1-\varepsilon)$-fraction of the optimum, computable in polynomial time. 
Our algorithm does not use the single-selection structure; in fact, we establish a structural separation between single and multiple selections. We introduce a generalized version of the problem in which at most $\hk$ of the $k$ selected boxes may be selected unopened, and show that the key properties of the single-selection structure fail already for $k = \hk = 2$. In contrast, when at most one box may be selected unopened ($\hk = 1$), we recover a two-phase structure for every $k$, in which the phase-switching threshold depends on the best values observed so far.

\end{abstract}

\newpage
\setcounter{page}{1}

\section{Introduction}\label{sec:intro}

In many decision problems, the value of each available option is uncertain and can be learned only at a cost. A firm may interview a candidate before making a hiring decision, and a student may visit a school before deciding whether to enroll. The foundational model of such search is Pandora's box problem, introduced by Weitzman~\cite{Weitzman79}. In this problem, a searcher is presented with $n$ closed boxes. Box $i$ contains a prize whose value $v_i$ is drawn independently from a known distribution $F_i$, and opening the box costs $c_i$ and reveals $v_i$. The searcher adaptively decides which box to open next and when to stop, and selects the prize of an opened box; its utility is the value of the selected prize minus the total inspection cost. Despite the richness of the space of adaptive policies, Weitzman showed that the optimal policy admits a simple index-based form: compute a reservation value for each box separately, open boxes in decreasing order of reservation value, and stop once the best observed value exceeds the reservation value of every unopened box.

A key assumption in Weitzman's model is that a box must be opened before its prize can be selected. In many settings, however, the searcher may select an option without inspecting it; for instance, a firm may hire a candidate based on their record alone. This motivates Pandora's box problem with nonobligatory inspection (\PNOI), in which the searcher may also claim a box closed, forgoing the inspection cost and receiving the expected value of its prize. Doval~\cite{Doval18} formulated this variant of Weitzman's problem, and the same model was studied independently in other contexts~\cite{GuhaMS08,ChangL09,AttiasKLS17}. The option of claiming a box closed makes the problem substantially more complex. Doval presents an instance with three boxes in which the optimal policy opens one box first, and which of the remaining two it opens next depends on the value found in the first, so that no fixed order of inspection is optimal. Moreover, Fu, Li, and Liu~\cite{FuLL23} showed that computing the optimal policy is NP-hard.

Surprisingly, the optimal policy nevertheless admits a clean structure~\cite{GuhaMS08,BeyhaghiC23,FuLL23}. There is an optimal policy that passes through two phases: in the first, it claims a box closed with positive probability at some later point, and in the second, it never does. The policy switches from the first phase to the second at most once, as soon as the best value observed so far exceeds a threshold that depends only on the set of unopened boxes. In the first phase, the policy ignores this value and acts as if it were $0$, intuitively because the box it may claim closed would replace it; in the second, it follows Weitzman's policy. Each phase follows an order of inspection fixed in advance, and the box claimed closed is the same on every branch of the policy. This structure yields a succinct description of the optimal policy, which places the problem in NP, and it underlies the polynomial-time approximation scheme (PTAS) of~\cite{BeyhaghiC23} and, in part, that of~\cite{FuLL23}. All of these results, however, concern the selection of a single prize.

We study $k$-\PNOI, Pandora's box problem with nonobligatory inspection in which the searcher selects $k$ prizes. This setting arises whenever the searcher fills several positions rather than one, as when a firm hires a team, a school admits a cohort, or a buyer procures several components; each position may be filled by an inspected option or by an uninspected one. With obligatory inspection, selecting $k$ prizes is no harder than selecting one: Weitzman's order remains optimal, and the searcher stops once no unopened box has a reservation value above the $k$-th best observed value~\cite{Singla18,KleinbergWW16}.
 We ask whether the structural results and the algorithms for a single selection extend to $k$-\PNOI.

\subsection{Our contributions}\label{sec:contributions}

We show that the phase-transition structure of the single-selection problem does not carry over to $k$ selections. The natural analogue of the two phases is a sequence of phases indexed by the largest number of boxes, from $k$ down to $0$, that the policy claims closed with positive probability at some later point. In the last phase, the policy claims no box closed and follows the generalization of Weitzman's policy to $k$ selections; as in the single-selection case, it is in this phase whenever the $k$-th best value is large enough. The key properties of the single-selection structure fail for this sequence (\Cref{sec:structure:two}). First, the threshold at which the policy leaves a phase depends not only on the set of unopened boxes but also on the values observed so far. Second, one might expect that a policy that may still claim $j$ boxes closed can ignore the $j$ smallest of the $k$ best observed values, since the boxes it claims closed would replace them, as in the single-selection case. This is not so: there are instances, already for $k = 2$, in which a larger observed value strictly increases the optimal utility while the optimal policy still claims two boxes closed, because the policy claims both boxes closed on one branch and keeps the observed value on another. For a single selection, in contrast, the optimal utility does not depend on the best observed value as long as it is below the threshold. Third, a single new observed value may cause several transitions at once, already for $k = 2$, where the policy may move directly from the phase with two closed claims to the phase with none. Finally, the boxes an optimal policy may claim closed cannot be fixed in advance as a set of $k$ boxes. In the absence of such a structure, it is unclear whether $k$-\PNOI\ belongs to NP.

On the algorithmic side, we show that, despite the absence of the structure present for a single selection, $k$-\PNOI\ admits a PTAS for every $k$.

\begin{restatable}[PTAS for \kPNOI]{theorem}{rsThmPTAS}\label{thm:intro-ptas}\label{thm:ptas}
For every fixed $\varepsilon > 0$, there is an algorithm that, for every $k$, runs in time polynomial in the input size and computes a policy for $k$-\PNOI\ with expected utility at least $(1 - \varepsilon)\,\OPT$.
\end{restatable}

Although the phase-transition structure does not extend to $k$-\PNOI, already for $k = 2$, we show that a generalized version of it does extend when at most one of the $k$ prizes may be claimed closed. More generally, we write $\hk$ for the largest number of prizes that may be claimed closed, so that $k$-\PNOI\ is the case $\hk = k$.

\begin{theorem}[Informal; see \Cref{thm:two-phase}]\label{thm:intro-structure}
In $k$-\PNOI\ with at most one closed claim ($\hk = 1$), there is an optimal policy with the following form. For every set of unopened boxes and every choice of the $k-1$ best values observed so far, there is a threshold. While the $k$-th best value is at most this threshold, the policy acts as if it were $0$: as long as the $k-1$ best values do not change, it opens boxes in an order fixed in advance, and if it reaches the end of the order, it claims a box fixed in advance closed. Once the $k$-th best value exceeds the threshold, the policy follows the generalization of Weitzman's policy to $k$ selections from then on and never claims a box closed. As long as the policy may still claim a box closed, the threshold coincides with the largest value of the $k$-th best value up to which the optimal utility remains unchanged.
\end{theorem}

The last sentence is what fails with two closed claims: there, already for $k = 2$, an optimal policy may still use both closed claims after the best observed value has started to affect the optimal utility.

\subsection{Technical overview}\label{sec:overview}

\paragraph{The PTAS.}  We first describe the algorithm for a bounded number $k$ of selections, and then explain how we obtain a polynomial running time for every $k$. We cast \kPNOI\ as a stochastic dynamic program in the framework of Fu, Li, and Xu~\cite{FuLX18}, as \cite{BeyhaghiC23,FuLL23} did for a single selection.  The state is the sorted tuple of the $k$ largest values secured so far, and the reward at each step is the increase in their sum, minus the inspection cost. The framework requires a state space of constant size, so the values must be discretized. For a single selection, the state is one number, and~\cite{FuLL23} discretize it in two regimes: small values are rounded to a fine grid, and large values are handled through a proxy for the remaining utility. Our main technical step is a generalization of this discretization to the $k$-dimensional state, which must handle two difficulties that do not arise for a single selection. First, the argument that the proxy remains accurate must account for a new value competing with $k$ secured values rather than one. Second, the state can lie in neither regime: some secured values are large while others are still small.

As in~\cite{FuLL23}, we split values at a threshold $\theta$ of order $\OPT/\varepsilon$, which we compute from a $2$-approximation of $\OPT$ whose analysis generalizes the per-box upper bound of~\cite{BeyhaghiK19} to $k$ selections. Small values are rounded down to a fine grid in the instance itself; since only the $k$ values selected at the end matter, this loses $O(k\varepsilon)\OPT$, however often the secured values change along the way.

Large values span too wide a range for a fine grid. Once the smallest secured value is large, an optimal continuation claims no box closed, so the utility still to be collected is that of the generalized Weitzman policy, which has a closed form. Following~\cite{FuLL23}, we approximate this utility by a proxy: the sum, over the unopened boxes, of the expected amount by which the value of the box, capped at its reservation value, exceeds the smallest secured value. We round large values up to a sparse grid of $O(1/\varepsilon)$ points, chosen so that consecutive points differ in the proxy by at most $\varepsilon\OPT$. The rounding applies to the state only, while the reward is computed from the value before rounding.

For this rounding to lose little, the proxy must approximate the remaining utility from both sides. It is an upper bound, since each value that enters the $k$ best displaces a secured value that is at least the smallest one. The main lemma of our analysis is a matching lower bound, up to a factor $1-O(\varepsilon)$. We prove it through a greedy matching: in every realization, the increase in the sum of the $k$ best values equals the sum, over $j = 1, \ldots, k$, of the amount (if positive) by which the $j$-th largest capped value exceeds the $j$-th smallest secured value. Compared with the proxy, this identity exposes two losses. A box whose value exceeds the smallest secured value may never be selected, because $k$ other boxes outrank it; for a single selection, this is the only loss. And a selected box may displace a secured value larger than the smallest one, so it gains less than its excess. We show that both losses are small once the smallest secured value is large, since then few boxes compete with it in expectation.

Finally, consider the \emph{mixed} states, in which some secured values are large but the smallest is still small. Neither the small-value argument nor the proxy applies to them. Our key observation is that in a mixed state, rounding the large values does not change the smallest secured value. Since the reward of a step depends on the state only through this value, rounding the large values costs nothing until all $k$ values are large. With this observation, the total loss stays at $O(k\varepsilon)\OPT$, even though the state may be rounded many times along an execution: in the small regime, only the $k$ values selected at the end matter, and in the large regime, a single bound covers the whole continuation. The resulting state space has size $O(\varepsilon^{-2k})$, which is constant for constant $k$. The exponent in $k$ comes from recording all $k$ secured values in the state, so this dynamic program runs in polynomial time only when $k$ is bounded.

For large $k$, we use a \emph{committing policy}, which decides in advance, for each box, whether it may be selected only after inspection or only without inspection. We observe that the results of~\cite{ChawlaCD25}, combined with a bound of~\cite{Yan11}, give an efficiently computable committing policy whose expected utility is at least $1 - e^{-k}k^k/k! \geq 1 - 1/\sqrt{2\pi k}$ times the optimal utility. Hence, if $k \geq 2/(\pi\varepsilon^2)$, this policy is  a $(1-\varepsilon)$-approximation. Otherwise, we use the approach described above. Since $k$ is then bounded by a function of $\varepsilon$, its running time is polynomial with an exponent that depends only on $\varepsilon$. 

\paragraph{Structure of optimal policies.} We establish a structural separation between single and multiple selections. We identify two properties behind the two-phase structure for a single selection, which together give the fixed orders of inspection and place the problem in NP~\cite{BeyhaghiC23, FuLL23}. The first is \emph{threshold independence}: the threshold at which the policy switches to Weitzman's policy depends only on the unopened boxes. The second is \emph{phase flatness}: within the first phase, that is, below the threshold, the best observed value does not affect the optimal utility. To study these properties for $k$ selections, we define two thresholds for the observed value that competes with the closed claims: the largest value at which the full budget of closed claims is still used, and the largest value up to which this observed value does not affect the optimal utility. Phase flatness amounts to the two thresholds coinciding.

Both properties fail already for $k = \hk = 2$. We give instances in which the first threshold depends on the values already secured, even with the same unopened boxes, and in which the two thresholds differ, because an optimal policy uses both closed claims on one branch and the competing observed value on another. Moreover, a single observed value can skip a phase, and the boxes an optimal policy may claim closed cannot be fixed in advance as a set of $k$ boxes.

With one closed claim, we show that phase flatness holds for every $k$: the two thresholds coincide whenever some optimal policy claims a box closed with the competing observed value set to $0$. This yields a generalization of the two-phase structure in which the threshold, and with it the order of inspection, depends on the $k-1$ best observed values, so threshold independence still fails. The key step compares the problem with the one in which no box may be claimed closed, whose optimal utility has a closed form: the optimal utility is the larger of the optimal utility with the competing observed value set to $0$ and the utility of the generalized Weitzman policy. Compared with $k = 1$~\cite{BeyhaghiC23}, the new difficulty is that a revealed value can enter the $k-1$ best values. The remaining problem then has weakly larger observed values, and its threshold need not match the original one. We handle this by showing that the advantage of claiming a box closed can only shrink as the $k-1$ best values grow, and we prove this jointly with phase flatness, by induction on the number of boxes.

\subsection{Related work}

\paragraph{Nonobligatory inspection with a single selection.} The model was introduced independently in several contexts~\cite{GuhaMS08,ChangL09,AttiasKLS17,Doval18}. For discrete distributions, \cite{GuhaMS08} showed that some optimal policy claims at most one box closed, and that committing policies, which determine in advance for each box whether it may be selected only after inspection or only without inspection, achieve a $0.8$-approximation. Independently, \cite{BeyhaghiK19} showed that committing policies achieve a $(1-1/e)$-approximation, and \cite{BeyhaghiC23} extended the $0.8$ bound to general distributions. The problem is NP-hard~\cite{FuLL23}, admits a PTAS~\cite{BeyhaghiC23,FuLL23}, and its decision version belongs to NP~\cite{BeyhaghiC23,FuLL23}.

\paragraph{Nonobligatory inspection with multiple selections.} The work closest to ours concerns approximation algorithms for selecting several boxes under a matroid constraint, which includes the selection of $k$ boxes as a special case. \cite{ChawlaCHS26} develop a framework for selection with costly information, in which the inspection process of each alternative is an acyclic Markov decision process, and obtain an efficiently computable committing policy with approximation ratio approximately $0.58$ for matroid constraints. \cite{BowersLW26} reduce a related model to ex ante prophet inequalities and obtain an efficient $(1/2-\varepsilon)$-approximation for matroid constraints. \cite{ChawlaCD25} bound the gap between the best committing policy and the optimal policy by the correlation gap of the constraint, which yields a $(1-1/e)$-approximation for matroid constraints.  For the cost-minimization version, \cite{ScullyD24} show that local hedging converts policies for obligatory inspection into policies for nonobligatory inspection, losing a factor of at most $4/3$. These results provide constant-factor approximations through committing or similarly simple policies; in contrast, we show that for the selection of $k$ boxes the optimal utility can be approximated to within a factor of $1-\varepsilon$ for every fixed $\varepsilon > 0$ and every $k$. For $k$ of order $1/\varepsilon^2$ or larger, this already follows from the results of~\cite{ChawlaCD25} combined with a bound of~\cite{Yan11}, as we observe in \Cref{sec:ptas:general}.

\paragraph{Obligatory inspection and approximation schemes.} With obligatory inspection, a direct generalization of Weitzman's policy is optimal for selecting $k$ boxes, and more generally under matroid constraints~\cite{Singla18,KleinbergWW16}; policies for other combinatorial constraints are given in~\cite{Singla18,GuptaJSS19}. Our algorithm builds on the framework of~\cite{FuLX18} for stochastic dynamic programs, which yields PTASs for several stochastic probing problems; efficient approximation schemes for related problems are given in~\cite{Segev021}. For other variants of Pandora's box problem, we refer the reader to the survey~\cite{BeyhaghiC23survey}.

\subsection{Organization}

\Cref{sec:model} defines the model. \Cref{sec:ptas} gives the PTAS, and \Cref{sec:structure} studies the structure of optimal policies, with more than one closed claim and with one. \Cref{sec:open} concludes with open problems. Missing proofs are in the appendix.
\section{Model and Preliminaries}\label{sec:model}

\subsection{The model}\label{sec:model:model}

An instance $\inst$ of the problem consists of a set $\M = [n]$ of boxes. Box $i$ has an inspection cost $c_i \ge 0$ and contains a prize whose value $v_i \ge 0$ is drawn from a known distribution $F_i$, independently across boxes. The searcher sequentially decides whether to stop and, if not, which box to open next; opening box $i$ costs $c_i$ and reveals $v_i$. When it stops, the searcher selects up to $k$ boxes, each of which may be opened or unopened. Selecting a box that has not been opened is called \emph{claiming} it \emph{closed}, and at most $\hk \le k$ boxes may be claimed closed. Each $F_i$ is given explicitly, with finite support.

We use $\mathbb{I}_i$ as an indicator for box $i$ being opened and $\mathbb{A}_i$ as an indicator for box $i$ being selected, so that $\sum_i \mathbb{A}_i \le k$ and $\sum_i \mathbb{A}_i (1 - \mathbb{I}_i) \le \hk$. The utility of the searcher is the total value of the selected boxes minus the total inspection cost,
\[
\util = \sum_{i \in \M} \bigl(\mathbb{A}_i v_i - \mathbb{I}_i c_i\bigr).
\]
A box claimed closed contributes $v_i$ to the utility without being observed; since the decision to select it does not depend on $v_i$, it contributes $\E[v_i]$ in expectation. A \emph{policy} $\pi$ specifies the next action, which is to open a box or to stop and select, as a function of the boxes opened and the values observed so far. We write $\util(\pi, \inst)$ for its expected utility and $\OPT(\inst)$ for the largest expected utility of a policy. The problem \kPNOI\ is the case $\hk = k$, in which every selected box may be claimed closed; for $k = 1$ it is \PNOI. We also consider $\hk < k$, in particular $\hk = 1$, in \Cref{sec:structure}.

\subsection{States and subproblems}\label{sec:model:states}

Throughout, vectors of values are written in nonincreasing order. For a multiset $S$ of reals, $\topk(S)$ denotes the vector of the $k$ largest elements of $S$ together with $k$ zeros, so that its entries are nonnegative, and $\textstyle\sum\topk(S)$ the sum of its entries. For reals $x_1, \ldots, x_k$, $\sort(x_1, \ldots, x_k)$ denotes the vector of the same values in nonincreasing order. For a vector $\av = (\alpha_1, \dots, \alpha_k)$, we write $\av[i:j] = (\alpha_i, \dots, \alpha_j)$, which is empty if $i > j$, $(\av[1:j], x, \dots)$ for concatenation, and $\zv$ for the all-zero vector. Inequalities between vectors of the same length hold coordinatewise.

When the searcher stops, it is optimal to select the boxes with the $k$ largest values among the observed values and the means of the unopened boxes, with at most $\hk$ of the latter. It is convenient to treat each closed claim as a separate action, taken before stopping, that secures the mean of the box and uses one unit of the budget; since a closed claim reveals no information, this does not change the problem. Only the $k$ largest values secured so far can be selected, so we describe the situation at any point by a \emph{state} $(\U, \av, \hk)$, where $\U$ is the set of boxes that are neither opened nor claimed closed, $\av = (\alpha_1 \ge \dots \ge \alpha_k)$ is the vector of the $k$ best values secured so far, and $\hk$ is the number of closed claims still permitted. We refer to the entries of $\av$ as observed values; when they are given at the start of a subproblem rather than revealed by opening a box, we also call them outside options, and use the two terms interchangeably. Opening box $i \in \U$ leads to the state $(\U \setminus \{i\}, \topk(\av \cup \{v_i\}), \hk)$, claiming box $i$ closed leads to $(\U \setminus \{i\}, \topk(\av \cup \{\E[v_i]\}), \hk - 1)$, and stopping yields $\sum_{j=1}^k \alpha_j$, since costs paid when opening boxes are already accounted for. We write $\mathbf{P}(\U, \av, \hk)$ for the problem that starts at state $(\U, \av, \hk)$ and $\OPT(\U, \av, \hk)$ for its optimal expected utility, omitting $\hk$ when it is clear from the context; the original problem is $\mathbf{P}(\M, \zv, \hk)$.

\subsection{Selecting \texorpdfstring{$k$}{k} prizes with obligatory inspection}\label{sec:model:weitzman}

When no box may be claimed closed ($\hk = 0$), the problem is Pandora's box problem with $k$ selections. The \emph{reservation value} $\sigma_i$ of box $i$ is the solution of $\E[(v_i - \sigma_i)^+] = c_i$, where $x^+ := \max\{x, 0\}$, and its \emph{capped value} is $\kappa_i := \min\{v_i, \sigma_i\}$. The \emph{generalized Weitzman policy} opens boxes in nonincreasing order of reservation value and stops as soon as the largest reservation value among the unopened boxes is at most the $k$-th best value $\alpha_k$. We write $\Wz(\U, \av)$ for the optimal expected utility of $\mathbf{P}(\U, \av, 0)$.

\begin{fact}[{\cite[Theorem~1.2]{Singla18}; see also~\cite{KleinbergWW16}}]\label{fact:weitzman}
The generalized Weitzman policy is optimal for $\mathbf{P}(\U, \av, 0)$, and $\Wz(\U, \av) = \E\bigl[\sum_{j=1}^k \beta_j\bigr]$, where $\boldsymbol{\beta} = \topk\bigl(\av \cup \{\kappa_i\}_{i \in \U}\bigr)$.
\end{fact}

Thus, with obligatory inspection, the optimal utility equals the expected sum of the $k$ largest capped values and observed values, as if the capped values were observed at no cost. Since every policy that claims no box closed is feasible for any $\hk$, we have $\OPT(\U, \av, \hk) \ge \Wz(\U, \av)$.

\section{A PTAS for \texorpdfstring{\kPNOI}{k-PNOI}}\label{sec:ptas}

In this section we prove our first main result. 

\rsThmPTAS*

\Cref{sec:ptas:ssdp} casts \kPNOI\ as a stochastic dynamic program in the framework of Fu, Li, and Xu~\cite{FuLX18}, and verifies three of the four conditions under which the framework gives a PTAS. The fourth, that the state space has constant size, requires a discretization. \Cref{sec:ptas:tools} prepares it without rounding anything: it fixes the threshold $\theta$ between small and large values, and introduces a proxy $\Phi$ for the utility still to be collected once all $k$ entries are large. \Cref{sec:ptas:disc} defines the discretization, which rounds small values down in the instance and large values up in the state only. \Cref{sec:ptas:analysis} shows that the discretized program satisfies all four conditions, and that a near-optimal policy for it achieves expected utility at least $(1 - O(k\varepsilon))\OPT$ on the original instance. This gives a PTAS whenever $k$ is bounded by a function of $\varepsilon$.
\Cref{sec:ptas:general} handles larger $k$ with a committing policy, which is a $(1-\varepsilon)$-approximation in that range. \Cref{sec:ptas:proof} combines the two cases to prove \Cref{thm:ptas}. Proofs of results stated without proof, and full proofs of results given with a sketch, are in \Cref{app:ptas}; the appendix follows the subsections of this section.

\subsection{Casting \texorpdfstring{\kPNOI}{k-PNOI} as a stochastic dynamic program}\label{sec:ptas:ssdp}

We use the framework of Fu, Li, and Xu~\cite{FuLX18} for stochastic sequential decision problems. A stochastic dynamic program (SSDP) is specified by a tuple $(\mathcal{V}, \mathcal{A}, f, g, h, T)$. The process has a state $I_t \in \mathcal{V}$ at each step $t = 1, \ldots, T$, starting from a given initial state $I_1 = I_0$. At step $t$, the policy chooses an action $a_t$ from the set $\mathcal{A}_t \subseteq \mathcal{A}$ of actions still available, and each action can be taken at most once. The action yields a marginal reward $g(I_t, a_t)$ and moves the state to $I_{t+1} = f(I_t, a_t)$; both may be random, with distributions that depend only on $I_t$ and $a_t$. After step $T$, the policy collects the terminal reward $h(I_{T+1})$. A policy chooses each action as a function of the history so far, and the goal is to maximize the expected total reward $\E\bigl[\sum_{t=1}^{T} g(I_t, a_t) + h(I_{T+1})\bigr]$.

\paragraph{\kPNOI\ as an SSDP.} We now cast \kPNOI\ as an SSDP, generalizing the formulation of~\cite{FuLL23} for a single selection; \Cref{tab:ssdp-mapping} lists each component. The state is the vector $\av$ of the $k$ best values secured so far, starting from $I_0 = \zv$. For each box $i$ there are two actions, opening it ($a^0_i$) and claiming it closed ($a^1_i$), and at most one of them may be taken: taking either removes the other from the set of available actions, a constraint the framework allows~\cite[\S1.2.2]{FuLX18}. There is also an action $\mathrm{end}$ that leaves the state unchanged. Since only the $k$ largest values secured so far can be selected, a newly secured value, $v_i$ when box $i$ is opened or $\E[v_i]$ when it is claimed closed, enters the state only if it exceeds the floor $\alpha_k$, replacing it. The marginal reward of an action is the resulting increase in the sum of the entries, minus the inspection cost if a box is opened.

\begin{table}[ht]
\centering
\caption{The dynamic program for \kPNOI\ in the framework of~\cite{FuLX18}.}\label{tab:ssdp-mapping}
\renewcommand{\arraystretch}{1.4}
\begin{tabular}{l p{0.65\textwidth}}
\toprule
\textbf{FLX framework object} & \textbf{Instantiation for \kPNOI} \\
\midrule
$\mathcal{V}$ (state space) &
  Sorted $k$-tuples $\av = (\alpha_1 \geq \cdots \geq \alpha_k)$ with
  $\alpha_j \in \R_{\geq 0}$, partially ordered componentwise. \\
$I_1 = I_0$ (initial state) &
  $\mathbf{0} = (0, 0, \ldots, 0)$. \\
$\mathcal{A}$ (action set) &
  For each box $i$: $a^0_i$ (open) and $a^1_i$ (claim closed), plus $\mathrm{end}$. Each
  box may appear in at most one action. \\
$f(I_t, a_t)$ (transition) &
  $f(\av, a^0_i) = \sort(\alpha_1, \ldots, \alpha_{k-1}, \max\{\alpha_k, v_i\})$ with
  $v_i \sim F_i$; $f(\av, a^1_i) = \sort(\alpha_1, \ldots, \alpha_{k-1},
  \max\{\alpha_k, \E[v_i]\})$; $f(\av, \mathrm{end}) = \av$. \\
$g(I_t, a_t)$ (marginal reward) &
  $g(\av, a^0_i) = \max\{\alpha_k, v_i\} - \alpha_k - c_i$;
  $g(\av, a^1_i) = (\E[v_i] - \alpha_k)^+$;
  $g(\av, \mathrm{end}) = 0$. \\
$h(I_{T+1})$ (terminal reward) &
  $h \equiv 0$. (All reward is collected through marginal rewards.) \\
$T$ (horizon) &
  $T = |\mathcal{M}| = n$. Each box accounts for at most one non-trivial action;
  if the policy terminates earlier, remaining rounds are padded by $\mathrm{end}$,
  which has $f(\av, \mathrm{end}) = \av$ and $g(\av, \mathrm{end}) = 0$. \\
\bottomrule
\end{tabular}
\end{table}

\begin{claim}[Telescoping]\label{cl:telescope}
For any policy, $\sum_{t=1}^T g(I_t, a_t) = \sum_{j=1}^k \alpha_j^{\mathrm{final}} - \sum_{i\,:\,\mathbb I_i = 1} c_i$, where $\av^{\mathrm{final}} = I_{T+1}$ is the final state. In expectation, this is the expected utility of the policy.
\end{claim}
\begin{proof}
By \Cref{tab:ssdp-mapping}, apart from the inspection cost of an opened box, the marginal reward $g(I_t, a_t)$ is the increase in the sum of the entries from $I_t$ to $I_{t+1}$. Summing over $t$, the increases telescope to the sum of the entries of $I_{T+1} = \av^{\mathrm{final}}$ minus that of $I_1 = \zv$, and the costs add up to $\sum_{i : \mathbb{I}_i = 1} c_i$. The entries of $\av^{\mathrm{final}}$ are the $k$ largest values secured, which are the values selected. A box claimed closed enters $\E[v_i]$ in the state while contributing $v_i$ to the utility; since the decision to claim it does not depend on $v_i$, its expected contribution to the utility is $\E[v_i]$. Whether the box is among the $k$ selected values is also determined without $v_i$, by how $\E[v_i]$ ranks against the other entered values. Hence the expected total reward equals the expected utility.

\end{proof}

\paragraph{Decision trees.}
Recall that a policy chooses its next action as a function of the boxes opened and the values observed so far. A deterministic policy $\pi$ is described by a decision tree $\mathcal{T}$: each internal node $u$ is labeled with an action $a_u$, and upon an open action the process branches on the revealed value.

The \emph{value function} $\mathrm{DP}_t : \mathcal{V} \times 2^{\mathcal{A}} \to \R$ gives the expected total reward of the optimal policy from time $t$ onward, given that the current state is $I_t$ and the set of remaining available actions is $\mathcal{A}_t$; the maximization below is over actions taken at time $t$, and the expectation is over the randomness in $f$ and $g$. Formally, $\mathrm{DP}$ is defined by Bellman's equation:
\[
  \mathrm{DP}_{T+1}(I_{T+1}, \varnothing) \;=\; h(I_{T+1}) \;\equiv\; 0,
\]
\[
  \mathrm{DP}_t(I_t, \mathcal{A}_t) \;=\; \max_{a_t \in \mathcal{A}_t}\, \E\!\left[
    \mathrm{DP}_{t+1}\bigl(f(I_t, a_t),\, \mathcal{A}_t \setminus \{a_t\}\bigr) + g(I_t, a_t)
  \right], \quad t = 1, \ldots, T.
\]

We define the two scalar quantities used in the main theorem of \cite{FuLX18}. Let
$\OPT := \mathrm{DP}_1(I_0, \mathcal{A})$ denote the expected total reward of the optimal policy
from the true initial state $I_0 = \mathbf{0}$ with all actions available, and let
$\MAX := \max_{I \in \mathcal{V}} \mathrm{DP}_1(I, \mathcal{A})$ denote the expected total reward
of the optimal policy when the starting state may be chosen arbitrarily from $\mathcal{V}$.
Note that $\MAX \geq \OPT$, since $\mathbf{0} \in \mathcal{V}$ is one of the candidates in
the maximization defining $\MAX$. By \Cref{cl:telescope}, $\OPT$ is the optimal expected utility $\OPT(\inst)$ of \Cref{sec:model:model}, so the two definitions agree.

The guarantee of \cite{FuLX18} applies to SSDP instances satisfying the following conditions.

\begin{definition}[FLX conditions]\label{def:flx-conditions}
An SSDP instance $(\mathcal{V}, \mathcal{A}, f, g, h, T)$ satisfies:
\emph{(C1)} the state space has constant size, $|\mathcal{V}| = O(1)$;
\emph{(C2)} the transition is state-monotone, i.e., $f(I_t, a_t) \geq I_t$ almost surely;
\emph{(C3)} the terminal reward is nonnegative, $h : \mathcal{V} \to \R_{\geq 0}$, and
there is an optimal policy along whose trajectory every action has nonnegative expected
marginal reward, $\E[g(I_t, a_t)] \geq 0$;
\emph{(C4)} $\MAX = O(\OPT)$.
\end{definition}

Conditions (C1)--(C3) are the three parts of \cite[Assumption~1]{FuLX18}. That
assumption writes $\mathcal{V} = \{0, 1, \ldots, |\mathcal{V}|-1\}$, ordered as integers. Our states are $k$-tuples ordered componentwise, but numbering them according to any total order that extends the componentwise order puts them in this form, and preserves (C2). The guarantee of \cite{FuLX18} loses an additive $O(\varepsilon)\MAX$; Condition (C4) makes this loss $O(\varepsilon)\OPT$, so that the policy obtains at least $(1 - O(\varepsilon))\OPT$.

\begin{fact}[{\cite[Theorem~1]{FuLX18}}]\label{fact:flx}
For every fixed $\varepsilon > 0$, if an instance satisfies Conditions (C1)--(C4), there is a polynomial-time algorithm that computes a policy with expected total reward at least $\OPT - O(\varepsilon)\MAX$.
\end{fact}

We show that Conditions (C2)--(C4) hold for our SSDP. We first record a property of the marginal reward that is used in verifying (C3) and (C4).

\begin{lemma}[Monotonicity of $g$]\label{lem:g-monotone}
For every action $a$ and every pair of states $\av, \av'$ with $\alpha_k \leq \alpha'_k$,
\[
  0 \;\leq\; g(\av, a) - g(\av', a) \;\leq\; \alpha'_k - \alpha_k .
\]
In particular $g$ depends on the state only through $\alpha_k$, and $g$ is non-increasing in
the partial order on $\mathcal{V}$.
\end{lemma}

\begin{proof}
Each reward formula in \Cref{tab:ssdp-mapping} depends on the state only through
$\alpha_k$. The open-action reward is $g(\av, a^0_i) = (v_i - \alpha_k)^+ - c_i$, the closed-claim reward is $g(\av, a^1_i) = (\E[v_i] - \alpha_k)^+$, and the $\mathrm{end}$ reward is $0$. Each of these is non-increasing in $\alpha_k$ and changes by at most the change in $\alpha_k$, which gives the displayed bounds. The last claim follows because $\av \leq \av'$ componentwise implies $\alpha_k \leq \alpha'_k$.
\end{proof}

The proofs are in the appendix: (C2) is immediate from the form of the transition, and (C3) and (C4) follow from \Cref{lem:g-monotone}.

\begin{restatable}[Condition (C2): state monotonicity]{lemma}{rsLemCondtwo}\label{lem:cond2}
Condition (C2) of \Cref{def:flx-conditions} holds: the transition function satisfies $f(I_t, a_t) \ge I_t$.
\end{restatable}

\begin{restatable}[Condition (C3): no negative-expected-reward actions]{lemma}{rsLemNonneg}\label{lem:nonneg}
Condition (C3) of \Cref{def:flx-conditions} holds: the terminal reward is $h \equiv 0$, and there exists an optimal policy for \kPNOI\ that never takes an action $a$ with
$\E[g(\av, a)] < 0$ at any state $\av$ it reaches.
\end{restatable}

\begin{restatable}[Condition (C4)]{lemma}{rsLemMAXEqualsOPT}\label{lem:MAX-equals-OPT}
Condition (C4) of \Cref{def:flx-conditions} holds: $\MAX = \OPT$.
\end{restatable}

If every value $v_i$ and every mean $\E[v_i]$ takes one of $O(1)$ values, then so does every entry of the state, and for constant $k$ the state space has constant size, so (C1) holds and \Cref{fact:flx} gives a PTAS directly. In general the values are arbitrary, so the rest of this section replaces the instance by a discretized one whose states take $O(1)$ values, losing only $O(\varepsilon)\OPT$.

\subsection{Thresholds, regimes, and the proxy \texorpdfstring{$\Phi$}{Phi}}\label{sec:ptas:tools}

This subsection sets up what is needed for state discretization, without rounding anything yet: an estimate of $\OPT$, which fixes the threshold $\theta$ between small and large values; the three regimes a state can be in, according to how many of its entries are large; and, in the regime where all $k$ entries are large, a proxy $\Phi$ for the utility still to be collected, which approximates an optimal continuation within $O(\varepsilon)$ from both sides.

We first estimate $\OPT$ within a factor of $2$ in polynomial time, by comparing $\OPT$ with two policies whose expected utilities are easy to compute. The proof uses an upper bound on the expected utility of any policy, which generalizes the per-box bound of~\cite{BeyhaghiK19} to $k$ selections. We state and prove it in \Cref{app:ptas:small}.

\begin{restatable}[Constant-factor approximation, $k$-PNOI]{lemma}{rsLemConstantFactor}\label{lem:constant-factor}
Let $W(\M,\zv)$ be the expected utility of the generalized Weitzman policy (\Cref{sec:model:weitzman}), and let $\OPT_C$ be that of the policy that selects the $k$ boxes with the largest $\E[v_i]$ without inspecting any box. Then $\OPT \leq W(\M,\zv) + \OPT_C \leq 2\OPT$. In particular, the better of the two policies, the one attaining $\max\{W(\M,\zv), \OPT_C\}$, is a $2$-approximation. Both quantities are computable in polynomial time.
\end{restatable}

Let $\widehat{\OPT} = W(\M,\zv) + \OPT_C$, computed in polynomial time. By
\Cref{lem:constant-factor}, $\OPT \le \widehat{\OPT} \le 2\OPT$. Fix
\[
  \theta \;=\; \widehat{\OPT} / \varepsilon, \qquad
  \text{so } \theta \in [\OPT / \varepsilon,\; 2\OPT / \varepsilon].
\]
We define values below $\theta$ as \emph{small}, and values at or above $\theta$ as \emph{large}, as in~\cite{FuLL23}.

A state may hold both small and large entries. We call a state \emph{fully small} if all its entries are small, \emph{fully large} if all its entries are large, equivalently $\alpha_k \geq \theta$, and \emph{mixed} otherwise. Since entries never decrease (\Cref{lem:cond2}), neither does the number of large entries: an execution starts in a fully small state, may pass through mixed states, and once fully large it stays fully large.

In the fully large regime, the optimal continuation has a simple form.

\begin{restatable}[Optimal Behavior in the Large-Value Regime]{lemma}{rsLemLargeRegime}\label{lem:large-regime-behavior}
For any state $\av$ with $\alpha_k \ge \theta$, there is an optimal continuation that never claims a box closed and opens box $i$ only if $\sigma_i \ge \alpha_k$. In particular, the generalized Weitzman policy is an optimal continuation.
\end{restatable}

By \Cref{lem:large-regime-behavior} and \Cref{fact:weitzman}, the utility still to be collected from a fully large state has a closed form, in which the inspection costs are accounted for in expectation by capping each value at its reservation value:

\begin{definition}[Weitzman continuation gain in the large regime]\label{def:W}
For a state $\av$ with $\alpha_k \geq \theta$ and a set $\U$ of remaining boxes,
\[
  G^{\mathrm{W}}(\U, \av) \;:=\; \E\!\left[\sum_{j=1}^{k} \widetilde\alpha_j\right] \;-\; \sum_{j=1}^{k} \alpha_j,
  \qquad \text{where } \widetilde\av = \topk\bigl(\av \cup \{\kappa_i\}_{i \in \U}\bigr).
\]
\end{definition}

\begin{restatable}[Remaining utility in the large regime]{lemma}{rsLemRemainingUtility}\label{lem:remaining-utility}
For every state $\av$ with $\alpha_k \geq \theta$ and every set $\U$ of remaining boxes, the largest expected total reward of a continuation from $\av$ using the actions on $\U$ equals $G^{\mathrm{W}}(\U, \av)$.
\end{restatable}

Rounding large values is the main difficulty of the discretization, and $G^{\mathrm{W}}$ does not make it easy: it depends on all $k$ entries of the state, through how the capped values compare with each of them. We therefore approximate it, following~\cite{FuLL23}, by a proxy $\Phi$ that depends on the state only through its floor, and is additive over the remaining boxes.

\begin{definition}[The proxy function $\Phi$]\label{def:F}
For a state $\av$ with $\alpha_k \geq \theta$ and a set $\U$ of remaining boxes, $\Phi(\U, \av)$ is the sum, over the boxes in $\U$, of the expected excess of the capped value over the floor $\alpha_k$:
\[
  \Phi(\U, \av) \;:=\; \sum_{i \in \U} \E\!\left[(\kappa_i - \alpha_k)^+\right].
\]
\end{definition}

\begin{remark}[Properties of $\Phi$]
$\Phi$ is additive over $\U$ and depends on $\av$ only through $\alpha_k$, hence \emph{independent
of inspection order} and of the larger components of $\av$.
\end{remark}

We now show that $\Phi$ approximates $G^{\mathrm{W}}$ from both sides throughout the fully large regime:
\[
  (1 - O(\varepsilon)) \cdot \Phi(\U, \av) \;\leq\; G^{\mathrm{W}}(\U, \av) \;\leq\; \Phi(\U, \av).
\]
In the special case $k = 1$, $\Phi$, $G^{\mathrm{W}}$ and these bounds reduce to those of~\cite{FuLL23}. The two directions are proved by different means. The upper bound is deterministic: each capped value that enters the top $k$ displaces an entry that is at least the floor, so it adds at most its excess over the floor. The lower bound is subtler. The shortfall from $\Phi$ has two sources: excesses that are never collected because $k$ other boxes outrank them (\emph{overflow}), and collected excesses that are reduced by the gap between the displaced entry and the floor (\emph{chain}); only the overflow arises when $k = 1$. Neither is small in every realization, since many boxes may compete for the top $k$ entries. What makes both small is that, above a floor of at least $\theta \geq \OPT/\varepsilon$, few boxes compete in expectation, and a single tail bound on the number of competing boxes controls both.

\begin{proposition}[Upper bound: $G^{\mathrm{W}} \leq \Phi$]\label{prop:F-upper}
For any set $\U$ of remaining boxes and any state $\av$ with $\alpha_k \geq \theta$, $G^{\mathrm{W}}(\U, \av) \leq \Phi(\U, \av)$.
\end{proposition}

\begin{proof}
Fix a realization of the capped values, and let $S \subseteq \U$ be the set of boxes whose capped values are entries of $\widetilde\av$. Each entry of $\widetilde\av$ that is a capped value replaces an entry of $\av$, which is at least $\alpha_k$. So $\widetilde\av$ consists of the $\kappa_i$ for $i \in S$, together with all but $|S|$ entries of $\av$, and each of the $|S|$ entries left out is at least $\alpha_k$. Hence
\[
  G^{\mathrm{W}}(\U, \av) \;=\; \E\Bigl[\sum_{j=1}^k \widetilde\alpha_j - \sum_{j=1}^k \alpha_j\Bigr]
  \;\leq\; \E\Bigl[\sum_{i \in S} (\kappa_i - \alpha_k)\Bigr]
  \;\leq\; \sum_{i \in \U} \E\bigl[(\kappa_i - \alpha_k)^+\bigr] \;=\; \Phi(\U, \av).
\]
The first inequality subtracts $\alpha_k$ for each entry left out, and the second holds because each term is at most its positive part and the added terms for $i \notin S$ are nonnegative.
\end{proof}

For $k = 1$, the state is a single value $\alpha_1$, and the gain is determined by the largest capped value alone: $\sum_j \widetilde\alpha_j - \sum_j \alpha_j = (\max_{i \in \U} \kappa_i - \alpha_1)^+$. For $k > 1$, two effects make the gain harder to account for. First, exceeding the floor is not enough to be among the entries of $\widetilde\av$: the higher entries $\alpha_1, \ldots, \alpha_{k-1}$ act as further thresholds, so a capped value that clears $\alpha_k$ may still be left out of the top $k$ because of other capped values. Second, the capped values that are among the entries of $\widetilde\av$ do not gain their full excess over the floor: as many of the smallest entries of $\av$ are left out, and those may exceed $\alpha_k$. Before proving the lower bound, we record the deterministic identity that accounts for both effects at once.

Formally, fix a
state $\av$ and reals $\{\kappa_i\}_{i \in \U}$. For each $i \in \U$ let
$Y_i := (\kappa_i - \alpha_k)^+$ be the \emph{capped excess}, and for $j = 1, \ldots, k$ let
$\delta_j := \alpha_{k-j+1} - \alpha_k$ be the \emph{entry offset}, so that $\delta_1 = 0$ and
$\delta_j$ is non-decreasing in $j$. Write $Y_{(1)} \geq Y_{(2)} \geq \cdots$ for the
decreasing order statistics of $\{Y_i\}_{i \in \U}$, padded with zeros. The identity pairs the excesses with the offsets in opposite orders, the largest excess with the smallest offset, and sums the positive parts of the differences.

\begin{lemma}[Greedy matching of excesses against entry offsets]\label{lem:greedy-match}
With $Y_i$, $\delta_j$ and $Y_{(1)} \geq Y_{(2)} \geq \cdots$ as above, let
$\widetilde\alpha_1 \geq \cdots \geq \widetilde\alpha_k$ be the $k$ largest elements of
$\av \cup \{\kappa_i\}_{i \in \U}$. Then
\[
  \sum_{j=1}^k \widetilde\alpha_j \;-\; \sum_{j=1}^k \alpha_j
  \;=\; \sum_{j=1}^k \bigl(Y_{(j)} - \delta_j\bigr)^{+}.
\]
Moreover $Y_{(j)} - \delta_j$ is non-increasing in $j$, so the positive terms form a prefix
$j = 1, \ldots, J$, where $J := \max\{j \leq k : Y_{(j)} > \delta_j\}$, and $J := 0$ if there is no such $j$.
\end{lemma}

\begin{proof}
The top-$k$ multiset of $\av \cup \{\kappa_i\}_{i \in \U}$ is described by greedy matching: pair the $j$-th largest excess with the $j$-th smallest offset. To see why, let $J$ be the number of capped values among the entries of $\widetilde\av$. These are the $J$ largest capped values, and they replace the $J$ smallest entries of $\av$. So every capped value in $\widetilde\av$ is at least every entry of $\av$ it replaces, and every entry of $\av$ that remains is at least every capped value not in $\widetilde\av$. Hence the $j$-th largest capped value is in $\widetilde\av$ exactly when it exceeds the $j$-th smallest entry of $\av$, which is $\alpha_{k-j+1}$, that is, when $Y_{(j)} > \delta_j$. In that case the pair contributes $Y_{(j)} - \delta_j$; otherwise it contributes nothing. Summing over $j$ gives the identity. For the last claim,
$Y_{(j)}$ is non-increasing and $\delta_j$ is non-decreasing in $j$, so their difference is
non-increasing and changes sign at most once.
\end{proof}

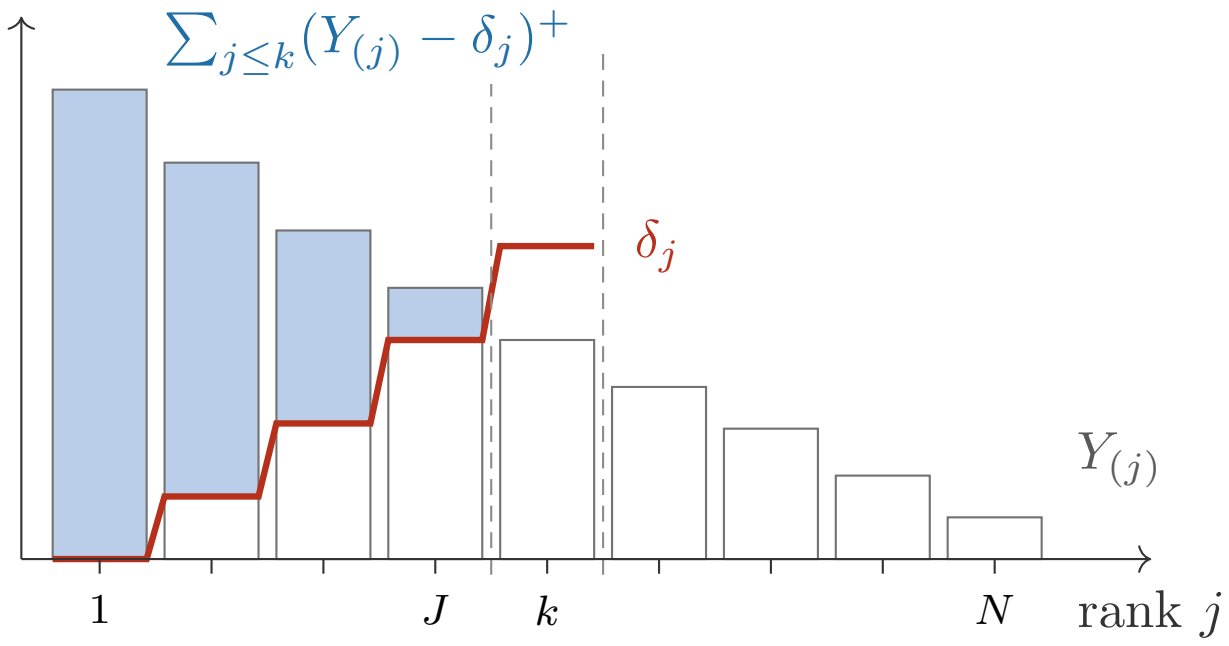
\begin{figure}[htbp]
\centering
\begin{tikzpicture}[x=0.74cm,y=0.345cm]
  \def\Yd{1/9.0,2/7.6,3/6.3,4/5.2,5/4.2,6/3.3,7/2.5,8/1.6,9/0.8}
  \foreach \j/\y/\d in {1/9.0/0,2/7.6/1.2,3/6.3/2.6,4/5.2/4.2}
    \fill[RoyalBlue!25] (\j-0.42,\d) rectangle (\j+0.42,\y);
  \foreach \j/\y in \Yd \draw[black!55] (\j-0.42,0) rectangle (\j+0.42,\y);
  \draw[very thick,BrickRed]
    (0.58,0)--(1.42,0)--(1.58,1.2)--(2.42,1.2)--(2.58,2.6)--(3.42,2.6)
    --(3.58,4.2)--(4.42,4.2)--(4.58,6.0)--(5.42,6.0);
  \draw[densely dashed,black!45] (4.5,-0.3)--(4.5,9.8);
  \draw[densely dashed,black!45] (5.5,-0.3)--(5.5,9.8);
  \draw[->,black!80] (0.3,0)--(10.4,0) node[below=2pt]{\small rank $j$};
  \draw[->,black!80] (0.3,0)--(0.3,10.4);
  \foreach \j in {1,2,3,4,5,6,7,8,9} \draw[black!80] (\j,0)--(\j,-0.28);
  \node[below] at (1,-0.3){\scriptsize$1$};
  \node[below] at (4,-0.3){\scriptsize$J$};
  \node[below] at (5,-0.3){\scriptsize$k$};
  \node[below] at (9,-0.3){\scriptsize$N$};
  \node[black!65,anchor=west] at (9.55,1.9){\small$Y_{(j)}$};
  \node[BrickRed,anchor=west] at (5.6,6.0){\small$\delta_j$};
  \node[RoyalBlue!80!black,fill=white,inner sep=1.5pt] at (3.4,9.9){\small$\sum_{j\le k}(Y_{(j)}-\delta_j)^+$};
\end{tikzpicture}
\caption{The capped excesses $Y_{(1)}\geq\cdots\geq Y_{(N)}$ of the $N$ boxes whose capped value exceeds the floor, drawn as bars, and the entry offsets $0=\delta_1\leq\cdots\leq\delta_k$, drawn as a step line. The $j$-th largest excess contributes only the part of its bar above $\delta_j$. The shaded region therefore has area $\sum_{j\le k}(Y_{(j)}-\delta_j)^+$, which is the increase in the sum of the entries, and $G^{\mathrm{W}}$ is its expectation. Since the excesses decrease and the offsets increase, only the first $J$ bars contribute.}

\label{fig:greedy-match}

\end{figure}

\begin{lemma}[Lower bound: $G^{\mathrm{W}} \geq (1 - O(\varepsilon)) \Phi$]\label{lem:F-lower}
Suppose $\alpha_k \geq \theta$. Then
\[
  G^{\mathrm{W}}(\U, \av) \;\geq\; (1 - O(\varepsilon)) \cdot \Phi(\U, \av).
\]
\end{lemma}

\begin{proof}

We bound the gap $\Phi(\U, \av) - G^{\mathrm{W}}(\U, \av)$. By \Cref{lem:greedy-match}, applied to each realization of the capped values, and taking expectations, $G^{\mathrm{W}}(\U, \av) = \E\bigl[\sum_{j=1}^k (Y_{(j)} - \delta_j)^+\bigr]$.

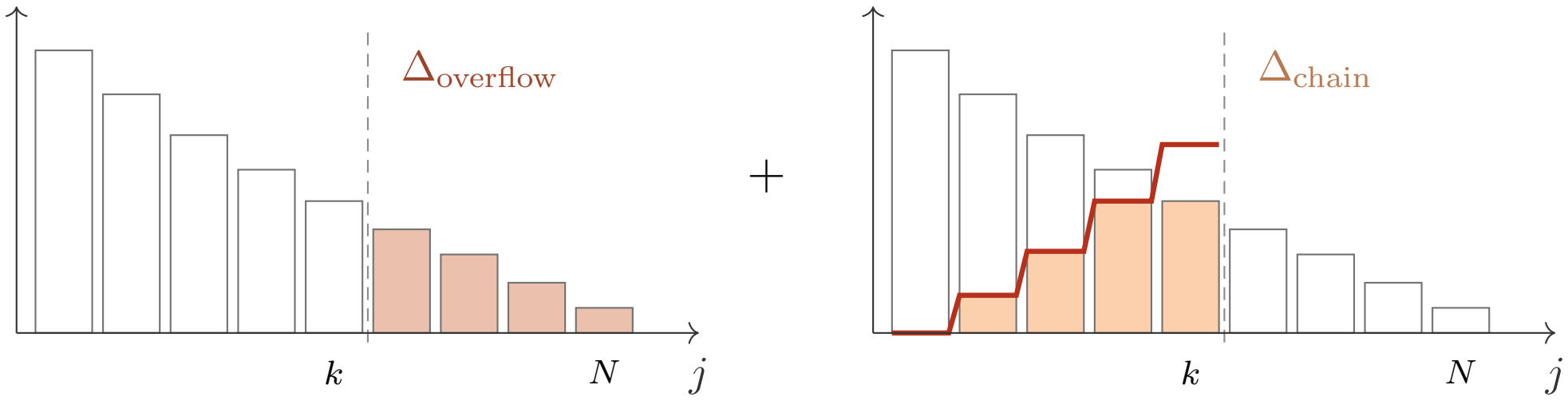
\begin{figure}[htbp]
\centering
\begin{tikzpicture}[x=0.56cm,y=0.26cm]
  \def\Yd{1/9.0,2/7.6,3/6.3,4/5.2,5/4.2,6/3.3,7/2.5,8/1.6,9/0.8}
  \begin{scope}
    \foreach \j/\y in {6/3.3,7/2.5,8/1.6,9/0.8}
      \fill[BrickRed!25] (\j-0.42,0) rectangle (\j+0.42,\y);
    \foreach \j/\y in \Yd \draw[black!55] (\j-0.42,0) rectangle (\j+0.42,\y);
    \draw[densely dashed,black!45] (5.5,-0.3)--(5.5,9.8);
    \draw[->,black!80] (0.3,0)--(10.4,0) node[below=2pt]{\small$j$};
    \draw[->,black!80] (0.3,0)--(0.3,10.4);
    \node[below] at (5,-0.35){\scriptsize$k$};
    \node[below] at (9,-0.35){\scriptsize$N$};
    \node[BrickRed!80!black,anchor=west] at (5.75,8.4){\small$\Delta_{\mathrm{overflow}}$};
    \node[below] at (5.3,-2.3){\small(a) excesses ranked beyond $k$};
  \end{scope}
  \node at (11.4,5){\large$+$};
  \begin{scope}[xshift=7.1cm]
    \foreach \j/\m in {2/1.2,3/2.6,4/4.2,5/4.2}
      \fill[Orange!35] (\j-0.42,0) rectangle (\j+0.42,\m);
    \foreach \j/\y in \Yd \draw[black!55] (\j-0.42,0) rectangle (\j+0.42,\y);
    \draw[very thick,BrickRed]
      (0.58,0)--(1.42,0)--(1.58,1.2)--(2.42,1.2)--(2.58,2.6)--(3.42,2.6)
      --(3.58,4.2)--(4.42,4.2)--(4.58,6.0)--(5.42,6.0);
    \draw[densely dashed,black!45] (5.5,-0.3)--(5.5,9.8);
    \draw[->,black!80] (0.3,0)--(10.4,0) node[below=2pt]{\small$j$};
    \draw[->,black!80] (0.3,0)--(0.3,10.4);
    \node[below] at (5,-0.35){\scriptsize$k$};
    \node[below] at (9,-0.35){\scriptsize$N$};
    \node[Orange!70!black,anchor=west] at (5.75,8.4){\small$\Delta_{\mathrm{chain}}$};
    \node[below] at (5.3,-2.3){\small(b) $\min(Y_{(j)},\delta_j)$ for $j\leq k$};
  \end{scope}
\end{tikzpicture}
\caption{The gap $\Phi-G^{\mathrm{W}}$ is the expected total area of the two shaded regions. (a) The overflow term is the area of the bars beyond the $k$-th; these excesses do not contribute to the increase in the sum. (b) The chain term is, for each of the first $k$ bars, the part of the bar below its entry offset $\delta_j$. Together with the shaded region of \Cref{fig:greedy-match}, these two regions cover the bars exactly, and the expected total area of the bars is $\Phi=\sum_{i}\E[Y_i]$.}

\label{fig:overflow-chain}
\end{figure}

Since $\Phi(\U, \av) = \sum_{i \in \U} \E[Y_i]$ by
definition, subtracting and grouping gives
\begin{align*}
  \Phi(\U, \av) - G^{\mathrm{W}}(\U, \av)
  &\;=\; \E\!\left[\sum_{i \in \U} Y_i - \sum_{j=1}^k (Y_{(j)} - \delta_j)^+\right] \\
  &\;=\; \underbrace{\E\!\left[\sum_{i \in \U} Y_i - \sum_{j=1}^k Y_{(j)}\right]}_{=: \Delta_{\mathrm{overflow}}}
  \;+\; \underbrace{\E\!\left[\sum_{j=1}^k \min(Y_{(j)}, \delta_j)\right]}_{=: \Delta_{\mathrm{chain}}}.
\end{align*}
The overflow term sums the excesses ranked beyond $k$, which contribute to $\Phi$ but not to
$G^{\mathrm{W}}$; the chain term sums, over the top $k$ excesses, the portion absorbed by the entry
offset, using $Y_{(j)} - (Y_{(j)} - \delta_j)^+ = \min(Y_{(j)}, \delta_j)$. Both are
non-negative, and together they account for the full gap. We bound each in turn.

In each realization, only boxes whose capped value exceeds the floor $\alpha_k$ contribute to the sums whose expectations are $\Phi(\U, \av)$ and $G^{\mathrm{W}}(\U, \av)$; we call these boxes \emph{competing}. Since $\kappa_i \leq \sigma_i$, a box with $\sigma_i \leq \alpha_k$ never competes. Let $N := |\{i \in \U : \kappa_i > \alpha_k\}|$ be the number of competing boxes, and for $i \in \U$ let $N_{-i} := |\{l \in \U,\ l \neq i : \kappa_l > \alpha_k\}|$ be the number of competing boxes other than $i$; note $N_{-i} \leq N$. Then $Y_{(j)} > 0$ if and only if $N \geq j$. On the event that $N$ boxes have $\kappa_i > \alpha_k$, each contributes at least $\alpha_k$ to the top-$k$ statistic, so $\E[\sum\topk( \{\kappa_i\}_{i \in \U})] \geq
\alpha_k \cdot \E[\min(k, N)]$. Combining with $\E[\sum\topk( \{\kappa_i\}_{i \in \U})] \le W(\M,\zv) \le \OPT$ (\Cref{fact:weitzman,lem:constant-factor}) and $\alpha_k \geq \theta \geq
\OPT/\varepsilon$,

\begin{equation}\label{eq:compete}
  \E[\min(k, N)] \;\leq\; \OPT / \alpha_k \;\leq\; \varepsilon.
\end{equation}

\begin{claim}[Competition tail bound]\label{cl:markov}
Let $N$ be a nonnegative integer random variable and let $m \in \NN$ satisfy
$\E[\min(m, N)] \leq \varepsilon$. Then $\Pr[N \geq j] \leq \varepsilon/j$ for every
$1 \leq j \leq m$.
\end{claim}

\begin{proof}
For $j \leq m$ we have $\min(m, N) \geq j \cdot \1\{N \geq j\}$ pointwise; taking expectations
and applying Markov's inequality gives
$j \cdot \Pr[N \geq j] \leq \E[\min(m, N)] \leq \varepsilon$.
\end{proof}

By \eqref{eq:compete}, \Cref{cl:markov} applies to $N$ with $m = k$. It also applies to
$N_{-i} \leq N$, since $\E[\min(k, N_{-i})] \leq \E[\min(k,N)] \leq \varepsilon$.

\textit{Chain.} Since $\delta_1 = 0$ and $\min(Y_{(j)}, \delta_j) \leq Y_{(j)}$,
\[
  \Delta_{\mathrm{chain}} \;\leq\; \E\Bigl[\,\sum_{j \geq 2} Y_{(j)}\Bigr].
\]
A capped excess $Y_i$ contributes to this sum only when it is not the largest, which requires some other box to satisfy $\kappa_l \geq \kappa_i > \alpha_k$, that is $N_{-i} \geq 1$. That
event depends only on $\{v_l\}_{l \neq i}$ and is therefore independent of $Y_i$, while $\Pr[N_{-i} \geq 1] \leq \Pr[N \geq 1] \leq \varepsilon$ by \Cref{cl:markov}. Hence
\[
  \Delta_{\mathrm{chain}} \;\leq\; \sum_{i \in \U} \E[Y_i] \cdot \Pr[N_{-i} \geq 1]
  \;\leq\; \varepsilon \cdot \Phi(\U, \av).
\]
This bound holds at the fixed state $\av$ and involves no averaging over the execution; in particular it does not depend on $\alpha_1$, which at an individual reachable state may far
exceed $\OPT$.

\textit{Overflow.} An excess $Y_i$ is left out of the top $k$ only when at least $k$ other
boxes have capped value above $\alpha_k$. That event depends only on the values of those other
boxes, so it is independent of $Y_i$, and it forces $N \geq k$; by \Cref{cl:markov} its
probability is at most $\varepsilon/k$. Each box therefore contributes at most
$\E[Y_i] \cdot \varepsilon/k$ to the overflow, and summing over $i \in \U$,

\[
  \Delta_{\mathrm{overflow}}
  \;\leq\; \frac{\varepsilon}{k} \sum_{i \in \U} \E[Y_i]
  \;=\; \frac{\varepsilon}{k} \cdot \Phi(\U, \av).
\]

Combining the two bounds,
\[
  \Phi(\U, \av) - G^{\mathrm{W}}(\U, \av)
  \;\leq\; \frac{\varepsilon}{k} \cdot \Phi(\U, \av) + \varepsilon \cdot \Phi(\U, \av)
  \;=\; O(\varepsilon) \cdot \Phi(\U, \av),
\]
hence $G^{\mathrm{W}}(\U, \av) \geq (1 - O(\varepsilon)) \Phi(\U, \av)$. Both bounds are multiplicative in $\Phi$, so no additive term in $\OPT$ arises, and the constant does not grow with $k$.
\end{proof}

\begin{restatable}{corollary}{rsCorFBound}\label{cor:F-bound}\label{cl:F-bound}
For any state $\av$ with $\alpha_k \geq \theta$, $\Phi(\M, \av) \leq O(\OPT)$. Specifically,
$\Phi(\M, \av) \leq (1 + O(\varepsilon)) \OPT$ for sufficiently small $\varepsilon$.
\end{restatable}

\subsection{The discretization}\label{sec:ptas:disc}

Our discretization generalizes the rounding of Fu, Li, and Liu~\cite{FuLL23} for a single selection, and treats small and large values differently. Small values are rounded down in the instance itself, so that both the transition and the marginal reward use the rounded value. Small values are bounded by $\theta$, so an additive grid with $O(1/\varepsilon^2)$ levels suffices. Large values are unbounded, and their grid is instead chosen through $\Phi$. They are rounded up in the transition only, while the marginal reward uses the value before rounding.

\paragraph{Small values.} For $v < \theta$, define
\[
  D^S(v) \;=\; \big\lfloor v / (\theta \varepsilon^2) \big\rfloor \cdot \theta \varepsilon^2.
\]
There are $O(1/\varepsilon^2)$ small discretization levels. For each box $i$, let $w_i := D^S(v_i)$ if $v_i < \theta$ and $w_i := v_i$ otherwise, and let $b_i := D^S(\E[v_i])$. The latter is well defined, since $\E[v_i] \leq \OPT \leq \varepsilon\theta < \theta$.

\begin{definition}[Small-value discretization $\inst^S$]\label{def:IS}
$\inst^S$ has the same state space, action set, terminal reward and horizon as the SSDP of \Cref{tab:ssdp-mapping}. Its transition $f^S$ and marginal reward $g^S$ are, for every box $i$,
\begin{align*}
  f^S(\av, a^0_i) &= \sort(\alpha_1, \ldots, \alpha_{k-1}, \max\{\alpha_k, w_i\}), &
  g^S(\av, a^0_i) &= \max\{\alpha_k, w_i\} - \alpha_k - c_i, \\
  f^S(\av, a^1_i) &= \sort(\alpha_1, \ldots, \alpha_{k-1}, \max\{\alpha_k, b_i\}), &
  g^S(\av, a^1_i) &= (b_i - \alpha_k)^+,
\end{align*}
and $f^S(\av, \mathrm{end}) = \av$, $g^S(\av, \mathrm{end}) = 0$.
\end{definition}

Thus $\inst^S$ is the SSDP of \Cref{tab:ssdp-mapping} with $v_i$ replaced by $w_i$ and $\E[v_i]$ replaced by $b_i$.

\begin{definition}[$S$-discretized policy]\label{def:S-policy}
A policy is \emph{$S$-discretized} if its decisions depend on the opened values only through $w_1, \ldots, w_n$.
\end{definition}

On $\inst^S$, and on the instance $\inst^{SL}$ defined below, opening box $i$ reveals $w_i$ and nothing more. In particular, every policy for these instances is $S$-discretized.

\paragraph{Large values.} Large values are unbounded, so a fine additive grid would need too many points. The grid we define next has only $O(1/\varepsilon)$ points, since $\Phi$ is $O(\OPT)$ in the large regime (\Cref{cl:F-bound}), so consecutive points may be far apart, and replacing a large value by its grid point could change the utility it contributes by a large amount. The points are chosen instead so that $\Phi$ changes by at most $\varepsilon\OPT$ between consecutive points. Since $\Phi$ approximates the utility still to be collected, rounding the floor of a fully large state to a grid point changes that utility only slightly. We therefore round a large value only in the state, where it serves as the floor for later boxes, and compute the marginal reward from the value before rounding. This suffices for our purposes: \Cref{fact:flx} requires the state space to be small, but places no restriction on the marginal reward. Both the grid and rounding only in the state follow~\cite{FuLL23} for a single selection.

\begin{definition}[Large-value grid and $D^L$]\label{def:large-grid}
For $x \geq \theta$, let $\varphi(x) := \Phi(\M, \av)$ for any state $\av$ with $\alpha_k = x$. Let $\MaxV := \max\{\theta, \max_{i \in \M} \sigma_i\}$. Set $\theta_1 := \theta$ and, for $l \geq 1$, as long as $\varphi(\theta_l) > \varepsilon\OPT$, let $\theta_{l+1}$ be the unique $x > \theta_l$ with $\varphi(x) = \varphi(\theta_l) - \varepsilon\OPT$; the last point is $\theta_m := \MaxV$.\footnote{Since $\OPT$ is not known, the algorithm uses $\varepsilon\widehat{\OPT}$ in place of $\varepsilon\OPT$ here. Because $\OPT \leq \widehat{\OPT} \leq 2\OPT$, this changes only constants: there are still $O(1/\varepsilon)$ grid points, and $\Phi$ changes by at most $2\varepsilon\OPT$ within a cell. For clarity of exposition we write $\varepsilon\OPT$ throughout.} The \emph{large-value discretization} is
\[
  D^L(v) \;:=\;
  \begin{cases}
    v, & v < \theta, \\[2pt]
    \min\{\theta_l : \theta_l \geq v\}, & \theta \leq v \leq \MaxV, \\[2pt]
    \top, & v > \MaxV,
  \end{cases}
\]
where $\top$ is a single additional level\footnote{We explain in \Cref{rem:top} why a single level suffices for values above every reservation value. In comparisons, $\top$ is read as an arbitrary fixed number greater than $\MaxV$; nothing depends on the choice.}, ordered above every $\theta_l$, with $\varphi(\top) := 0$.

The points are well defined because $\varphi$ is continuous, and strictly decreasing while it is positive. No point beyond $\MaxV$ is needed, because $\kappa_i \leq \sigma_i$ for every $i$, so $\varphi(x) = 0$ for $x \geq \MaxV$.

\end{definition}

\begin{restatable}{claim}{rsClNumGrid}\label{cl:num-grid-points}
The points $\theta_1 < \cdots < \theta_m$ of \Cref{def:large-grid} satisfy $\varphi(\theta_l) - \varphi(\theta_{l+1}) = \varepsilon\OPT$ for $1 \leq l \leq m - 2$, and $\varphi(\theta_{m-1}) - \varphi(\theta_m) \leq \varepsilon\OPT$. Moreover, $m = O(1/\varepsilon)$.
\end{restatable}

\begin{definition}[Large-value discretization $\inst^{SL}$]\label{def:ISL}
$\inst^{SL}$ has the same action set, terminal reward and horizon as $\inst^S$. Its states are sorted $k$-tuples whose entries are small grid points, $\theta_1, \ldots, \theta_m$, or $\top$. Its marginal reward is that of $\inst^S$, $g^{SL} := g^S$, and its transition is
\[
  f^{SL}(\av, a^0_i) \;=\; \sort\bigl(\alpha_1, \ldots, \alpha_{k-1}, \max\{\alpha_k, D^L(w_i)\}\bigr),
\]
with $f^{SL}(\av, a^1_i) = f^S(\av, a^1_i)$ and $f^{SL}(\av, \mathrm{end}) = \av$.
\end{definition}

The rounding thus affects the transition only. Since $D^L$ is the identity below $\theta$, $\inst^{SL}$ differs from $\inst^S$ only when an opened value is large: the state then receives $D^L(w_i) \geq w_i$, while $g^{SL}$ credits $w_i$. In particular, \Cref{cl:telescope} holds on $\inst$ and $\inst^S$ but not on $\inst^{SL}$. For $J \in \{\inst^S, \inst^{SL}\}$ and a policy $\pi$, $\util(\pi, J)$ denotes the expected total reward of $\pi$ on $J$.

During an execution on $\inst^{SL}$ the state may be mixed: some entries are small grid points and others are among $\theta_1, \ldots, \theta_m$ and $\top$. In a mixed state the floor is a small entry. Since $f^{SL}$ rounds only large values, and only upward, rounding never changes the floor of a mixed state.

\subsection{Analysis for bounded \texorpdfstring{$k$}{k}}\label{sec:ptas:together}\label{sec:ptas:analysis}

The algorithm for bounded $k$ rests on three properties of $\inst^{SL}$: it satisfies Conditions (C1)--(C4); its optimum $\OPT^{SL}$ is at least $(1 - O(k\varepsilon))\OPT$; and a policy for $\inst^{SL}$ does at least as well when run on $\inst$. Here $\OPT^{SL}$ and $\MAX^{SL}$ are defined for $\inst^{SL}$ as $\OPT$ and $\MAX$ are in \Cref{sec:ptas:ssdp}. We establish the three properties in turn, comparing $\inst^{SL}$ with $\inst$ through $\inst^S$ one step at a time.

\begin{restatable}{lemma}{rsLemCondSL}\label{lem:conditions-SL}\label{lem:C234-SL}
$\inst^{SL}$ satisfies Conditions (C1)--(C4), and $\MAX^{SL} = \OPT^{SL}$.
\end{restatable}

The states of $\inst^{SL}$ are sorted $k$-tuples over $L = O(1/\varepsilon^2)$ levels, so there are $O(\varepsilon^{-2k})$ of them. The exponential dependence on $k$ is intrinsic to the reduction, since each of the $k$ entries multiplies the state count by $L$.
The count is therefore independent of the size of the input and bounded by a function of $\varepsilon$ and $k$, but it grows exponentially with $k$; this is why we use the dynamic program only when $k$ is bounded. Conditions (C2)--(C4) hold for the same reasons as for \kPNOI: each action of $\inst^{SL}$ inserts one value into the state and keeps the top $k$, and the marginal reward depends on the state only through the floor, non-increasingly.

\paragraph{The loss of the discretization.} We bound the loss in two steps, from $\inst$ to $\inst^S$ and from $\inst^S$ to $\inst^{SL}$. The first step generalizes the small-value bounding argument of Fu, Li, and Liu \cite{FuLL23} to the $k$-item setting. Its two-part
shape, a discretized policy that loses little and a converse saying the discretized policy
does at least as well on the original instance, is that of \cite[Lemma~4.1]{FuLX18arXiv}.

\begin{restatable}[Small-value discretization]{lemma}{rsLemDiscS}\label{lem:disc-S}
Let $\inst$ be a \kPNOI\ instance and $\inst^S$ as in \Cref{def:IS}.

For any policy $\pi$ on $\inst$, there is an $S$-discretized policy $\pi^S$ with
\[
  \util(\pi^S, \inst^S) \;\geq\; \util(\pi, \inst) - O(k\varepsilon) \cdot \OPT,
\]
and conversely, for any $S$-discretized policy $\pi^S$, $\util(\pi^S, \inst) \geq \util(\pi^S, \inst^S)$.
\end{restatable}

When $k = 1$, the state is a single value, so an execution is first in the small regime and then in the fully large regime. There, the continuation value is within a $1 - O(\varepsilon)$ factor of the proxy $\Phi$ (\Cref{sec:ptas:tools}), and $\Phi$ changes by at most $\varepsilon\OPT$ within a grid cell, so rounding the state to the grid costs little. For $k \geq 2$, the entries become large one at a time, so an execution may also pass through mixed states, in which some entries are large but the floor is still small. The comparison with $\Phi$ does not apply there, since it requires a large floor, and rounding a large entry is not covered by the small-value argument either. The next lemma shows that in a mixed state, rounding the large entries has no effect, because it does not change the floor.

\begin{restatable}[Mixed phase]{lemma}{rsLemMixedPhase}\label{lem:mixed-phase}\label{lem:phase-decomp}
Run $\inst^S$ and $\inst^{SL}$ with the same actions and realizations, and write $\av_t$ and $\av^{SL}_t$ for their states at step $t$. As long as $\av_t$ is not fully large, neither is $\av^{SL}_t$, the two have the same floor, and the two marginal rewards agree. The two states become fully large at the same step $t^*$, and $\av^{SL}_{t^*}$ is the entrywise $D^L$-rounding of $\av_{t^*}$.
\end{restatable}

From step $t^*$ on, the two continuations can differ. To compare them, we use continuation values.

\begin{definition}[Continuation value]\label{def:cont-value}
For $J \in \{\inst, \inst^S, \inst^{SL}\}$, a state $\av$ of $J$, and a set $\U$ of remaining boxes, $G_J(\U, \av)$ is the largest expected total reward on $J$ of a continuation that starts from $\av$ and uses only actions on the boxes in $\U$.
\end{definition}

\begin{restatable}[Whole-continuation bound under repeated large rounding]{lemma}{rsLemContRound}\label{lem:cont-round}
Let $\av$ be a fully large state of $\inst^{SL}$, and let $\U$ be the remaining boxes. Then
\[
  G_{\inst^S}(\U, \av) \;-\; G_{\inst^{SL}}(\U, \av)
  \;\leq\; O(\varepsilon^{2})\cdot\OPT .
\]
\end{restatable}

\begin{proof}[Proof sketch]
At a fully large state, $G_{\inst^S}$ equals $G^{\mathrm{W}}$, so by \Cref{prop:F-upper} and \Cref{lem:F-lower} it is within a $1 - O(\varepsilon)$ factor of $\Phi$. Hence a single rounding of the state to the grid changes it by at most $\Delta = O(\varepsilon)\OPT$, since $\Phi$ is $O(\OPT)$ (\Cref{cl:F-bound}) and changes by at most $\varepsilon\OPT$ within a grid cell. Along an execution, the state is rounded again only when an opened box displaces the floor, which happens only if its capped value exceeds the floor. An induction on the number of remaining boxes therefore bounds the total effect by $\Delta$ times the expected number of such boxes, which is $O(\varepsilon)$ when the floor is large.
\end{proof}

\begin{restatable}[Loss of the discretization]{lemma}{rsLemDiscLoss}\label{lem:disc-loss}\label{lem:OPT-SL}
$\OPT^{SL} \geq (1 - O(k\varepsilon))\OPT$, which is $(1 - O(\varepsilon))\OPT$ for constant $k$.
\end{restatable}

\begin{proof}[Proof sketch]
Split the loss at $\inst^{S}$. The first step is \Cref{lem:disc-S}, which compares the two final tuples instead of counting rounding events and so costs $k\theta\varepsilon^2 = O(k\varepsilon)\OPT$ however often entries were improved along the way. For the second step, couple the two executions up to the first fully large step $t^*$: by \Cref{lem:mixed-phase} they take the same actions and collect the same marginal rewards until then, so only the continuations differ. That difference is one rounding of the state at $t^*$ plus the effect of all later roundings, and \Cref{lem:cont-round} bounds the latter.
\end{proof}

\paragraph{The converse: from $\inst^{SL}$ to $\inst$.}

\begin{restatable}[Execution on the original instance]{claim}{rsClUndoRounding}\label{cl:undo-rounding}
Any policy for $\inst^{SL}$ can be executed on the
original instance $\inst$, and its expected total reward on $\inst$ is at least its expected
total reward on $\inst^{SL}$.
\end{restatable}

\begin{proof}
A policy $\pi$ for $\inst^{SL}$ is $S$-discretized (\Cref{def:S-policy}), and running it on $\inst^S$ does at least as well as on $\inst^{SL}$, since the state of $\inst^{SL}$ is never below that of $\inst^S$ and the marginal reward is non-increasing in the floor (\Cref{cl:SL-to-S}). By the second part of \Cref{lem:disc-S}, $\util(\pi, \inst) \geq \util(\pi, \inst^S) \geq \util(\pi, \inst^{SL})$.
\end{proof}

\begin{lemma}[PTAS for bounded $k$]\label{lem:ptas-bounded-k}
For every fixed $\varepsilon > 0$ and every fixed $k \geq 1$, there is an algorithm that computes a policy for \kPNOI\ with expected utility at least $(1-\varepsilon)\OPT$ in time polynomial in the input size, where the degree of the polynomial depends only on $\varepsilon$ and $k$.
\end{lemma}

\begin{proof}
By \Cref{lem:disc-loss}, $\OPT^{SL} \geq (1 - O(k\varepsilon))\OPT$. By \Cref{lem:conditions-SL}, $\inst^{SL}$ satisfies Conditions (C1)--(C4), with $\MAX^{SL} = \OPT^{SL}$. Applying \Cref{fact:flx} to $\inst^{SL}$, we obtain a policy $\pi^{SL}$ with expected total reward at least
\[
  \OPT^{SL} - O(\varepsilon) \cdot \MAX^{SL} \;\geq\; (1 - O(\varepsilon)) \cdot \OPT^{SL}
  \;\geq\; (1 - O(k\varepsilon)) \cdot \OPT.
\]
By \Cref{cl:undo-rounding}, executing $\pi^{SL}$ on $\inst$ yields expected utility at least $(1 - O(k\varepsilon)) \OPT$. Since $k$ is fixed, running this construction with $\varepsilon/(ck)$ in place of $\varepsilon$, for a suitable constant $c$, gives expected utility at least $(1-\varepsilon)\OPT$, and the running time remains polynomial in the input size. By \Cref{cl:compute-disc}, $\theta$, the grid, and $\inst^{SL}$ can be computed in polynomial time. The running time is polynomial in the input size, that is, in $n$ and the total support size $s$ (\Cref{cl:compute-disc}), for any fixed $\varepsilon > 0$ and fixed $k$. The dynamic program of \cite{FuLX18} runs in time $n^{t}$, where $t$ is the number of blocks in the block-adaptive decision trees, a quantity depending only on $\varepsilon$ and $|\mathcal{V}| = O(\varepsilon^{-2k})$ but not on $n$. For constant-size state spaces \cite{FuLX18} bound $t = 2^{O(\varepsilon^{-3})}$; in our reduction $|\mathcal{V}|$ grows with $1/\varepsilon$ and $k$, worsening this exponent while leaving it independent of $n$.
\end{proof}

\subsection{Large \texorpdfstring{$k$}{k}}\label{sec:ptas:general}

The approach of \Cref{sec:ptas:analysis} runs in polynomial time only when $k$ is bounded. For large $k$, we use a committing policy instead.

\begin{definition}[Committing policy]\label{def:committing}
A policy is \emph{committing} if it fixes in advance a probability $p_i \in [0,1]$ for each box $i$ and, before any box is opened, decides for each box $i$ independently, with probability $p_i$, that the box may be selected only after it is opened, and otherwise that it may be selected only without being opened.
\end{definition}

\begin{lemma}[Large $k$]\label{lem:large-k}
For every $k \geq 1$, a committing policy for \kPNOI\ with expected utility at least $(1 - e^{-k}k^k/k!)\,\OPT \geq (1 - 1/\sqrt{2\pi k})\,\OPT$ can be computed in polynomial time.
\end{lemma}

\begin{proof}
The lemma follows from the results of~\cite{ChawlaCD25} on combinatorial selection with costly information, combined with a bound of~\cite{Yan11}. We refer to results of~\cite{ChawlaCD25} by their numbering in its arXiv version. In the model of~\cite{ChawlaCD25}, each element is a Markov decision process, the set of selected elements must satisfy a feasibility constraint, and an element can be selected only after its process has reached a terminal state, whose value it then contributes. As observed by~\cite{ChawlaCHS26}, a box with nonobligatory inspection is such a process, with one nonterminal state and two actions: opening the box, at cost $c_i$, which leads to a terminal state with value $v_i$, and claiming it closed, at cost $0$, which leads to a terminal state with value $\E[v_i]$. Each such process has size linear in the support size of $F_i$. The resulting instance has the same optimal utility $\OPT$, and its committing policies are those of \Cref{def:committing}. The feasibility constraint is that at most $k$ boxes are selected. Its polytope $\{x \in [0,1]^n : \sum_i x_i \leq k\}$ has an efficient separation oracle, so by~\cite[Lemmas~3.1 and~6.2]{ChawlaCD25}, probabilities $p_i$ that are optimal for the ex ante relaxation of the problem can be computed in polynomial time. Selecting the $k$ largest values is $1$-frugal for this constraint in the sense of~\cite[Definition~8]{ChawlaCD25}~\cite{Singla18}, so by~\cite[Lemmas~4.1 and~4.4 and Theorem~5.4]{ChawlaCD25}, the committing policy with these probabilities has expected utility at least $\gamma \cdot \OPT$, where $\gamma$ is the correlation gap of the constraint~\cite[Definition~5]{ChawlaCD25}. By~\cite[Lemma~5.1]{ChawlaCD25}, this policy can be executed in polynomial time. The bound of~\cite[Lemmas~4.2 and~4.4]{Yan11} on the correlation gap of the weighted rank function of the uniform matroid implies $\gamma \geq 1 - e^{-k}k^k/k!$. Finally, Stirling's bound $k! \geq \sqrt{2\pi k}\,(k/e)^k$ gives $e^{-k}k^k/k! \leq 1/\sqrt{2\pi k}$.
\end{proof}

\subsection{Proof of \texorpdfstring{\Cref{thm:ptas}}{the main theorem}}\label{sec:ptas:proof}

The proof combines \Cref{lem:ptas-bounded-k} for small $k$ and \Cref{lem:large-k} for large $k$.

\begin{proof}[Proof of \Cref{thm:ptas}]
Fix $\varepsilon \in (0,1)$ and let $k_0 := 2/(\pi\varepsilon^2)$. The algorithm first compares $k$ with $k_0$. If $k \geq k_0$, it runs the algorithm of \Cref{lem:large-k} on the original instance. Since $1/\sqrt{2\pi k} \leq 1/\sqrt{2\pi k_0} = \varepsilon/2$, the policy it computes has expected utility at least $(1 - \varepsilon/2)\OPT \geq (1 - \varepsilon)\OPT$, and the running time is polynomial in the input size. If $k < k_0$, it runs the algorithm of \Cref{lem:ptas-bounded-k}, which computes a policy with expected utility at least $(1 - \varepsilon)\OPT$. Its running time is polynomial in the input size with an exponent that depends only on $\varepsilon$ and $k$; since $k < 2/(\pi\varepsilon^2)$, the exponent is bounded by a function of $\varepsilon$ alone. In both cases the running time is polynomial in the input size for every fixed $\varepsilon$. The case distinction is on the number $k$ of selections only; the threshold $\theta$ and the small, mixed and large regimes of \Cref{sec:ptas:tools} are internal to the algorithm of \Cref{lem:ptas-bounded-k} and are unchanged.
\end{proof}

\section{Structure of Optimal Policies}\label{sec:structure}

For a single selection ($k = 1$), there is an optimal policy with the following two-phase structure~\cite{BeyhaghiC23,FuLL23}. In the first phase, it opens boxes in an order fixed in advance and then claims a box fixed in advance closed. If, before that, the best value observed so far exceeds a threshold that depends only on the set of unopened boxes, it switches to Weitzman's policy on the unopened boxes. Below the threshold, the best observed value does not affect the optimal utility, since the box claimed closed would replace it, so the policy can act as if this value were $0$. We ask whether this structure extends to $k$ selections, in the model of \Cref{sec:model:model} with a budget of $\hk \le k$ closed claims; \kPNOI\ is the case $\hk = k$. As in \Cref{sec:model:states}, a subproblem starts from given values $\av$, which we also call observed values. We first define two thresholds for the observed value that competes with the closed claims, which make the reason above precise: the largest value  at which the full budget of closed claims is still used, and the largest value up to which this observed value does not affect the optimal utility. \Cref{sec:structure:two} shows that already for $k = \hk = 2$ these thresholds depend on the other observed values, not only on the unopened boxes, that they can differ, and that the other properties of the single-selection structure fail as well. \Cref{sec:structure:one} shows that for $\hk = 1$ and every $k$ the phase threshold never exceeds the flatness threshold, and that the two coincide when some optimal policy claims a box closed with the competing observed value set to $0$, and derives a generalized two-phase structure from this. Proofs omitted from this section are in \Cref{app:structure}.

\label{sec:structure:prelim}

\begin{restatable}{observation}{rsObsDefer}\label{obs:defer}
Without loss of optimality, a policy claims boxes closed only immediately before it stops. Moreover, if an optimal policy claims box $b$ closed at a state $(\U, \av, \hk)$ that it reaches with positive probability, then $\E[v_b] \ge \alpha_k$.
\end{restatable}

To make this reason precise for $k$ selections, we first identify the entries of $\av$ that a closed claim can replace. A box claimed closed displaces an entry of $\av$, and by \Cref{obs:defer}, all closed claims can be made just before the policy stops. They can then displace only the $\hk$ smallest entries of $\av$, which we call the \emph{competing} entries; we call the other entries, $\av[1:k-\hk]$, the \emph{prefix}. For a set of boxes $\U$ and a prefix, the thresholds below describe how the problem depends on the largest competing entry $\alpha_{k-\hk+1}$, with the other competing entries set to $0$.

\begin{definition}[Thresholds]\label{def:thresholds}
Fix a prefix $\av[1:k-\hk]$, and let $x$ range over $[0, \alpha_{k-\hk}]$, where $\alpha_{k-\hk} := +\infty$ if $\hk = k$.
\begin{itemize}
\item The \emph{phase threshold} $\tau_{\hk}(\U, \av[1:k-\hk])$ is the largest value $x$ for which some optimal policy of $\mathbf{P}\bigl(\U, (\av[1:k-\hk], x, 0, \dots, 0), \hk\bigr)$ claims $\hk$ boxes closed with positive probability, and $-\infty$ if there is no such $x$.
\item The \emph{flatness threshold} $\rho_{\hk}(\U, \av[1:k-\hk])$ is the largest value $x$ for which $\OPT\bigl(\U, (\av[1:k-\hk], x, 0, \dots, 0), \hk\bigr) = \OPT\bigl(\U, (\av[1:k-\hk], 0, \dots, 0), \hk\bigr)$.
\end{itemize}
\end{definition}

As in the introduction, we say that a policy is in \emph{phase $j$} at a state if $j$ is the largest number of boxes it claims closed with positive probability from that state on. The two thresholds describe two kinds of phase switch. If the competing entry exceeds $\tau_{\hk}$, no optimal policy uses the full budget of $\hk$ closed claims, so the policy is in a later phase; we call this a \emph{hard switch}. If the competing entry exceeds $\rho_{\hk}$, it affects the optimal utility, so the policy can no longer act as if it were $0$, even if it stays in the same phase; we call this a \emph{soft switch}. For $k = 1$, the two switches happen at the same threshold~\cite{BeyhaghiC23}, and this is what makes the two-phase structure work.

\subsection{Failures of the phase structure with more than one closed claim}\label{sec:structure:two}\label{sec:structure:dependence}

All values in this subsection are computed exactly by dynamic programming over the states; decimal values are rounded. The following example illustrates the thresholds and phases for $k = \hk = 2$.

\begin{example}\label{ex:structure:three-box}
Let $k = \hk = 2$ and $\U = \{1, 2, 3\}$, with $c_1 = 0.1$ and $c_2 = c_3 = 0.5$. The values are $v_1 \in \{0, 1\}$ with probability $\tfrac12$ each; $v_2 = 5$ with probability $0.2$ and $v_2 = 0$ otherwise; and $v_3 = 25$ with probability $0.04$, $v_3 = 1$ with probability $0.2$, and $v_3 = 0$ otherwise.
\end{example}

\begin{figure}[h!]
    \centering
    \includegraphics[width=\linewidth]{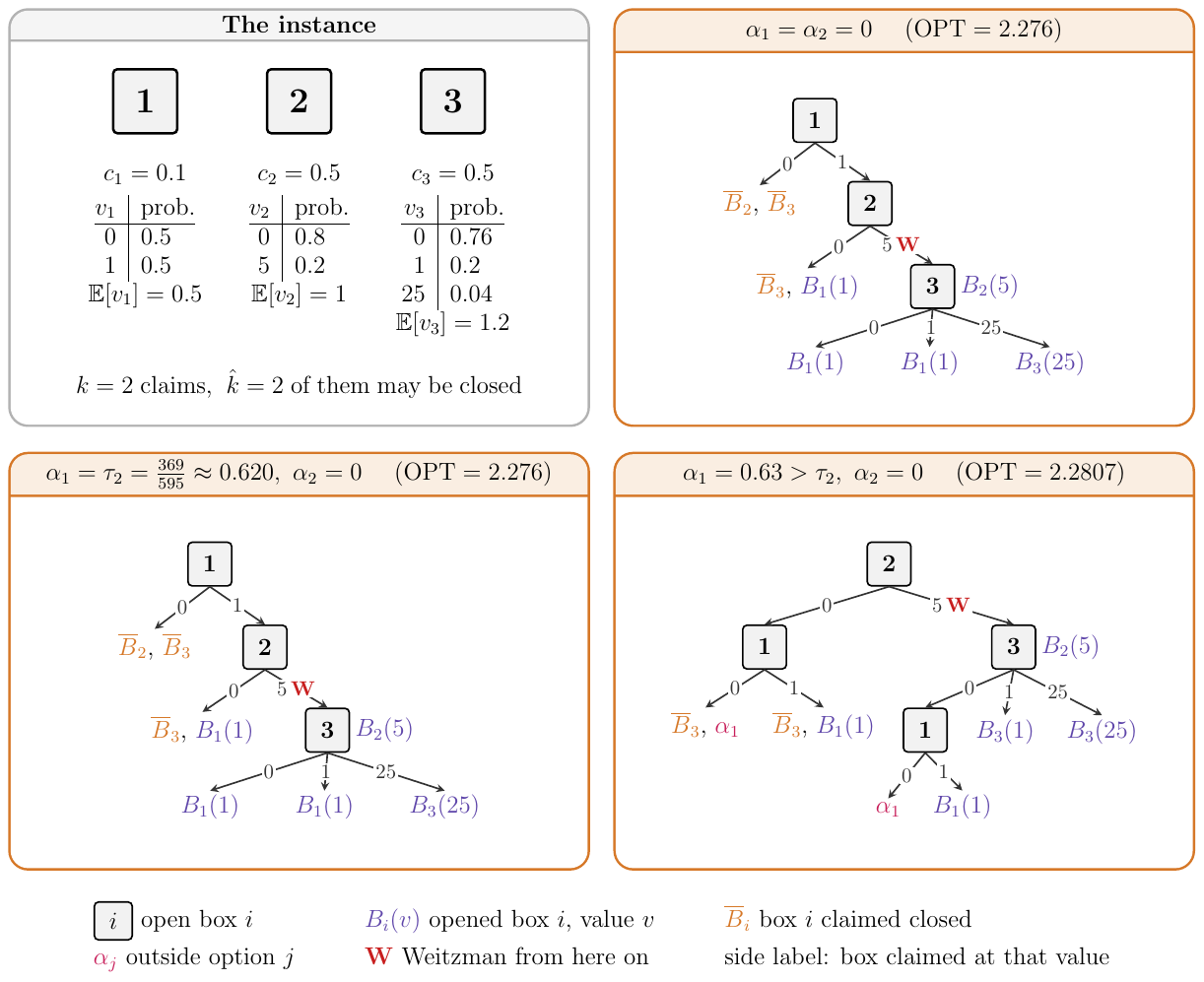}
    \caption{The optimal policies for $\alpha_1 = \alpha_2 = 0$ and for $\alpha_1 > 0 = \alpha_2$.}
    \label{fig:opt00}
\end{figure}

Box $3$ has both the largest mean and the largest reservation value ($\sigma_3 = 12.5$, against $\sigma_2 = 2.5$ and $\sigma_1 = 0.8$). Weitzman's policy therefore opens it first, while the optimal policy, which may claim boxes closed, keeps box~$3$ to
claim closed later and first opens the low-cost box~$1$. \Cref{fig:opt00} shows optimal policies for $\av = (0, 0)$, $(\tau_2(\U), 0)$ and $(0.63, 0)$. The example resembles the case $k = 1$: the hard and soft switches out of phase $2$ happen together, at $\tau_2(\U) = \rho_2(\U) \approx 0.6202$. The difference is in the switch out of phase $1$, whose threshold depends on the prefix.

\begin{proposition}[The threshold depends on the prefix]\label{prop:structure:prefix}
For $k = \hk = 2$, there is a set of boxes $\U$ for which the phase threshold $\tau_1(\U, \alpha_1)$ of the last closed claim is not constant in $\alpha_1$. Moreover, for this $\U$ and a fixed $\alpha_2$, both whether the generalized Weitzman policy is optimal for $\mathbf{P}(\U, (\alpha_1, \alpha_2))$ and which boxes an optimal policy of $\mathbf{P}(\U, (\alpha_1, \alpha_2))$ claims closed can depend on $\alpha_1$.
\end{proposition}

\begin{figure}
    \centering
    \includegraphics[width=\linewidth]{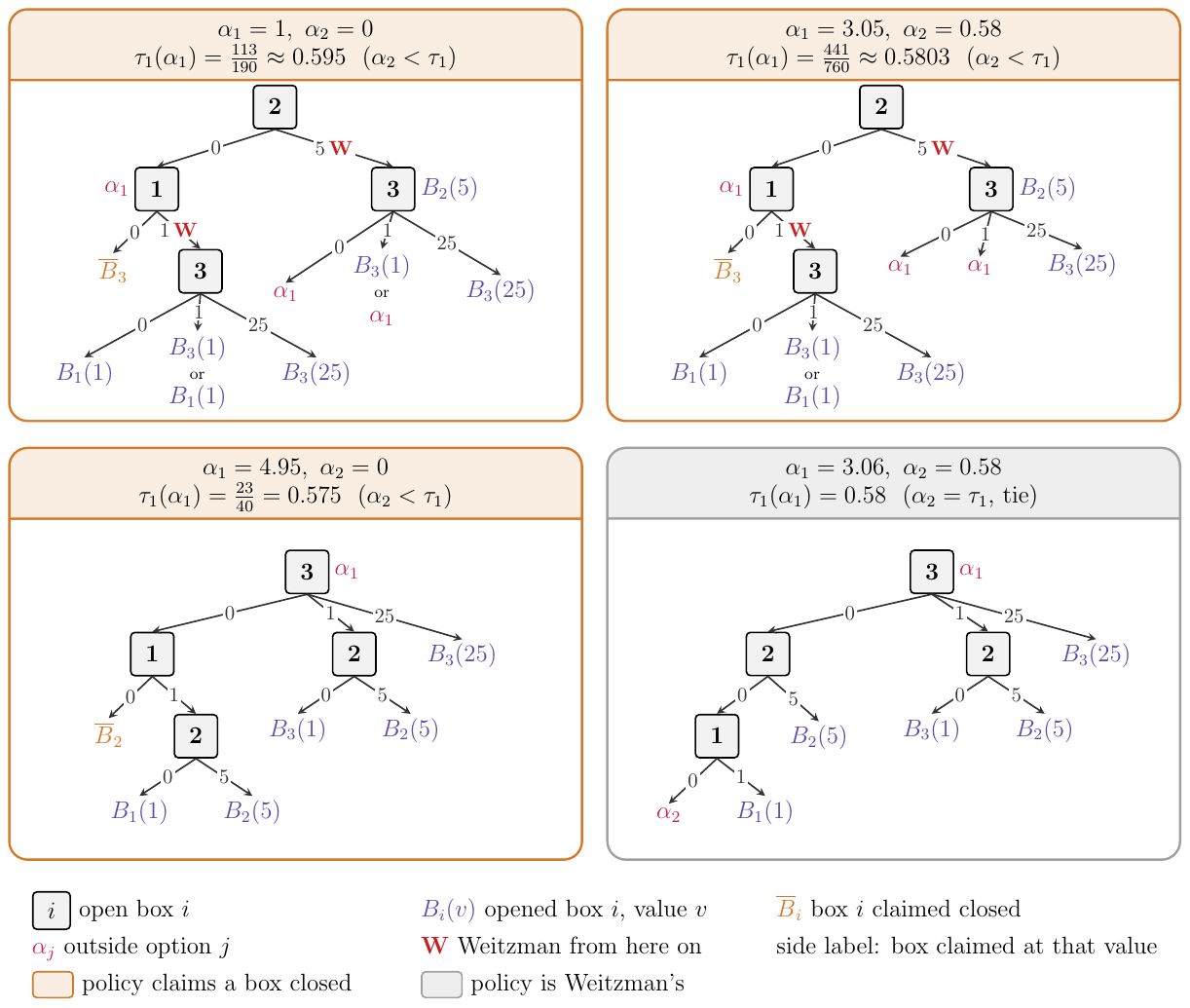}
    \caption{Other possible optimal policies.}
    \label{fig:remainingtrees}
\end{figure}

\begin{proof}
Consider \Cref{ex:structure:three-box}. By direct computation,
$\tau_1(\U, 1) = \tfrac{113}{190}$, $\tau_1(\U, 3.05) = \tfrac{441}{760}$, and
$\tau_1(\U, 4.95) = \tfrac{23}{40}$. At $\alpha_2 = 0.58$, the generalized
Weitzman policy is not optimal for $\alpha_1 = 3.05$, but is optimal for
$\alpha_1 = 3.06$. With $\alpha_2 = 0$, every optimal policy claims box~$3$
closed with positive probability at $\alpha_1 = 1$, and box~$2$ at
$\alpha_1 = 4.95$, and no other box. \Cref{fig:remainingtrees} shows optimal
policies for these values.
\end{proof}

For $k = 1$, the threshold depends only on the set of unopened boxes. Here it also depends on the values observed so far, so a policy must keep track of them even while it may still claim a box closed.

In \Cref{ex:structure:three-box}, the two switches out of phase $2$ coincide. The next example shows that they can separate.

\begin{figure}[h!]
    \centering
    \includegraphics[width=.95\linewidth]{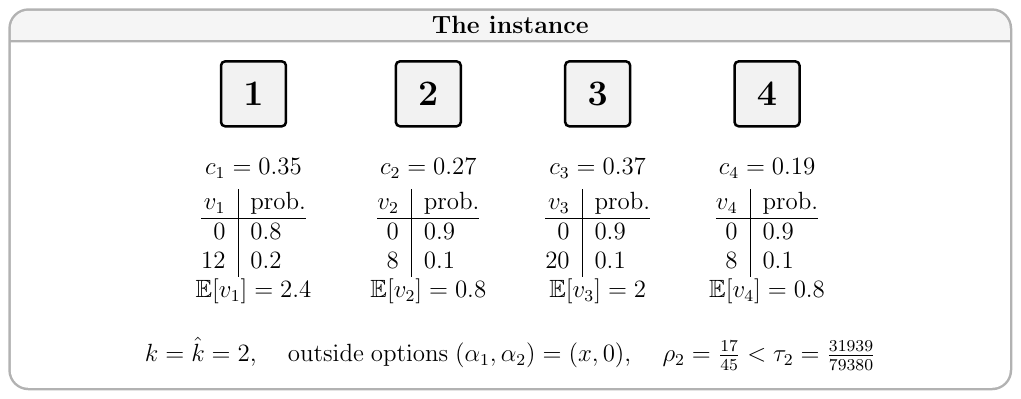}
    \caption{The set $U$ of boxes used for the counterexample}
    \label{fig:structure:instance}
\end{figure}

\begin{example}\label{ex:structure:four-box}
Let $k = \hk = 2$ and $\U = \{1, 2, 3, 4\}$, with $c = (0.35, 0.27, 0.37, 0.19)$. The value $v_i$ is $p_i$ with probability $q_i$ and $0$ otherwise, where $(p_i, q_i)$ is $(12, 0.2)$, $(8, 0.1)$, $(20, 0.1)$, $(8, 0.1)$ (\Cref{fig:structure:instance}). Since $\hk = k$, the prefix is empty and both entries compete with closed claims; we vary $\alpha_1 = x$ and keep $\alpha_2 = 0$.
\end{example}

\begin{proposition}[The two switches can separate]\label{prop:gap}
For $k = \hk = 2$, there is a set of boxes $\U$ with $\rho_2(\U) < \tau_2(\U)$. Moreover, for every $\alpha_1 \in (\rho_2(\U), \tau_2(\U))$, every optimal policy of $\mathbf{P}(\U, (\alpha_1, 0))$ claims two boxes closed with positive probability, while $\OPT(\U, (\alpha_1, 0)) > \OPT(\U, (0, 0))$.
\end{proposition}

\begin{figure}
    \centering
    \includegraphics[width=.95\linewidth]{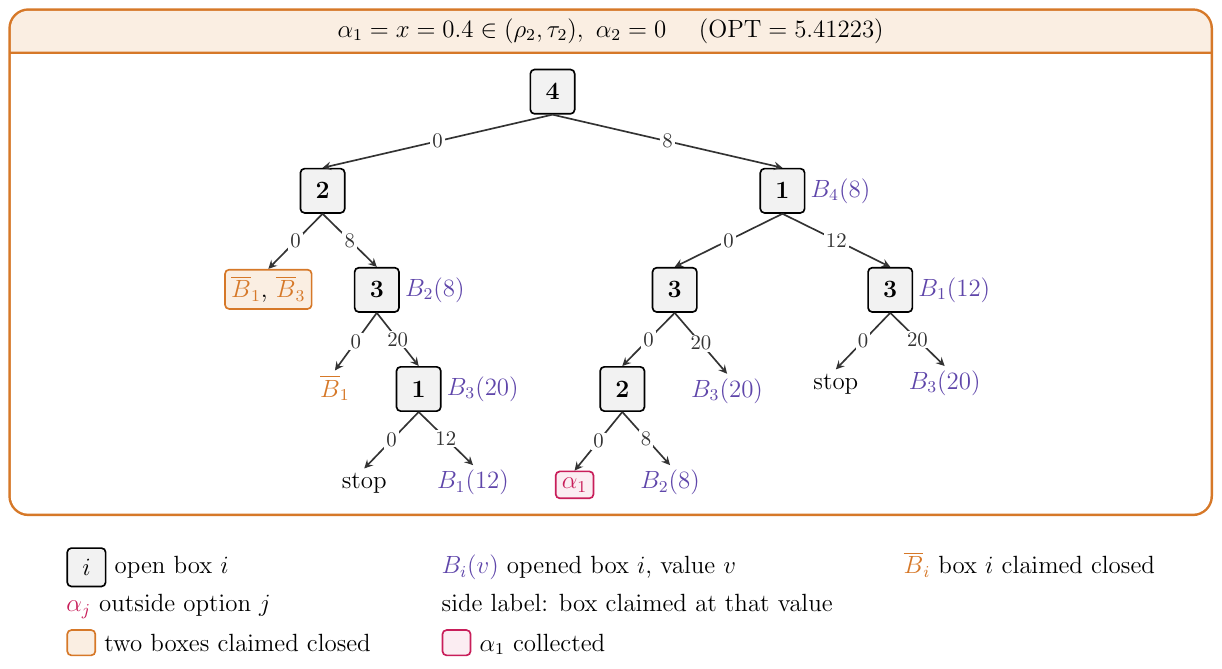}
    \caption{An optimal policy for \Cref{ex:structure:four-box} at $x = 0.4 \in (\rho_2, \tau_2)$. It claims two boxes closed on one branch and collects $\alpha_1$ on another, so $\OPT(\U, (x, 0)) > \OPT(\U, (0, 0))$.}
    \label{fig:structure:counterexample}
\end{figure}

\begin{proof}
Consider \Cref{ex:structure:four-box}. By direct computation,
$\rho_2(\U) = \tfrac{17}{45} \approx 0.3778$ and
$\tau_2(\U) = \tfrac{31939}{79380} \approx 0.4024$. For every
$\alpha_1 \in (\rho_2, \tau_2)$, every optimal policy claims two boxes closed
with positive probability, and the optimal utility is strictly larger than with
$\alpha_1 = 0$. The second closed claim is needed: at $\alpha_1 = 0.4$, the
optimal utility is $5.4122$, while with a budget of one closed claim it is
$5.4104$. \Cref{fig:structure:counterexample} shows an optimal policy at
$\alpha_1 = 0.4$.
\end{proof}

So for $\alpha_1 \in (\rho_2, \tau_2)$, the policy has made a soft
switch but not a hard one: it is still in phase~$2$, but it can no longer
ignore $\alpha_1$. At $\alpha_1 = 0.4$, the policy of
\Cref{fig:structure:counterexample} claims boxes~$1$ and~$3$ closed on one
branch, and collects $\alpha_1$ on another, where $v_4 = 8$ and
$v_1 = v_3 = v_2 = 0$. The second branch makes the optimal utility increase
with $\alpha_1$, while the first still uses both closed claims. Using the full
budget is a property of a single branch, whereas flatness is a property of the
whole policy.

The two thresholds can also differ when the prefix is nonempty and
$\hk < k$: \Cref{prop:gap-k3} gives an instance with $(k, \hk) = (3, 2)$.

\begin{proposition}[Two hard switches at once]\label{prop:structure:two-switches}
For $k = \hk = 2$, a single observed value can take every optimal policy from
phase~$2$ directly to phase~$0$, skipping phase~$1$.
\end{proposition}

\begin{proof}
Consider \Cref{ex:structure:four-box} with $\av = (0.4, 0)$. By direct
computation, every optimal policy opens box~$4$ first. After $v_4 = 0$, every
optimal policy is in phase~$2$, and after $v_4 = 8$, every optimal policy is
in phase~$0$. \Cref{fig:structure:counterexample} shows one of these policies.
\end{proof}

\begin{example}\label{ex:structure:five-box}
Consider \Cref{ex:structure:four-box} with an added fifth box, where $v_5 = 0.4$ deterministically and $c_5 > 0$ is arbitrary, and let $\av = (0, 0)$.
\end{example}

\begin{proposition}[No fixed set of boxes claimed closed]\label{prop:structure:no-fixed-set}
For $k = \hk = 2$, an optimal policy may claim more than $k$ distinct boxes closed across its branches: there is an instance with an optimal policy for which the set of boxes it claims closed with positive probability has more than $k$ elements.
\end{proposition}

\begin{proof}
Consider \Cref{ex:structure:five-box}. Box~$5$ is never worth opening, since
$c_5 > 0$ and its value is known. Since $\hk = k$, claiming it closed has the
same effect as the observed value $\alpha_1 = 0.4$ in
\Cref{ex:structure:four-box}. So the optimal policies of
\Cref{ex:structure:five-box} are those of \Cref{ex:structure:four-box} at
$\alpha_1 = 0.4$, with $\alpha_1$ replaced by a closed claim of box~$5$.
\Cref{fig:structure:counterexample} shows one of them; after $v_4 = 8$,
opening box~$3$ instead of box~$1$ is also optimal. By direct computation,
every optimal policy claims boxes~$1$ and~$3$ closed on one branch and box~$5$
on another, so no set of two boxes contains all three.
\end{proof}

These examples show that the structure of~\cite{BeyhaghiC23} does not extend once more than one box may be claimed closed. In the rest of this section, we restrict to $\hk = 1$.

\subsection{The phase structure with one closed claim}\label{sec:structure:one}

We now show that with one closed claim, a generalized two-phase structure holds for every $k$. Throughout this subsection $\hk = 1$, and we omit it from the notation when it is clear.

\begin{restatable}{theorem}{rsThmTwoPhase}\label{thm:two-phase}
There exists an optimal policy $\pi^*$ for
$\mathbf{P}(\M, \zv)$ such that for every reachable state
$(\U, \av)$, writing $\tau = \tau_1(\U, \av[1:k-1])$:
\begin{itemize}
  \item if $\alpha_k \le \tau$, then $\pi^*$ takes the same action at
  $(\U, \av)$ as at $(\U, (\av[1:k-1], 0))$;
  \item if $\alpha_k > \tau$, then from $(\U, \av)$ on,
  $\pi^*$ follows the generalized Weitzman policy and never claims a box closed.
\end{itemize}
\end{restatable}

While the $k$-th best value observed so far is at most the threshold, the policy of \Cref{thm:two-phase} acts as in the problem in which this value is $0$. Once the value exceeds the threshold, the policy follows the generalized Weitzman policy and never claims a box closed. Unlike for $k = 1$, the threshold depends on the prefix. The first phase is therefore adaptive through the prefix: between two changes of the prefix, it opens boxes in an order fixed in advance, and when a value enters the prefix, both the threshold and the order may change.

With one closed claim, the closed claim and the $k$-th best observed value $\alpha_k$ compete for the same entry, so on every branch the final top $k$ contains at most one of them. This alone does not give the structure: in \Cref{ex:structure:four-box}, with two closed claims, the policy uses its closed claims on one branch and the competing observed value on another. What we show is that with one closed claim such mixing never helps. The optimal utility is the larger of two values: the optimal utility with $\alpha_k$ set to $0$, and the utility of the generalized Weitzman policy, which uses $\alpha_k$ and claims nothing. The first does not depend on $\alpha_k$ and the second increases with it, so the optimal utility is flat in $\alpha_k$ exactly as long as the first is at least the second. In terms of phases, the hard and soft switches coincide when some optimal policy claims a box closed with $\alpha_k$ set to $0$. The proof rests on the fact that the advantage of the closed claim can only shrink as the prefix grows.

How large $\rho_1$ is depends on the difference between the two values at
$\alpha_k = 0$, which we call the \emph{closing advantage}:
\[
\Delta(\U, \av[1:k-1]) := \OPT\bigl(\U, (\av[1:k-1], 0)\bigr)
- W\bigl(\U, (\av[1:k-1], 0)\bigr).
\]
The gain of the generalized Weitzman policy from $\alpha_k$ does not depend on the prefix.
By \Cref{fact:weitzman}, $W$ is the expected sum of the $k$ largest among the
observed values and the capped values $\kappa_j = \min\{v_j, \sigma_j\}$.
Since $\alpha_k \le \alpha_{k-1}$, the $k$-th best observed value $\alpha_k$ enters the top $k$
only by exceeding the largest capped value and $0$, that is, $M_{\U} := \max(\{0\} \cup \{\kappa_j : j \in \U\})$, so
\begin{equation}\label{eq:psi}
W(\U, \av) - W\bigl(\U, (\av[1:k-1], 0)\bigr) = \psi_{\U}(\alpha_k),
\qquad
\psi_{\U}(x) := \mathbb{E}\bigl[(x - M_{\U})^+\bigr],
\end{equation}
where $\psi_{\U}$ is continuous and nondecreasing.

\begin{definition}[Phase flatness property]\label{def:backup-flat}
A set of boxes $\U$ has the \emph{phase flatness property} if for
every sorted prefix $\av[1:k-1]$ and every
$\alpha_k \in [0, \alpha_{k-1}]$: whenever some optimal policy of
$\mathbf{P}(\U, \av)$ claims a box closed with positive probability,
$\OPT(\U, \av)
= \OPT\bigl(\U, (\av[1:k-1], 0)\bigr)$.
\end{definition}

That is, while some optimal policy still claims a box closed, the $k$-th best observed value does not affect the optimal utility: no soft switch happens before the hard switch. By \Cref{prop:gap}, this fails with two closed claims.

\begin{restatable}{lemma}{rsLemMax}\label{lem:max}
If $\U$ has the phase flatness property, then for every
$\alpha_k \in [0, \alpha_{k-1}]$,
$\OPT(\U, \av) = \max\bigl\{
\OPT(\U, (\av[1:k-1], 0)),\,
\Wz(\U, \av) \bigr\}$.
Hence $\OPT(\U, \av)
= \OPT(\U, (\av[1:k-1], 0))$ if and only if
$\psi_{\U}(\alpha_k) \le \Delta(\U, \av[1:k-1])$.
\end{restatable}

\begin{restatable}{lemma}{rsLemDelta}\label{lem:delta}
If $\av[1:k-1] \le \av'[1:k-1]$ coordinatewise, then
$\Delta(\U, \av[1:k-1]) \ge \Delta(\U, \av'[1:k-1])$.
\end{restatable}

\Cref{lem:delta} and the phase flatness property are proved together, by induction on the number of boxes. \Cref{lem:delta}, which says that the closing advantage shrinks as the prefix grows, is the monotonicity that this induction needs. The induction gives the main step: the two thresholds coincide when some optimal policy of the zero problem claims a box closed.

\begin{restatable}{lemma}{rsLemTauRho}\label{lem:tau-rho}
Let $\hk = 1$. Then $\tau_1(\U, \av[1:k-1]) \le \rho_1(\U, \av[1:k-1])$, with equality if some optimal policy of $\mathbf{P}\bigl(\U, (\av[1:k-1], 0)\bigr)$ claims a box closed with positive probability.
\end{restatable}

\begin{proof}[Proof sketch]
Compared with the case $k = 1$~\cite{BeyhaghiC23}, the new difficulty is that a revealed value can enter the prefix and change the threshold of the remaining problem. The proof is by induction on $|\U|$. Write $\tau$ and $\rho$ for $\tau_1(\U, \av[1:k-1])$ and $\rho_1(\U, \av[1:k-1])$. If some optimal policy claims a box closed at some value of $\alpha_k$, fix one at $\alpha_k = \tau$ , and suppose it first opens box $i$. The main step is to show that the subproblem on $\U \setminus \{i\}$ is still flat in its $k$-th best observed value up to some $\tilde\tau \ge \tau$, for the original prefix. If $v_i$ is discarded or replaces $\alpha_k$, this follows from the induction hypothesis, as for $k = 1$. If $v_i$ enters the prefix, it requires \Cref{lem:delta}, which is why that lemma and the phase flatness property are proved in one induction. Given $\tilde\tau$, splitting on whether $v_i \le \tilde\tau$ shows that the optimal utility at $\alpha_k = \tau$ equals that at $\alpha_k = 0$; this gives the phase flatness property for $\U$ and $\tau \le \rho$. If some optimal policy for $\alpha_k = 0$ claims a box closed, the reverse inequality holds because it remains optimal, and still claims a box closed, for every $\alpha_k \le \rho$.
\end{proof}

\begin{restatable}{corollary}{rsCorThresholdForm}\label{cor:threshold-form}
Let $\hk = 1$. For every set of boxes $\U$ and prefix
$\av[1:k-1]$ such that some optimal policy of $\mathbf{P}(\U, (\av[1:k-1], 0))$ claims a box closed with positive probability,
\[
\tau_1(\U, \av[1:k-1])
= \rho_1(\U, \av[1:k-1])
= \min\Bigl\{\alpha_{k-1},\ \max\bigl\{x \ge 0 :
\psi_{\U}(x) \le \Delta(\U, \av[1:k-1])\bigr\}\Bigr\}.
\]
In particular, if $\av[1:k-1] \le \av'[1:k-1]$ coordinatewise, then
$\tau_1(\U, \av[1:k-1]) \ge
\min\{\tau_1(\U, \av'[1:k-1]),\, \alpha_{k-1}\}$.
\end{restatable}

By \Cref{lem:tau-rho}, $\tau_1 \le \rho_1$, and by \Cref{cor:threshold-form} the two thresholds coincide whenever some optimal policy of the zero problem claims a box closed. With this, the optimal policy takes a simple form. While the $k$-th best observed value is at
most $\tau_1$, the optimal utility is the same as if it were $0$, so
the policy can act as in that problem. Above $\tau_1$, no closed claim is worth
making, and the policy follows the generalized Weitzman policy. At every state, the policy
therefore only needs to compare $\alpha_k$ with one threshold. This gives \Cref{thm:two-phase}.

This gives a concrete description of $\pi^*$. For a set of boxes $\U$ and a
prefix $\av[1:k-1]$, let $A_0(\U, \av[1:k-1])$ be an optimal first action of
$\mathbf{P}(\U, (\av[1:k-1], 0))$, fixed once and for all for each pair. As long as the prefix does not change,
this problem after opening boxes $i_1, \dots, i_j$ is
$\mathbf{P}(\U \setminus \{i_1, \dots, i_j\}, (\av[1:k-1], 0))$, whatever
values were revealed. The first phase therefore opens boxes in a fixed order
$O(\U, \av[1:k-1]) = (i_1, \dots, i_m, i^*)$, where $i_1$ is the box opened
by $A_0(\U, \av[1:k-1])$, $i_2$ the box opened by
$A_0(\U \setminus \{i_1\}, \av[1:k-1])$, and so on, until $A_0$ claims box
$i^*$ closed. \Cref{alg:two-phase} follows this order, recomputes it
whenever the prefix changes, and switches to the generalized Weitzman policy
once $\alpha_k$ exceeds the threshold.

\begin{algorithm}[ht]
\caption{Two-Phase Policy for $\hk = 1$
(InitialOrders $= O(\cdot,\cdot)$, Thresholds $= \tau_1(\cdot,\cdot)$,
ObservedValues $= \av$)}
\label{alg:two-phase}
\begin{algorithmic}[1]
\State Let $\U \gets \M$.
\If{$\alpha_k > \tau_1(\U, \av[1:k-1])$}
  \State Run the generalized Weitzman policy on $\U$ from state $(\U, \av)$.
  \State \Return
\EndIf
\State $(i_1, \dots, i_m, i^*) \gets O(\U, \av[1:k-1])$, \quad $j \gets 1$.
\While{$j \le m$}
  \State Open box $i_j$, observe value $v_{i_j}$ from the box.
  \State $\U \gets \U \setminus \{i_j\}$, \quad
         $\vec{\beta} \gets \av[1:k-1]$, \quad
         $\av \gets \topk(\av \cup \{v_{i_j}\})$.
  \If{$\alpha_k > \tau_1(\U, \av[1:k-1])$}
    \State Run the generalized Weitzman policy on remaining boxes from state
           $(\U, \av)$.
    \State \Return
  \ElsIf{$\av[1:k-1] \ne \vec{\beta}$} \Comment{prefix changed}
    \State $(i_1, \dots, i_m, i^*) \gets O(\U, \av[1:k-1])$, \quad $j \gets 1$.
  \Else
    \State $j \gets j + 1$.
  \EndIf
\EndWhile
\State Claim box $i^*$ closed and stop.
\end{algorithmic}
\end{algorithm}

\begin{restatable}{corollary}{rsCorAlg}\label{cor:alg}
  \Cref{alg:two-phase} with ObservedValues $= \zv$ implements the policy $\pi^*$ of
  \Cref{thm:two-phase} and is therefore optimal.
\end{restatable}

\begin{remark}\label{rem:structure:order}
With one closed claim, the optimal policy is determined by a threshold and an order for each set of unopened boxes and each prefix, and the order can depend on the prefix. In \Cref{ex:structure:three-box}, take $\alpha_1 > \tau_2(\U)$. Then no optimal policy of $\mathbf{P}(\U, (\alpha_1, \alpha_2), 2)$ claims two boxes closed, so its optimal policies are those of $\mathbf{P}(\U, (\alpha_1, \alpha_2), 1)$. With $\alpha_2 = 0$, the optimal policy opens box $2$ first at $\alpha_1 = 1$, but box $3$ first at $\alpha_1 = 4.95$ (\Cref{fig:remainingtrees}). Unlike for $k = 1$, where the thresholds and the order are determined along a single sequence of boxes, this description does not by itself place the problem with $\hk = 1$ in NP.
\end{remark}

\FloatBarrier

\section{Conclusion and Open Problems}\label{sec:open}

We studied Pandora's box problem with nonobligatory inspection when the searcher selects $k$ boxes, and a generalization in which at most $\hk$ of them may be selected unopened. We gave a PTAS for selecting $k$ boxes, for every $k$, improving the previously known constant-factor approximations.
The main technical step is showing that the state of the search, the $k$ best values secured so far, can be discretized, with little loss, to a size independent of the number of boxes. This requires handling states in which some of these values are large and others are still small. On the structural side, we identified two properties behind the two-phase structure for a single selection: the threshold depends only on the unopened boxes, and below it the best observed value does not affect the optimal utility. Both properties fail already for $k = \hk = 2$. With one closed claim, the second property, phase flatness, holds for every $k$ and yields a generalized two-phase structure, but the threshold and the order of inspection depend on the $k-1$ best observed values.

Since \kPNOI\ contains \PNOI\ as the case $k = 1$, computing an optimal policy is NP-hard~\cite{FuLL23}. For a single selection, the two-phase structure also places the problem in NP~\cite{BeyhaghiC23,FuLL23}.
For $k \geq 2$, whether \kPNOI\ belongs to NP, and with it the exact complexity of the problem, remains open, even with one closed claim.

\section*{AI Methodology Statement}

AI tools were used for editing, organizing the exposition, proofreading the technical content, and minor technical fixes.

\bibliographystyle{alpha}
\bibliography{refs}

\appendix
\crefalias{section}{appendix}
\crefalias{subsection}{appendix}
\section{Proofs for \texorpdfstring{\Cref{sec:ptas}}{the PTAS}}\label{app:ptas}

\subsection{Conditions (C2)--(C4)}\label{app:ptas:conditions}

Condition (C2) asks that the state never move backwards. For us this is immediate: an action can only raise the floor, and raising one entry of a sorted tuple cannot lower any of its order statistics.
\rsLemCondtwo*

\begin{proof}
For any action $a_t$, the successor is
$\av^+ = f(\av, a_t) = \sort(\alpha_1, \ldots, \alpha_{k-1}, \max\{\alpha_k, w\})$, where $w = v_i$ for an open action, $w = \E[v_i]$ for a closed claim, and $\av^+ = \av$ for the end action. Since $\max\{\alpha_k, w\} \geq \alpha_k$, the successor's multiset is obtained from $\av$'s by raising one entry. Raising one entry of a multiset cannot decrease any of its order statistics, so $\alpha^+_j \geq \alpha_j$ for every $j$. Hence $f(I_t, a_t) \geq I_t$ deterministically, so Condition (C2) holds.
\end{proof}

\rsLemNonneg*

\begin{proof}
For a node $u$ of a decision tree, we write $\av_u$ for the state at $u$ and $\Pr[\text{reach } u]$ for the probability that the execution reaches $u$. Suppose for contradiction that some reachable node $u$ in $\mathcal{T}^*$ of an optimal policy $\pi^*$, with state $\av_u$, takes an action $a_u$ with $\E[g(\av_u, a_u)] < 0$. We construct a modified policy $\pi'$ that skips this action and strictly outperforms $\pi^*$ in
expectation, contradicting optimality. The construction is direct when $a_u$ is a closed claim (the subtree below $u$ is unaffected, since closed claims reveal no value) and requires a coupling when $a_u$ is an open.

\textit{Closed-claim case.}
Since $g(\av, a^1_i) = (\E[v_i] - \alpha_k)^+ \geq 0$, this case does not arise; the argument below shows that even without the positive part, such a claim could be skipped. Suppose $a_u = a^1_i$. Construct $\pi'$ identical to $\pi^*$ except at node $u$, where $\pi'$ simply skips this action: it does not claim box $i$ closed, the state is unchanged, and no reward is collected. Since $\E[g(\av_u, a^1_i)] = \E[v_i] - \alpha_k < 0$, we have $\E[v_i] < \alpha_k$, so the closed-claim transition $f(\av_u, a^1_i) = \sort(\ldots, \max\{\alpha_k, \E[v_i]\}) = \av_u$. The state after $u$ is the same as before $u$, matching $\pi'$. Note that the closed-claim action reveals no observed value, so the subtree below $u$ is not branched on any random outcome, and $\pi'$ can proceed with $\pi^*$'s decision tree from $u$ onward without modification. The states at every descendant $w$ are pointwise identical between the two policies, and so are the per-node marginal rewards.

The only difference between the two policies is at $u$ itself, where $\pi'$ collects $0$ while
$\pi^*$ collects $\E[g(\av_u, a^1_i)] < 0$. Summing across the execution (weighted by reach
probabilities, which are identical between the two policies since they share the decision
tree),
\[
  \E\!\left[\sum_t g(\av'_t, a_t)\right] - \E\!\left[\sum_t g(\av^*_t, a_t)\right]
  \;=\; -\E[g(\av_u, a^1_i)] \cdot \Pr[\text{reach } u] \;>\; 0,
\]
contradicting the optimality of $\pi^*$.

\textit{Open case.}
Suppose $a_u = a^0_i$. Define $\pi'$ to use the same decision tree $\mathcal{T}^*$ as $\pi^*$,
except that at node $u$ it does not open box $i$ and does not pay $c_i$; instead it draws
$v_i' \sim F_i$ internally and uses $v_i'$ solely to select which branch of the subtree below
$u$ to follow. Box $i$ is never opened by $\pi'$, so no value for box $i$ is ever entered into
$\pi'$'s state.

Couple the two executions by letting $\pi^*$ observe the same value $v_i'$ that $\pi'$ draws, and
letting both see the same value $v_l$ at every other opened box $l$. Under this coupling the
two policies follow the same path through $\mathcal{T}^*$ and reach every node with the same
probability. They enter the same values into their states at every step except at $u$,
where $\pi^*$ enters $\max\{\alpha_k, v_i'\}$ and $\pi'$ enters nothing. Since the state is
the top $k$ of the values entered so far, and $\pi'$'s multiset of entered values is contained
in $\pi^*$'s, we get
\[
  \av'_w \;\leq\; \av^*_w \qquad \text{componentwise and pointwise, at every descendant } w
  \text{ of } u .
\]

By \Cref{lem:g-monotone}, $g$ is non-increasing in the state, so
$\E[g(\av'_w, a_w)] \geq \E[g(\av^*_w, a_w)]$ at every such $w$. At node $u$ itself, $\pi'$ collects reward $0$ while $\pi^*$ collects $\E[g(\av_u, a^0_i)] < 0$; both nodes are reached with the same probability $\Pr[\text{reach } u]$ under the coupling. Summing the reward difference over all nodes,
\[
  \E\!\left[\sum_t g(\av'_t, a_t)\right] - \E\!\left[\sum_t g(\av^*_t, a_t)\right]
  \;\]

\[=\; -\E[g(\av_u, a^0_i)] \cdot \Pr[\text{reach } u]
        + \!\!\!\!\sum_{w \text{ descendant of } u}\!\!\!\!
        \bigl(\E[g(\av'_w, a_w)] - \E[g(\av^*_w, a_w)]\bigr) \cdot \Pr[\text{reach } w],
\]
which is strictly positive: the first term is positive because $\E[g(\av_u, a^0_i)] < 0$, and the descendant terms are non-negative by the coupling argument. This contradicts the optimality of $\pi^*$.

Both cases lead to a contradiction, so no reachable node of an optimal policy takes a negative-expected-reward action.
\end{proof}

A lower starting state can only help: by \Cref{lem:g-monotone} the marginal reward is non-increasing in the state, so a policy run from a smaller tuple collects weakly more at every step. The empty tuple $\mathbf{0}$ should therefore be the best starting state, which is what the next lemma confirms.
\rsLemMAXEqualsOPT*

\begin{proof}
By definition $\MAX \geq \OPT$, since $\mathbf{0} \in \mathcal{V}$ is one of the candidates in
the maximization defining $\MAX$. It suffices to show that $\mathrm{DP}_1(I, \mathcal{A}) \leq
\mathrm{DP}_1(\mathbf{0}, \mathcal{A})$ for every $I \in \mathcal{V}$, which then gives
$\MAX = \max_I \mathrm{DP}_1(I, \mathcal{A}) \leq \mathrm{DP}_1(\mathbf{0}, \mathcal{A}) = \OPT$.

Fix any $I \in \mathcal{V}$. Note $\mathbf{0} \leq I$ componentwise. Let $\pi^{(I)}$ be an
optimal policy starting from $I$, with decision tree $\mathcal{T}^{(I)}$. Construct a policy
$\pi^{(\mathbf{0})}$ starting from $\mathbf{0}$ that uses the same decision tree
$\mathcal{T}^{(I)}$ and takes the same sequence of actions, with shared values $v_i$ at every
node. The transition function $f$ depends only on the current state and the observed value of
the opened box (not on the history), so executing the same action with the same observed
value is well-defined regardless of starting state.

We claim by induction on $t$ that $\av^{(\mathbf{0})}_t \leq \av^{(I)}_t$ componentwise. The
base case $t = 1$ holds by assumption. For the inductive step, both policies take the same
action $a_t$ at step $t$. If $a_t = a^0_i$, both observe the same $v_i$; the state updates
$\sort(\ldots, \max\{(\av^{(\mathbf{0})}_t)_k, v_i\})$ and $\sort(\ldots,
\max\{(\av^{(I)}_t)_k, v_i\})$ preserve componentwise comparison by monotonicity of sorted
insertion. The same applies to $a^1_i$ (inserting $\E[v_i]$ into both) and to $\mathrm{end}$.

At each step $t$ with action $a_t$, the marginal reward $g(\av_t, a_t)$ depends on the state
$\av_t$ only through $\alpha_k = \min(\av_t)$, and is non-increasing in $\alpha_k$ by \Cref{lem:g-monotone}. Since $(\av^{(\mathbf{0})}_t)_k \leq (\av^{(I)}_t)_k$ at every $t$ (the
$k$-th order statistic is monotone componentwise), $\pi^{(\mathbf{0})}$ collects weakly more
marginal reward than $\pi^{(I)}$ at every step, under the coupling. Therefore
\[
  \E\!\left[\sum_t g(\av^{(\mathbf{0})}_t, a_t)\right]
  \;\geq\; \E\!\left[\sum_t g(\av^{(I)}_t, a_t)\right]
  \;=\; \mathrm{DP}_1(I, \mathcal{A}).
\]
Since the left-hand side is the expected total reward of \emph{some} policy starting from
$\mathbf{0}$, it is $\leq \mathrm{DP}_1(\mathbf{0}, \mathcal{A}) = \OPT$. Thus
$\mathrm{DP}_1(I, \mathcal{A}) \leq \OPT$. Taking max over $I$:
$\MAX \leq \OPT$, so $\MAX = \OPT$.
\end{proof}

\subsection{Proofs for \texorpdfstring{\Cref{sec:ptas:tools}}{thresholds, regimes, and the proxy}}\label{app:ptas:small}

\begin{restatable}[per-box bound for \kPNOI]{lemma}{rsLemKwwK}\label{lem:kww-k}
For any policy producing inspection and selection indicators $\mathbb{I}_i$ and $\mathbb{A}_i$,
let $\tilde\kappa_i = \kappa_i$ if $\mathbb{I}_i = 1$ and $\tilde\kappa_i = \E[v_i]$ if
$\mathbb{I}_i = 0$. Then
\[
  \E\!\left[\sum_{i} \mathbb{A}_i v_i - \sum_i \mathbb{I}_i c_i\right]
  \;\leq\; \E\!\left[\sum_i \mathbb{A}_i \tilde\kappa_i\right].
\]
\end{restatable}

\begin{proof}
Following~\cite[Lemma~4]{BeyhaghiK19}, we argue box by box, conditioning on $\mathbb{I}_i$; the argument operates per box and is unaffected by the number of entries the policy fills.

When $\mathbb{I}_i = 0$: $\mathbb{A}_i$ is independent of $v_i$ (the value was never
inspected), so $\E[\mathbb{A}_i v_i \mid \mathbb{I}_i = 0] = \E[\mathbb{A}_i \mid \mathbb{I}_i
= 0] \cdot \E[v_i] = \E[\mathbb{A}_i \tilde\kappa_i \mid \mathbb{I}_i = 0]$.

When $\mathbb{I}_i = 1$: using $\kappa_i = v_i - (v_i - \sigma_i)^+$,
\begin{align*}
  \E[\mathbb{A}_i v_i - c_i \mid \mathbb{I}_i = 1]
  &= \E[\mathbb{A}_i \kappa_i + \mathbb{A}_i(v_i - \sigma_i)^+ - c_i \mid \mathbb{I}_i = 1] \\
  &\leq \E[\mathbb{A}_i \kappa_i + (v_i - \sigma_i)^+ - c_i \mid \mathbb{I}_i = 1] \\
  &= \E[\mathbb{A}_i \tilde\kappa_i \mid \mathbb{I}_i = 1].
\end{align*}
The last step uses $\E[(v_i - \sigma_i)^+ - c_i] = 0$ by the definition of $\sigma_i$.
Integrating over $\mathbb{I}_i$ gives the lemma.
\end{proof}

\rsLemConstantFactor*

\begin{proof}
By \Cref{lem:kww-k}, any policy's expected utility is bounded by
$\E[\sum_i \mathbb{A}_i \tilde\kappa_i]$ where $\tilde\kappa_i = \kappa_i$ if box $i$ is
opened ($\mathbb{I}_i = 1$) and $\tilde\kappa_i = \E[v_i]$ otherwise. Split the
selection indicators by inspection status:
$\mathbb{A}_i = \mathbb{A}_i \mathbb{I}_i + \mathbb{A}_i (1 - \mathbb{I}_i)$. Then
\[
  \E\!\left[\sum_i \mathbb{A}_i \tilde\kappa_i\right]
  = \E\!\left[\sum_i \mathbb{A}_i \mathbb{I}_i \kappa_i\right]
  + \E\!\left[\sum_i \mathbb{A}_i (1 - \mathbb{I}_i) \E[v_i]\right].
\]
Each sum has at most $k$ non-zero terms (since $\sum_i \mathbb{A}_i \leq k$). The first is
bounded by $W(\M,\zv)$: it has at most $k$ nonzero terms, each a capped value, so pointwise it is at most $\textstyle\sum\topk( \{\kappa_i\}_{i \in \M})$, whose expectation is $W(\M,\zv)$ by \Cref{fact:weitzman}. The second is bounded by the top-$k$ of $\E[v_i]$, which is $\OPT_C$. Hence the total is $\leq W(\M,\zv) + \OPT_C$. For the upper bound, $W(\M,\zv)$ and $\OPT_C$ are the expected utilities of two feasible \kPNOI\ policies, so each is at most $\OPT$; hence $W(\M,\zv) + \OPT_C \leq 2\OPT$.
\end{proof}

\rsLemLargeRegime*

\begin{proof}
A policy that claims box $i$ closed and stops has expected utility $\E[v_i]$, so $\E[v_i] \leq \OPT$. Also, for any $\varepsilon < 1$, the definition of $\theta$ and the assumption $\alpha_k \geq \theta$ give $\OPT \leq \varepsilon\theta < \theta \leq \alpha_k$. Chaining the inequalities gives $\E[v_i] < \alpha_k$ for every box $i$. Hence a box claimed closed is never among the $k$ values selected, so deleting every closed claim from an optimal continuation does not change its expected utility. Without closed claims, the continuation is the problem with obligatory inspection from $\av$, for which the generalized Weitzman policy is optimal (\Cref{fact:weitzman}). In particular, this policy opens box $i$ only if $\sigma_i \geq \alpha_k$.
\end{proof}

\rsLemRemainingUtility*

\begin{proof}
By \Cref{lem:large-regime-behavior}, some optimal continuation claims no box closed, so it is a policy with obligatory inspection from $\av$. By \Cref{fact:weitzman}, its optimal expected utility, counting the entries of $\av$ as observed values, is $\E[\sum_{j} \widetilde\alpha_j]$. By \Cref{cl:telescope}, whose proof applies from any starting state, the total reward of a continuation is its utility minus $\sum_j \alpha_j$.
\end{proof}

\rsCorFBound*

\begin{proof}
By \Cref{lem:F-lower}, $(1 - O(\varepsilon))\,\Phi(\M, \av) \leq G^{\mathrm{W}}(\M, \av)$. Since $\alpha_k \geq \theta$, $G^{\mathrm{W}}(\M, \av)$ is the optimal expected total reward of the dynamic program from $\av$ with all actions available (\Cref{lem:remaining-utility}), so it is at most $\MAX$, and $\MAX = \OPT$ by \Cref{lem:MAX-equals-OPT}. Hence $\Phi(\M, \av) \leq \OPT / (1 - O(\varepsilon)) = (1 + O(\varepsilon))\OPT$ for small $\varepsilon$. In particular, $\Phi(\M, \av) \leq O(\OPT)$.
\end{proof}

The bound \eqref{eq:compete} controls only $\E[\min(k, N)]$. The proof of \Cref{lem:cont-round} in \Cref{app:ptas:together} also needs the untruncated count.

\begin{claim}[Expected number of competing boxes]\label{cl:expected-N}
Let $\av$ be a state with $\alpha_k \geq \theta$, let $\U$ be the remaining boxes, and set
$N := |\{i \in \U : \kappa_i > \alpha_k\}|$. If $\varepsilon \leq 1/2$ then
$\E[N] \leq 2\varepsilon$.
\end{claim}

\begin{proof}
Write $p_i := \Pr[\kappa_i > \alpha_k]$. The values are independent, so
$\Pr[N = 0] = \prod_{i \in \U}(1 - p_i)$, while \Cref{cl:markov} applied to
\eqref{eq:compete} with $j = 1$ gives $\Pr[N = 0] \geq 1 - \varepsilon$. Using
$p \leq -\ln(1 - p)$,
\[
  \E[N] \;=\; \sum_{i \in \U} p_i \;\leq\; -\sum_{i \in \U}\ln(1 - p_i)
  \;=\; -\ln\Pr[N = 0] \;\leq\; -\ln(1 - \varepsilon) \;\leq\; 2\varepsilon . \qedhere
\]
\end{proof}

\subsection{Proofs for \texorpdfstring{\Cref{sec:ptas:disc}}{the discretization}}\label{app:ptas:grid}

\rsClNumGrid*

\begin{proof}
The equalities hold by construction, and the last step drops by at most $\varepsilon\OPT$, because the construction stops once $\varphi(\theta_l) \leq \varepsilon\OPT$ and $\varphi(\theta_m) = 0$. Each step before the last consumes $\varepsilon\OPT$ of a quantity that starts at $\varphi(\theta) \leq (1 + O(\varepsilon))\OPT$, by \Cref{cl:F-bound}, and never goes below $0$, so $m \leq (1 + O(\varepsilon))/\varepsilon + 2 = O(1/\varepsilon)$.
\end{proof}

\begin{claim}[Computing the discretization]\label{cl:compute-disc}
Let $s$ be the total support size of the distributions $F_i$. For fixed $\varepsilon$, the reservation values $\sigma_i$, the quantities $W(\M,\zv)$ and $\OPT_C$, the threshold $\theta$, the points $\theta_1, \ldots, \theta_m$ of \Cref{def:large-grid}, and the distributions of $w_i$ and $D^L(w_i)$ can be computed in time polynomial in $n$ and $s$.
\end{claim}

\begin{proof}
The maps $\sigma \mapsto \E[(v_i - \sigma)^+]$ and $x \mapsto \varphi(x) = \sum_{i \in \M} \E[(\kappa_i - x)^+]$ are continuous, non-increasing, and piecewise linear, with breakpoints at the support points of $v_i$ and of the $\kappa_i$, respectively. To find where such a map takes a given value, it suffices to evaluate it at all breakpoints and solve one linear equation on the right piece. This gives each $\sigma_i$ (if $c_i > \E[v_i]$, then $\sigma_i = \E[v_i] - c_i < 0$), and, once $\theta$ is known, each $\theta_{l+1}$ from $\theta_l$; there are $m = O(1/\varepsilon)$ of them by \Cref{cl:num-grid-points}. $\OPT_C$ is obtained by sorting the $\E[v_i]$. For $W(\M,\zv)$, \Cref{fact:weitzman} gives $W(\M,\zv) = \E[\sum \topk( \{\kappa_i\}_{i \in \M})] = \int_0^\infty \E[\min\{k, N(t)\}]\,dt$, where $N(t)$ is the number of boxes with $\kappa_i > t$. $N(t)$ is constant between consecutive support points of the $\kappa_i$, and on each such interval its distribution, truncated at $k$, is computed by the standard dynamic program over the $n$ independent indicators in $O(nk)$ time. This gives $\theta = (W(\M,\zv) + \OPT_C)/\varepsilon$. Finally, $w_i$ and $D^L(w_i)$ are deterministic functions of $v_i$, so their distributions are obtained by mapping each support point, and $b_i = D^S(\E[v_i])$.

\end{proof}

\begin{remark}[The top level]\label{rem:top}
An entry holding $\top$ records only that its raw value exceeded every reservation value. This loses nothing, for three reasons. First, the total reward on $\inst^{SL}$ is collected through $g$ from the \emph{raw} realizations (\Cref{def:ISL}), so an entry's stored level never has to reproduce its value. Second, $\top$ is above every $\theta_l$, so $D^L(v) \geq v$ continues to hold for every $v$, which is all \Cref{cl:undo-rounding} uses. Third, $g$ and $\Phi$ read the state only through $\alpha_k$ (\Cref{lem:g-monotone}, \Cref{def:F}), so a $\top$ entry is invisible until it becomes the floor, which happens only when \emph{every} entry is $\top$. In that state $\Phi = 0$ and every action has $g \leq 0$, so by \Cref{lem:nonneg} the optimal continuation takes none: the state is absorbing with continuation value $0$. Accordingly $\top$ is a grid point, so the
hypothesis of \Cref{lem:cont-round} that every entry is a grid point is preserved under $D^L$, and the large levels number $m + 1 = O(1/\varepsilon)$, leaving the count of
\Cref{sec:ptas:together} unchanged.
\end{remark}

\subsection{Proofs for \texorpdfstring{\Cref{sec:ptas:together}}{the analysis for bounded k}}\label{app:ptas:together}

\begin{lemma}[Transitions and marginal rewards of $\inst^S$ and $\inst^{SL}$]\label{lem:transitions}
For $J \in \{\inst^S, \inst^{SL}\}$:
(a) every action replaces a state $\av$ of $J$ by $\topk(\av \cup \{x\})$ for a value $x$ that does not depend on $\av$;
(b) $f_J(\av, a) \geq \av$, and $f_J(\av, a)$ is monotone in $\av$;
(c) $g_J$ depends on $\av$ only through $\alpha_k$, and is non-increasing in it;
(d) $g^{SL} = g^S$, and $f^{SL}(\av', a) \geq f^S(\av, a)$ componentwise whenever $\av' \geq \av$, for the same action and realization;
(e) if every entry of $\av$ is a small grid point or some $\theta_l$, then $f^{SL}(\av, a)$ is the entrywise $D^L$-rounding of $f^S(\av, a)$.
\end{lemma}

\begin{proof}
(a) By \Cref{def:IS,def:ISL}, $x$ is $w_i$ or $D^L(w_i)$ for an open action and $b_i$ for a closed claim, and $\mathrm{end}$ leaves the state unchanged. Since $\sort(\alpha_1, \ldots, \alpha_{k-1}, \max\{\alpha_k, x\}) = \topk(\av \cup \{x\})$, (a) follows.
(b) Inserting a value and keeping the top $k$ never decreases an entry, and is monotone in $\av$.
(c) $g^S$ has the formulas of \Cref{tab:ssdp-mapping} with $w_i$ and $b_i$ in place of $v_i$ and $\E[v_i]$, so the proof of \Cref{lem:g-monotone} applies; and $g^{SL} = g^S$.
(d) The first part is \Cref{def:ISL}. For the second, $D^L(w) \geq w$ for every value $w$ that enters the state, since $D^L$ is the identity below $\theta$ and rounds up above it, and $\topk(\av \cup \{x\})$ is monotone in both $\av$ and $x$.
(e) $D^L$ is the identity below $\theta$ and maps each $\theta_l$ to itself, so it fixes every entry of $\av$. Then $f^S$ and $f^{SL}$ insert $w_i$ and $D^L(w_i)$ into the same tuple, and $D^L$ is monotone.
\end{proof}

$\inst^S$ is a \kPNOI\ instance except that the closed-claim constant $b_i$ need not equal the mean of $w_i$. The results we apply to $\inst^S$ hold there nonetheless.

\begin{claim}[$\inst^S$ in the large regime]\label{cl:IS}
(i) For every policy on $\inst^S$, the total reward equals $\sum_{j} \alpha_j^{\mathrm{final}} - \sum_{i : \mathbb{I}_i = 1} c_i$.
(ii) For every state $\av$ with $\alpha_k \geq \theta$, \Cref{lem:large-regime-behavior} holds on $\inst^S$.
(iii) For every state $\av$ with $\alpha_k \geq \theta$ and every set $\U$ of remaining boxes, $\Phi(\U, \av)$ and $G^{\mathrm{W}}(\U, \av)$ take the same values on $\inst^S$ as on $\inst$.
\end{claim}

\begin{proof}
(i) The proof of \Cref{cl:telescope} uses only that the marginal reward is the increase in the sum of the state, which holds on $\inst^S$. (ii) The proof of \Cref{lem:large-regime-behavior} uses only that every closed-claim constant is below $\alpha_k$, and $b_i \leq \E[v_i] \leq \varepsilon\theta < \theta \leq \alpha_k$. (iii) $w_i$ and $v_i$ differ only below $\theta$. Hence for $\sigma \geq \theta$, $(w_i - \sigma)^+ = (v_i - \sigma)^+$, so a box with reservation value at least $\theta$ has the same reservation value on both. For $a \geq \theta$, $(\min\{w_i, \sigma_i\} - a)^+ = (\min\{v_i, \sigma_i\} - a)^+$, so such a box also has the same capped excess over every large floor. Conversely, $w_i \leq v_i$ gives $\E[(w_i - \sigma)^+] \leq \E[(v_i - \sigma)^+]$ for every $\sigma$, so the reservation value of box $i$ on $\inst^S$ is at most $\sigma_i$, and a box with $\sigma_i < \theta$ has reservation value below $\theta$ on both. A box with reservation value below $\theta$ contributes nothing to $\Phi(\U, \av)$ or $G^{\mathrm{W}}(\U, \av)$ on either.

\end{proof}

\rsLemCondSL*

\begin{proof}
Every value an entry can take on $\inst^{SL}$ is one of the
$O(1/\varepsilon^2)$ small grid points, one of the $m = O(1/\varepsilon)$ large levels
$\theta_1, \ldots, \theta_m$, or $\top$ (\Cref{def:ISL}). A state of $\inst^{SL}$ is therefore a sorted $k$-tuple over $L = O(1/\varepsilon^2)$
levels, i.e., a size-$k$ multiset over $L$ values, of which there are
$\binom{L + k - 1}{k} = O(L^k) = O(\varepsilon^{-2k})$. This is constant for
constant $k$ and fixed $\varepsilon$, so Condition (C1) holds for $\inst^{SL}$. The proofs of \Cref{lem:cond2,lem:nonneg,lem:MAX-equals-OPT} use only properties (a)--(c) of \Cref{lem:transitions} for the SSDP of \Cref{tab:ssdp-mapping}, and these hold for $\inst^{SL}$ by that lemma. The same proofs therefore apply, and give (C2)--(C4) and $\MAX^{SL} = \OPT^{SL}$.
\end{proof}

\rsLemDiscS*

\begin{proof}

Every value drops by at most the grid width, so the sum of the final top $k$ drops by at
most $k$ times that width, however many times entries were improved along the way.

Fix a deterministic optimal policy $\pi$ on $\inst$ with decision tree $\mathcal{T}$, and
construct a randomized $S$-discretized policy $\pi^S$ that simulates $\pi$ on $\inst^S$: whenever
$\pi^S$ observes an $S$-discretized value $D^S(v_i)$ for a small value, it samples $v_i$
from $F_i$ conditioned on $D^S(v_i)$, then feeds the sampled value to $\pi$ to choose the
next action. By construction, $\pi^S$ has the same decision-tree structure as $\pi$ and reaches
each node with the same probability.

The two policies execute identical actions and pay identical inspection costs; they differ only
in the values entered into the state, each small value $v$ being replaced by
$D^S(v) \in [v - \delta,\, v]$ with $\delta := \theta\varepsilon^2$. ( A closed claim on $\inst^S$ contributes the grid point
$D^S(\E[v_i]) \in [\E[v_i] - \delta,\, \E[v_i]]$, so it too is an entry decreased by at most
$\delta$, and the comparison below covers closed claims as well.) Rather than counting rounding events, we compare the two
final tuples.

For a finite multiset $x$ of nonnegative reals let $T_k(x)$ be the sum of its $k$ largest
entries. If every entry is decreased by at most $\delta$, then
\begin{equation}\label{eq:topk-lip}
  0 \;\leq\; T_k(x) - T_k\bigl(D^S(x)\bigr) \;\leq\; k\delta :
\end{equation}
the lower bound holds because $D^S(x) \leq x$ entrywise, and the upper bound because the $k$
entries realizing $T_k(D^S(x))$ sit in $x$ with values larger by at most $\delta$ each.
Crucially, \eqref{eq:topk-lip} involves only the $k$ entries that survive to the end, so it is
insensitive to how many times an entry was improved along the way.

By \Cref{cl:telescope} on $\inst$, and by \Cref{cl:IS}(i) on $\inst^S$, the total reward of each execution is $T_k$ of its own multiset of
entered values, minus inspection costs, and the costs agree under the coupling. Taking
expectations and applying \eqref{eq:topk-lip} pointwise,
\[
  \util(\pi, \inst) - \util(\pi^S, \inst^S) \;\leq\; k\delta \;=\; k\theta\varepsilon^2
  \;=\; O(k\varepsilon)\cdot\OPT,
\]
using $\theta = \Theta(\OPT/\varepsilon)$.

For the reverse direction, fix any $S$-discretized policy $\pi^S$. Its decision tree on $\inst$
is identical to its decision tree on $\inst^S$ (the policy's actions depend only on
$S$-discretized values, which are deterministic functions of raw values), and each node
is reached with the same probability. At each small-value event, $v_i \geq D^S(v_i)$
pointwise, so the per-node reward in $\inst$ weakly exceeds that in $\inst^S$. Summing across nodes,
$\util(\pi^S, \inst) \geq \util(\pi^S, \inst^S)$.
\end{proof}

\rsLemMixedPhase*

\begin{proof}
While a state is not fully large, its floor is small, so only a small entry is ever replaced. A large entry, once entered, therefore stays until the state becomes fully large. $D^L$ is the identity below $\theta$ and maps values at least $\theta$ to values at least $\theta$. So, by induction on $t$, $\av_t$ and $\av^{SL}_t$ have the same small entries, and the large entries of $\av^{SL}_t$ are the $D^L$-roundings of those of $\av_t$. In particular the two have the same number of large entries and the same floor, and the two marginal rewards agree by \Cref{lem:transitions}(c). The number of large entries reaches $k$ on both at the same step, and then every entry of $\av^{SL}_{t^*}$ is the $D^L$-rounding of the corresponding entry of $\av_{t^*}$.
\end{proof}

By \Cref{lem:remaining-utility} and \Cref{cl:IS}(ii)--(iii), $G_J(\U, \av) = G^{\mathrm{W}}(\U, \av)$ for $J \in \{\inst, \inst^S\}$ and every state $\av$ with $\alpha_k \geq \theta$. On $\inst^{SL}$ there is no such closed form, since there the transition and the marginal reward differ.

\rsLemContRound*

\begin{proof}
Put $\Lambda(\U,\av) := G_{\inst^S}(\U,\av) - G_{\inst^{SL}}(\U,\av)$ and
$\mu(\U, b) := \sum_{i \in \U}\Pr[\kappa_i > b]$, so that
$\mu(\U,\alpha_k) = \E[N]$ for $N$ as in \Cref{cl:expected-N}. Let
\[
  \Delta \;:=\; \sup\bigl\{\, G_{\inst^S}(\U', \av') - G_{\inst^S}(\U', {\av'}^{SL}) \,\bigr\},
\]
the supremum over all $\U'$ and all fully-large $\av'$, where ${\av'}^{SL} := D^L(\av')$ is the
componentwise rounding of $\av'$ to the grid.

\emph{A uniform bound on a single rounding.}
Both $\av'$ and ${\av'}^{SL}$ are fully large, so by \Cref{lem:large-regime-behavior} the
continuation value $G_{\inst^S}$ coincides at both states with the Weitzman continuation gain
$G^{\mathrm{W}}$ of \Cref{def:W} (on $\inst^S$ by the identity above), and \Cref{prop:F-upper} and
\Cref{lem:F-lower} apply, giving
\begin{align*}
  G_{\inst^S}(\U', \av') - G_{\inst^S}(\U', {\av'}^{SL})
  &\leq \Phi(\U', \av') - (1 - O(\varepsilon))\Phi(\U', {\av'}^{SL}) \\
  &= \bigl[\Phi(\U', \av') - \Phi(\U', {\av'}^{SL})\bigr]
     + O(\varepsilon)\,\Phi(\U', {\av'}^{SL}) .
\end{align*}
The floors of $\av'$ and ${\av'}^{SL}$ lie in a common grid cell, so the bracket is at most
$\varepsilon\OPT$ by \Cref{cl:num-grid-points}, and
$\Phi(\U', {\av'}^{SL}) \leq \Phi(\M, {\av'}^{SL}) = O(\OPT)$ by \Cref{cl:F-bound}. Hence
\begin{equation}\label{eq:one-rounding}
  \Delta \;=\; O(\varepsilon)\cdot\OPT ,
\end{equation}
uniformly in $\U'$ and $\av'$. We now turn this into a bound on the whole continuation.

\emph{The recursion.} We prove
$\Lambda(\U,\av) \leq \Delta\cdot\mu(\U,\alpha_k)$ by induction on $|\U|$. If
$\U = \varnothing$ both continuations are $0$. Otherwise let $a^*$ attain the maximum in the
Bellman equation for $G_{\inst^S}(\U,\av)$. If $a^* = \mathrm{end}$ the two values agree;
otherwise, by \Cref{lem:large-regime-behavior} (on $\inst^S$ by \Cref{cl:IS}(ii)), $a^*$ opens a box $i$ with
$\sigma_i \geq \alpha_k$. Both sit at the same state $\av$ and both
compute the marginal reward from the same value $w_i$ (\Cref{lem:transitions}(d)), so $g$ cancels. In this regime, $w_i$ and $v_i$ give the same marginal reward: $\sigma_i \geq \alpha_k \geq \theta$, and $w_i = v_i$ if $v_i \geq \theta$, while if $v_i < \theta$, both are below $\alpha_k$ and the marginal reward is $-c_i$. (This agrees with \cite{FuLL23}, whose marginal reward also uses the value before large-value rounding.)

Taking $a^*$ on the rounded side is feasible and therefore lower-bounds $G_{\inst^{SL}}$, giving
\[
  \Lambda(\U,\av) \;\leq\; \E\Bigl[\,
    \underbrace{G_{\inst^S}(\U\!\setminus\! i, \av^{+}) - G_{\inst^S}(\U\!\setminus\! i, \av^{+,SL})}
      _{\text{one-step rounding}}
    \;+\; \Lambda\bigl(\U\!\setminus\! i, \av^{+,SL}\bigr)\Bigr],
\]
where $\av^{+} = f^S(\av, a^*)$ and $\av^{+,SL}$ is its rounding, $\av^{+,SL} = f^{SL}(\av, a^*)$ (\Cref{lem:transitions}(e)). Every entry of
$\av$ is already a grid point, so $\av^{+,SL}$ differs from $\av^{+}$ only when
the step displaced the floor, that is only on the event $v_i > \alpha_k$, which, since
$\sigma_i \geq \alpha_k$, is exactly the event $\kappa_i > \alpha_k$. On that
event the one-step term is at most $\Delta$ by \eqref{eq:one-rounding}; off it, it is $0$. Hence
\[
  \Lambda(\U,\av) \;\leq\; \Delta\cdot\Pr[\kappa_i > \alpha_k]
    \;+\; \E\bigl[\Lambda(\U\!\setminus\! i, \av^{+,SL})\bigr].
\]
The floor is non-decreasing along the execution and $\mu(\U',\cdot)$ is non-increasing in its
second argument, so the inductive hypothesis bounds the second term by
$\Delta\cdot\mu(\U\setminus i,\alpha_k)
 = \Delta\bigl(\mu(\U,\alpha_k) - \Pr[\kappa_i > \alpha_k]\bigr)$. Adding the two
displays completes the induction.

\emph{Conclusion.} By \Cref{cl:expected-N}, $\mu(\U,\alpha_k) = \E[N] \leq
2\varepsilon$, so $\Lambda(\U,\av) \leq 2\varepsilon\cdot O(\varepsilon)\OPT
= O(\varepsilon^{2})\OPT$.
\end{proof}

\rsLemDiscLoss*

\begin{proof}

We split the loss at $\inst^{S}$:
\[
  \OPT_{\inst} - \OPT_{\inst^{SL}}
  \;=\; \underbrace{\bigl(\OPT_{\inst} - \OPT_{\inst^{S}}\bigr)}_{\text{small values}}
  \;+\; \underbrace{\bigl(\OPT_{\inst^{S}} - \OPT_{\inst^{SL}}\bigr)}_{\text{large values}} .
\]

\emph{First hop: small values.}
\Cref{lem:disc-S} gives $\OPT_{\inst} - \OPT_{\inst^{S}} \leq k\theta\varepsilon^{2}
= O(k\varepsilon)\OPT$, by the final-tuple comparison \eqref{eq:topk-lip}.

\emph{Second hop: large values.}
The instances $\inst^{S}$ and $\inst^{SL}$ differ only in that the latter rounds values at or above
$\theta$ by $D^L$ before entering them into the state. Let $\pi^{*}$ be optimal on $\inst^{S}$ and
construct a policy $\pi^{SL}$ on $\inst^{SL}$ as follows: up to the first fully-large time $t^*$,
simulate $\pi^{*}$ step by step, which is possible since both instances reveal the same values $w_i$; at $t^*$, hand off to an optimal continuation of the discretized process.

By \Cref{lem:phase-decomp}, under this coupling the two executions take the same actions,
rounding preserves the small/large split, the number of large entries agrees at every step, and therefore $t^*$
is the same on both instances. For $t < t^*$ the floor is a small entry on both sides and is
rounded identically, so
\[
  g\bigl(\av_t, a_t; w_t\bigr) \;=\; g\bigl(\av^{SL}_t, a_t; w_t\bigr)
  \qquad (t < t^*),
  \qquad\text{hence}\qquad
  \sum_{t < t^*} g(\av_t, a_t; w_t) \;=\; \sum_{t < t^*} g(\av^{SL}_t, a_t; w_t).
\]
 Consequently
\[
  \OPT_{\inst^{S}} - \util\bigl(\pi^{SL}, \inst^{SL}\bigr)
  \;\leq\; \E\Bigl[\,\1\{t^* < \infty\}\bigl(
     G_{\inst^{S}}(\U_{t^*}, \av_{t^*}) - G_{\inst^{SL}}(\U_{t^*}, \av^{SL}_{t^*})\bigr)\Bigr],
\]
where $\U_{t^*}$ is the set of boxes still unopened at time $t^*$. If the execution terminates
before becoming fully large, there is no continuation term at all.

It remains to bound the integrand. In the mixed phase only $\alpha_k$ is ever replaced, so an
entry that has risen above $\theta$ is never touched again and holds $D^L(v)$ for its own raw
value $v$; since $D^L$ is monotone, $\av^{SL}_{t^*} = D^L(\av_{t^*})$ componentwise and the two
floors at $t^*$ lie in a common grid cell. Splitting at $G_{\inst^{S}}(\U_{t^*},\av^{SL}_{t^*})$,
\begin{align*}
  G_{\inst^{S}}(\U_{t^*}, \av_{t^*}) - G_{\inst^{SL}}(\U_{t^*}, \av^{SL}_{t^*})
  &= \underbrace{\bigl[G_{\inst^{S}}(\U_{t^*}, \av_{t^*}) - G_{\inst^{S}}(\U_{t^*}, \av^{SL}_{t^*})\bigr]}
      _{\text{change to the starting tuple}} \\
  &\quad + \underbrace{\bigl[G_{\inst^{S}}(\U_{t^*}, \av^{SL}_{t^*}) - G_{\inst^{SL}}(\U_{t^*}, \av^{SL}_{t^*})\bigr]}
      _{\text{effect of all future rounding}} .
\end{align*}
The first bracket is at most $\Delta = O(\varepsilon)\OPT$ by \eqref{eq:one-rounding}.

Note that at $t^*$ all $k$ entries are rounded at once, not just the floor; this is covered because $\Phi$ reads the state only through $\alpha_k$ (\Cref{def:F}), so the $\Phi$-comparison in \eqref{eq:one-rounding} depends on the two floors alone, and these lie in a common grid cell. Further, the second is at most $O(\varepsilon^{2})\OPT$ by \Cref{lem:cont-round}. Hence
\[
  \OPT_{\inst^{S}} - \OPT_{\inst^{SL}} \;\leq\; O(\varepsilon)\cdot\OPT
  .
\]

\emph{Combining.}
\[
  \OPT_{\inst} - \OPT_{\inst^{SL}} \;\leq\; O(k\varepsilon)\OPT + O(\varepsilon)\OPT
  \;=\; O(k\varepsilon)\cdot\OPT ,
\]
which is $O(\varepsilon)\OPT$ for constant $k$. Note that neither hop counts rounding events:
the first compares final tuples and the second is carried by \Cref{lem:cont-round}.

\end{proof}

\begin{claim}[Running a policy for $\inst^{SL}$ on $\inst^S$]\label{cl:SL-to-S}
For every policy $\pi$ for $\inst^{SL}$, $\util(\pi, \inst^S) \geq \util(\pi, \inst^{SL})$.
\end{claim}

\begin{proof}

 Fix a policy $\pi$ for $\inst^{SL}$, whose decisions
read the discretized state. Run $\pi$ on $\inst^{S}$, coupling the two executions by giving
them the same realizations and letting $\pi$ choose from the $\inst^{SL}$ state in both; on
$\inst^{S}$ it maintains that state internally, which it can, since every discretized entry is
a deterministic function of an observation. The two executions therefore take the same actions
and reach each node of the same decision tree with the same probability. Write $\av_t$ for the
$\inst^{S}$ state and $\av^{SL}_t$ for the $\inst^{SL}$ state.

We claim $\av^{SL}_t \geq \av_t$ componentwise, by induction on $t$. Both start at
$\zv$. The inductive step is \Cref{lem:transitions}(d).

Hence $\alpha^{SL}_{k,t} \geq \alpha_{k,t}$ at every $t$, while both processes compute $g$
from the same $w_t$ (\Cref{def:ISL}). By \Cref{lem:g-monotone},
$g(\av_t, a_t) \geq g(\av^{SL}_t, a_t)$ pointwise. Summing, taking expectations, and
applying \Cref{cl:telescope} on $\inst^{S}$ (\Cref{cl:IS}(i)),
\[
  \util(\pi, \inst^{S}) \;=\; \E\Bigl[\sum_t g(\av_t, a_t)\Bigr]
  \;\geq\; \E\Bigl[\sum_t g(\av^{SL}_t, a_t)\Bigr],
\]
the right-hand side being the expected total reward of $\pi$ on $\inst^{SL}$.

\end{proof}

\section{Proofs for \texorpdfstring{\Cref{sec:structure}}{the structure of optimal policies}}\label{app:structure}\label{app:observations}

\subsection{An instance with \texorpdfstring{$\hk < k$}{k-hat < k}}\label{app:structure:second-counterexample}

\Cref{prop:gap} uses an instance with $\hk = k$ and an empty prefix. The following instance shows that the gap between the thresholds also appears with $\hk < k$ and a nonempty prefix. As in \Cref{sec:structure:two}, all values are computed exactly by dynamic programming and are rounded to four decimal places.

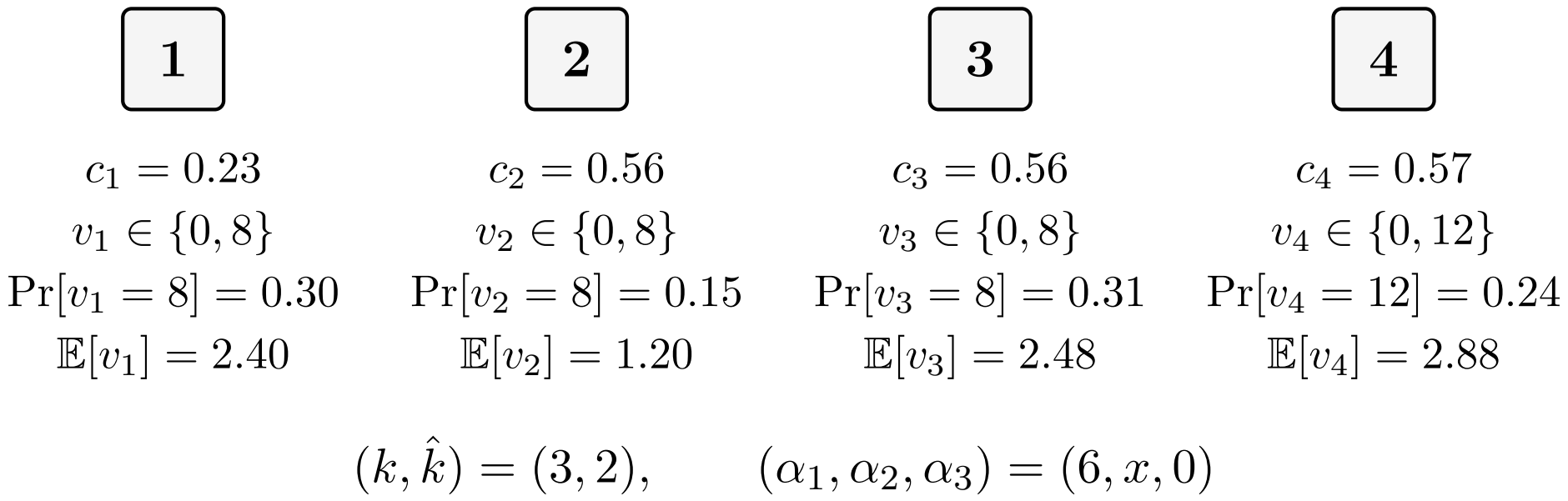
\begin{figure}[ht]
\centering
\begin{tikzpicture}[
    box/.style={draw, thick, rounded corners=2pt, fill=gray!8,
                minimum size=8mm, font=\large\bfseries},
    info/.style={font=\small, align=center}]
  \foreach \i/\c/\p/\q/\m [count=\j from 0] in
      {1/0.23/8/0.30/2.40, 2/0.56/8/0.15/1.20,
       3/0.56/8/0.31/2.48, 4/0.57/12/0.24/2.88}{
    \node[box] (b\i) at (3.2*\j, 0) {\i};
    \node[info, below=2mm of b\i]
      {$c_{\i} = \c$\\[2pt]
       $v_{\i} \in \{0, \p\}$\\[2pt]
       $\Pr[v_{\i} = \p] = \q$\\[2pt]
       $\mathbb{E}[v_{\i}] = \m$};
  }
\end{tikzpicture}

\medskip
$(k, \hk) = (3, 2), \qquad (\alpha_1, \alpha_2, \alpha_3) = (6, x, 0)$
\caption{The instance of \Cref{ex:structure:k3}.}
\label{fig:cex-k3-instance}
\end{figure}

\begin{example}\label{ex:structure:k3}
Let $k = 3$, $\hk = 2$, and $\U = \{1, 2, 3, 4\}$, with $c = (0.23, 0.56, 0.56, 0.57)$. The value $v_i$ is $p_i$ with probability $q_i$ and $0$ otherwise, where $(p_i, q_i)$ is $(8, 0.30)$, $(8, 0.15)$, $(8, 0.31)$, $(12, 0.24)$ (\Cref{fig:cex-k3-instance}). The prefix is $\alpha_1 = 6$; we vary the largest competing entry $\alpha_2 = x$ and keep $\alpha_3 = 0$.
\end{example}

\begin{proposition}\label{prop:gap-k3}
For $k = 3$ and $\hk = 2$, there are a set of boxes $\U$ and a prefix $\alpha_1$ with $\rho_2(\U, \alpha_1) < \tau_2(\U, \alpha_1)$; that is, the flatness threshold can be strictly smaller than the phase threshold also
when the prefix is nonempty and $\hk < k$.
\end{proposition}

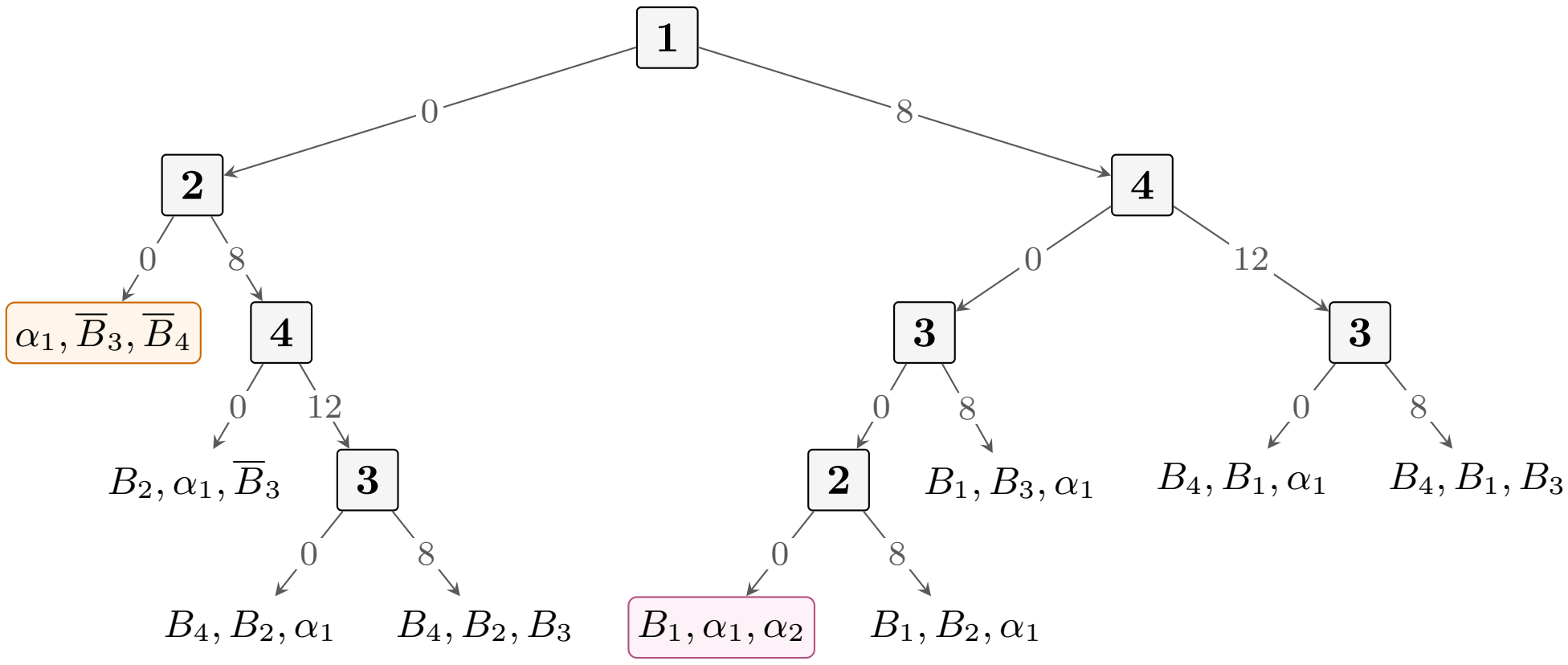
\begin{figure}[ht]
\centering
\begin{forest}
  for tree={
    draw, rounded corners=1pt, fill=gray!8, font=\small\bfseries,
    minimum size=1.3em, inner sep=1.5pt,
    l sep=7mm, s sep=4mm, edge={-stealth, gray!70!black},
  },
  leaf/.style={draw=none, fill=none, font=\footnotesize, inner sep=1pt},
  two/.style={leaf, draw=orange!80!black, fill=orange!8, rounded corners=2pt, inner sep=2pt},
  out/.style={leaf, draw=magenta!70!black, fill=magenta!6, rounded corners=2pt, inner sep=2pt},
  lab/.style={edge label={node[midway, fill=white, inner sep=1pt, font=\scriptsize]{#1}}},
  [1
    [2, lab=0
      [{$\alpha_1, \overline{B}_3, \overline{B}_4$}, two, lab=0]
      [4, lab=8
        [{$B_2, \alpha_1, \overline{B}_3$}, leaf, lab=0]
        [3, lab=12
          [{$B_4, B_2, \alpha_1$}, leaf, lab=0]
          [{$B_4, B_2, B_3$}, leaf, lab=8]
        ]
      ]
    ]
    [4, lab=8
      [3, lab=0
        [2, lab=0
          [{$B_1, \alpha_1, \alpha_2$}, out, lab=0]
          [{$B_1, B_2, \alpha_1$}, leaf, lab=8]
        ]
        [{$B_1, B_3, \alpha_1$}, leaf, lab=8]
      ]
      [3, lab=12
        [{$B_4, B_1, \alpha_1$}, leaf, lab=0]
        [{$B_4, B_1, B_3$}, leaf, lab=8]
      ]
    ]
  ]
\end{forest}
\caption{An optimal policy for the instance of
\Cref{fig:cex-k3-instance} at
$(\alpha_1, \alpha_2, \alpha_3) = (6, 0.7, 0)$. Inner nodes open the box shown,
edges carry the observed value, and leaves list the three selected items,
where $B_i$ is opened box~$i$ and $\overline{B}_i$ is box~$i$ claimed closed.
The policy uses both closed claims on one branch (orange) and collects
$\alpha_2$ on another (magenta).}
\label{fig:cex-k3}
\end{figure}

\begin{proof}
Consider \Cref{ex:structure:k3}. By direct computation,
$\rho_2(\U, 6) = \tfrac{1318}{1955} \approx 0.6742$ and
$\tau_2(\U, 6) = \tfrac{144849}{196690} \approx 0.7364$. For every
$\alpha_2 \in (\rho_2, \tau_2)$, every optimal policy claims two boxes closed
with positive probability, and the optimal utility is strictly larger than with
$\alpha_2 = 0$. The second closed claim is needed: at $\alpha_2 = 0.7$, the
optimal utility is $13.5785$, while with a budget of one closed claim it is
$13.5585$. \Cref{fig:cex-k3} shows an optimal policy at $\alpha_2 = 0.7$.
\end{proof}

At $\alpha_2 = 0.7$, the policy of \Cref{fig:cex-k3} claims boxes~$3$ and~$4$
closed if $v_1 = v_2 = 0$, and collects $\alpha_2$ if $v_1 = 8$ and
$v_4 = v_3 = v_2 = 0$; after $v_1 = 8$, opening box~$3$ before box~$4$ is also
optimal, and every optimal policy has both kinds of branch. As in
\Cref{ex:structure:four-box}, the first branch uses both closed claims, while
the second makes the optimal utility increase with $\alpha_2$.

\subsection{Proofs of the observations}

\paragraph{Existence of the thresholds.} The flatness threshold always exists, and the phase threshold exists whenever its defining set is nonempty. Specify policies by their actions at each observation history. With finite supports, there are finitely many deterministic policies, the expected utility of each is continuous in $x$, and holding a policy fixed does not change the probability with which it claims boxes closed. Hence both defining sets are closed: if, at each of a sequence of values converging to $x$, some optimal policy has the property, then one fixed deterministic policy does along a subsequence, and by continuity it is also optimal at $x$. Both sets are also bounded: the optimal utility is at least $x$, so it differs from its value at $0$ once $x$ is large, and if $x$ exceeds every mean, no optimal policy claims $\hk$ boxes closed, since selecting $x$ instead of one of them would increase the utility.

\rsObsDefer*

\begin{proof}
Claiming a box closed reveals no information and has no cost. Postponing a closed claim until just before the policy stops therefore leaves every later decision available, provided the box is not opened in the meantime, and leaves the final multiset of collected values unchanged. A policy that has claimed the box closed cannot open it, so the postponed policy takes the same actions on every other box. For the second part, a box claimed closed is one of the selected boxes. If its mean is below $\alpha_k$, selecting the entry $\alpha_k$ instead increases the utility, so a policy that claims such a box closed at a state reached with positive probability is not optimal.
\end{proof}

\begin{observation}\label{obs:monotone}
$\OPT(\U, \av, \hk)$ is nondecreasing in $\av$ and in $\hk$, and for all sorted vectors $\av$ and $\avp$, $|\OPT(\U, \av, \hk) - \OPT(\U, \avp, \hk)| \le \sum_{j=1}^k |\alpha_j - \alpha'_j|$.
\end{observation}

\begin{proof}
Let $\pi$ be an optimal policy for $\mathbf{P}(\U, \av, \hk)$, and let $\pi'$ be the policy for $\mathbf{P}(\U, \avp, \hk)$ that takes, at every history, the action that $\pi$ takes at the same history. For every realization of the values, $\pi'$ pays the same costs as $\pi$ and collects the same values, and only the observed values differ. Changing a single observed value by $\delta$ changes the sum of the $k$ largest collected values by at most $|\delta|$, and does not decrease it if $\delta \ge 0$. Hence $\pi'$ attains at least the utility of $\pi$ if $\avp \ge \av$, and at least that utility minus $\sum_{j=1}^k |\alpha_j - \alpha'_j|$ in general. This gives monotonicity in $\av$ and, applying the argument in both directions, the bound. Monotonicity in $\hk$ holds because every policy that claims at most $\hk$ boxes closed is also feasible with a larger budget.
\end{proof}

\begin{observation}\label{obs:graft}
Let $\pi$ be an optimal policy for $\mathbf{P}(\U, \av, \hk)$, and let $(\U', \avp, \hk')$ be a state that $\pi$ reaches with positive probability. Then the continuation of $\pi$ from this state is optimal for $\mathbf{P}(\U', \avp, \hk')$, and replacing it by any other optimal policy for $\mathbf{P}(\U', \avp, \hk')$ yields an optimal policy for $\mathbf{P}(\U, \av, \hk)$.
\end{observation}

\begin{proof}
Fix a history $h$ of $\pi$ of positive probability that ends in $(\U', \avp, \hk')$. Conditioned on $h$, the costs paid so far are fixed, the values of the boxes in $\U'$ have their original distributions since the boxes are independent, and only the values in $\avp$ and those collected later can be selected. Hence the utility of $\pi$ conditioned on $h$ equals the utility of its continuation after $h$ in $\mathbf{P}(\U', \avp, \hk')$ minus the costs paid so far, and the expected utility of $\pi$ is a weighted sum of this conditional utility, with weight $\Pr[h] > 0$, and terms that do not depend on the continuation after $h$. If the continuation were not optimal for $\mathbf{P}(\U', \avp, \hk')$, replacing it by an optimal policy would increase the utility of $\pi$, contradicting the optimality of $\pi$. Replacing it by any other optimal policy for $\mathbf{P}(\U', \avp, \hk')$ leaves the utility of $\pi$ unchanged.
\end{proof}

\subsection{Proofs for \texorpdfstring{\Cref{sec:structure:one}}{the phase structure with one closed claim}}

\rsLemMax*

\begin{proof}
We first show that $\OPT(\U, \av)$ is at least both terms of the maximum. Since $\av \ge (\av[1:k-1], 0)$ coordinatewise, \Cref{obs:monotone} gives $\OPT(\U, \av) \ge \OPT(\U, (\av[1:k-1], 0))$. Moreover, $\Wz(\U, \av)$ is the optimal utility over policies that claim no box closed, and every such policy is feasible for $\mathbf{P}(\U, \av)$, so $\OPT(\U, \av) \ge \Wz(\U, \av)$.

For the reverse inequality, we distinguish two cases. If some optimal policy of $\mathbf{P}(\U, \av)$ claims a box closed with positive probability, then $\OPT(\U, \av) = \OPT(\U, (\av[1:k-1], 0))$ by the phase flatness property of $\U$. Otherwise, fix an optimal policy $\pi$ of $\mathbf{P}(\U, \av)$; it claims a box closed only with probability $0$. Let $\pi'$ be the policy that follows $\pi$, except that wherever $\pi$ would claim a box closed, it stops instead. The two policies differ only on an event of probability $0$, so they have the same expected utility. Since $\pi'$ claims no box closed, its expected utility is at most $\Wz(\U, \av)$, and hence $\OPT(\U, \av) \le \Wz(\U, \av)$. In both cases $\OPT(\U, \av)$ is at most the maximum, which proves the first part.

For the second part, the first part shows that $\OPT(\U, \av) = \OPT(\U, (\av[1:k-1], 0))$ if and only if $\Wz(\U, \av) \le \OPT(\U, (\av[1:k-1], 0))$. Subtracting $\Wz(\U, (\av[1:k-1], 0))$ from both sides, the left side becomes $\psi_{\U}(\alpha_k)$ by \eqref{eq:psi}, and the right side becomes $\Delta(\U, \av[1:k-1])$ by the definition of the closing advantage. This gives the criterion.
\end{proof}

\rsLemDelta*

\begin{proof}
We prove this lemma and the phase flatness property together, by induction
on $|\U|$. For $\U = \emptyset$ both hold trivially, since $\Delta \equiv 0$,
and for $k = 1$ there is no prefix and this lemma is vacuous. For the
induction step, fix $\U$ and assume both statements for every proper subset
of $\U$. Below we prove this lemma for $\U$; the first step of the proof of
\Cref{lem:tau-rho} then proves the phase flatness property for $\U$,
which completes the step.

Consider the first action of an optimal policy for
$\mathbf{P}(\U, (\av'[1:k-1], 0))$.

\emph{It stops.} If it claims no box closed, then $\OPT(\U, (\av'[1:k-1], 0)) = \sum_l \alpha'_l \le \Wz(\U, (\av'[1:k-1], 0))$, so $\Delta(\U, \av'[1:k-1]) \le 0 \le \Delta(\U, \av[1:k-1])$, where the last inequality holds because policies that claim nothing closed are feasible. Otherwise, it claims closed a box $b$ of largest mean $m$, and
$\OPT(\U, (\av'[1:k-1], 0)) = \sum_l \alpha'_l + m$. By
\Cref{fact:weitzman}, $\Wz(\U, (\av'[1:k-1], 0))$ is at least the
prefix plus $M_{\U}$, so
\[
\Delta(\U, \av'[1:k-1]) \le m - \mathbb{E}[M_{\U}].
\]
Now start from $(\av[1:k-1], 0)$, claim $b$ closed, and run the generalized
Weitzman policy on the other boxes. By \Cref{fact:weitzman}, its expected utility is $\E[S]$, where $S$ is the sum of the $k$ largest among $\av[1:k-1]$, $0$, $m$, and $\kappa_j$ for $j \ne b$ (the extra $0$ is harmless, since the prefix and $m$ already give $k$ nonnegative values). Also by \Cref{fact:weitzman}, $\Wz(\U, (\av[1:k-1], 0)) = \E[T]$, where $T$ is the sum of the $k$ largest among $\av[1:k-1]$, $0$, and all $\kappa_j$. Fix a realization of the capped values. Since the prefix has only $k-1$ entries, the $k$ values summed in $T$ include some capped value $\kappa_j$ or the entry $0$. If $\kappa_b$ is among them, replace it by $m$; otherwise replace one of the other capped values or the $0$ by $m$. This gives $k$ of the values summed over in $S$, so $S \ge T + m - M_{\U}$ in every realization. Taking expectations,

$\Delta(\U, \av[1:k-1]) \ge m - \mathbb{E}[M_{\U}]
\ge \Delta(\U, \av'[1:k-1])$.

\emph{It opens a box $i$.} Open $i$ from $(\av[1:k-1], 0)$ as well, and let
$V := \U \setminus \{i\}$. After $v_i$ is observed, both problems continue on
$V$, with observed values $\topop_k(\av[1:k-1] \cup \{v_i\})$ and
$\topop_k(\av'[1:k-1] \cup \{v_i\})$, where the second is coordinatewise
larger. For $V$, \Cref{lem:max} and~\eqref{eq:psi} show that
$\OPT - \Wz$ equals $(\Delta(V, \cdot) - \psi_V(\cdot))^+$, evaluated at the
prefix and the $k$-th best observed value. By the induction hypothesis, and since
$\psi_V$ is nondecreasing, this can only decrease as the observed values
increase. So for every $v_i$, the optimal continuation gains at most as much
from the larger prefix as the continuation by the generalized Weitzman policy. By
\Cref{fact:weitzman}, the latter is the gain in the sum of the top $k$
among the prefix, the entry $0$, $v_i$, and $\kappa_j$ for $j \ne i$. A raised prefix entry
gains only by the amount it exceeds the $k$-th largest of the other values,
so this gain is smaller when the other values are larger. Since
$v_i \ge \kappa_i$, it is at most the gain with $\kappa_i$ in place of $v_i$,
which is $\Wz(\U, (\av'[1:k-1], 0)) - \Wz(\U, (\av[1:k-1], 0))$ in
expectation. Hence
$\OPT(\U, (\av'[1:k-1], 0)) - \OPT(\U, (\av[1:k-1], 0))
\le \Wz(\U, (\av'[1:k-1], 0)) - \Wz(\U, (\av[1:k-1], 0))$,
that is, $\Delta(\U, \av'[1:k-1]) \le \Delta(\U, \av[1:k-1])$.
\end{proof}

\rsLemTauRho*

\begin{proof}
Throughout the proof, $\tau := \tau_1(\U, \av[1:k-1])$ and $\rho := \rho_1(\U, \av[1:k-1])$.
If no optimal policy claims a box closed at any value of $\alpha_k$, then $\tau = -\infty \le \rho$. Otherwise, the first step below shows $\tau \le \rho$, and the second step shows $\rho \le \tau$ when some optimal policy of $\mathbf{P}(\U, (\av[1:k-1], 0))$ claims a box closed with positive probability.

The proof consists of two main steps. In the first step, we show that for any
set of boxes $\U$ and prefix $\av[1:k-1]$, there exists a
threshold $\tau_1(\U, \av[1:k-1])$ such that for the $k$-th best observed value
$\alpha_k > \tau_1(\U, \av[1:k-1])$, no optimal policy for
$\mathbf{P}(\U, \av)$ claims a box closed with positive
probability, and when $\alpha_k \leq \tau_1(\U, \av[1:k-1])$,
$\OPT(\U, \av)
= \OPT\bigl(\U, (\av[1:k-1],\, 0)\bigr)$. In the
second step, we show that if some optimal policy of $\mathbf{P}(\U, (\av[1:k-1], 0))$ claims a box closed with positive probability, then $\tau_1(\U, \av[1:k-1])$ is equal to $\rho_1(\U, \av[1:k-1])$,
and there is an optimal policy that claims a box closed with positive probability
for every value of the $k$-th best observed value $\alpha_k$ below the threshold.

The proof of the first step is by induction over the size of $\U$,
the number of boxes in the problem, simultaneously for all prefixes
$\av[1:k-1]$. Let $\tau_1(\U, \av[1:k-1])$ be the largest value of
$\alpha_k$ such that an optimal policy of
$\mathbf{P}\big(\U, (\av[1:k-1], \alpha_k)\big)$
claims a box closed with positive probability.

If there is a single box, an optimal policy of
$\mathbf{P}(\U, (\av[1:k-1], \tau))$ claims the box closed. Its expected value is at least $\tau$, since otherwise the claimed box would not enter the top $k$, so the optimal utility of $\mathbf{P}(\U, (\av[1:k-1], \tau))$ is equal to
the expected value of the box plus the $k-1$ best observed values. The utility
is equivalent to the scenario where the $k$-th best observed value is zero,
$\mathbf{P}(\U, (\av[1:k-1], 0))$. Using
\Cref{obs:monotone}, this concludes the base case of the induction.

For $|\U| > 1$, fix an optimal policy of
$\mathbf{P}(\U, (\av[1:k-1], \tau))$ that claims a box closed with positive probability. There are two possibilities. If this policy claims
a box closed in the first step, the argument is similar to $|\U| = 1$.
Otherwise, if it starts with opening box $i$ and observing value $v_i$,
designing the optimal policy for the remainder of the boxes is equivalent to
designing the optimal policy for the boxes other than $i$ with observed values
$\topk\big(\av[1:k-1] \cup \{\tau, v_i\}\big)$
(Equality~1).

Depending on the revealed value $v_i$, there are three cases for the
subproblem. If $v_i \le \tau$, the revealed value is at most the smallest
observed value, so it is discarded and we continue with the subproblem on
$\bigl(\U\setminus\{i\}, (\av[1:k-1],\, \tau)\bigr)$. If
$\tau < v_i \le \alpha_{k-1}$, the revealed value exceeds the $k$-th best observed value but not the next one, so it replaces $\tau$ and we continue with the
subproblem on $\bigl(\U\setminus\{i\}, (\av[1:k-1],\, v_i)\bigr)$. Finally, if
$v_i > \alpha_{k-1}$, the revealed value enters the $k-1$ best observed values,
$\alpha_{k-1}$ becomes the $k$-th best observed value, and $\tau$ is discarded;
we continue with the subproblem on
$\bigl(\U\setminus\{i\}, (\topop_{k-1}(\av[1:k-1] \cup \{v_i\}),\, \alpha_{k-1})\bigr)$.
In all three cases the new observed values are
$\topk(\av[1:k-1] \cup \{\tau, v_i\})$, and only the third case changes the
prefix.

We define
\[
\tilde{\tau} := \sup\bigl\{ y \in [0, \alpha_{k-1}] :
\OPT\bigl(\U\setminus\{i\}, (\av[1:k-1], y)\bigr)
= \OPT\bigl(\U\setminus\{i\}, (\av[1:k-1], 0)\bigr) \bigr\}
\]
for the largest value of the $k$-th best observed value up to which the optimal utility of this
subproblem does not change. Since $\U\setminus\{i\}$ has the phase flatness property by the
induction hypothesis, \Cref{lem:max} shows that this set is the closed interval
$[0, \tilde{\tau}]$.

We first show $\tilde{\tau} \ge \tau$. Since the policy fixed above opens box
$i$ first and claims a box closed with positive probability, there is a value
$v_i'$, occurring with positive probability, after which its continuation claims a box closed. By \Cref{obs:graft}, this continuation is an optimal policy of the subproblem reached
after observing $v_i'$.
 If $v_i'$ falls in case~1 or~2, then $v_i' \le \alpha_{k-1}$, so the
    subproblem reached after observing $v_i'$ has boxes $\U\setminus\{i\}$ and
    observed values $(\av[1:k-1], \max\{\tau, v_i'\})$, with the original
    prefix. An optimal policy of this subproblem claims a box closed with
    positive probability, and $\U\setminus\{i\}$ has the phase flatness
    property by the induction hypothesis, so
    \[
      \mathrm{OPT}\bigl(\U\setminus\{i\}, (\av[1:k-1], \max\{\tau, v_i'\})\bigr)
      = \mathrm{OPT}\bigl(\U\setminus\{i\}, (\av[1:k-1], 0)\bigr).
    \]
    Thus $\max\{\tau, v_i'\}$ lies in the set defining $\tilde{\tau}$. By
    \Cref{lem:max} for $\U\setminus\{i\}$, this set is the closed interval
    $[0, \tilde{\tau}]$, so $\tilde{\tau} \ge \max\{\tau, v_i'\} \ge \tau$.
If $v_i'$ falls in case~3, the subproblem has observed values
    $(\av'[1:k-1], \alpha_{k-1})$ with the larger prefix
    $\av'[1:k-1] := \topop_{k-1}(\av[1:k-1] \cup \{v_i'\})$.
    Since an optimal policy of this subproblem claims a box closed and
    $\U\setminus\{i\}$ has the phase flatness property, its optimal
    utility is unchanged when the $k$-th best observed value $\alpha_{k-1}$ is set to
    $0$; by \Cref{lem:max}, this means
    $\psi_{\U\setminus\{i\}}(\alpha_{k-1})
    \le \Delta(\U\setminus\{i\}, \av'[1:k-1])$.
    \Cref{lem:delta} for $\U\setminus\{i\}$ gives
    $\Delta(\U\setminus\{i\}, \av'[1:k-1])
    \le \Delta(\U\setminus\{i\}, \av[1:k-1])$, so
    $\psi_{\U\setminus\{i\}}(\alpha_{k-1})
    \le \Delta(\U\setminus\{i\}, \av[1:k-1])$. By
    \Cref{lem:max} again, the subproblem with prefix
    $\av[1:k-1]$ is flat up to $\alpha_{k-1}$, so
    $\tilde{\tau} = \alpha_{k-1} \ge \tau$.

Note that $\tilde{\tau} \le \alpha_{k-1}$. We split the utility into the two
parts where $v_i \le \tilde{\tau}$ and where $v_i > \tilde{\tau}$ (Equality~2).
If $v_i \le \tilde{\tau}$, then $v_i \le \alpha_{k-1}$, so $v_i$ does not enter
the $k-1$ best observed values and the subproblem has observed values
$(\av[1:k-1], \max\{\tau, v_i\})$ with
$\max\{\tau, v_i\} \le \tilde{\tau}$. By the definition of $\tilde{\tau}$, this
part has optimal utility equal to the subproblem with the $k$-th best observed value $0$
(Equality~3). If $v_i > \tilde{\tau} \ge \tau$, then $\tau$ is the smallest of
the $k+1$ values and drops out, so the subproblem has observed values
$\topk(\av[1:k-1] \cup \{v_i\})$. Using the definition
of $\tilde{\tau}$ once more for the first part, where
$\topk(\av[1:k-1] \cup \{v_i\}) = (\av[1:k-1], v_i)$
with $v_i \le \tilde{\tau}$, the sum of the two parts equals the utility of the
problem given the set of boxes $\U$ and the $k$-th best observed value $0$,
where the first action is opening box $i$, and the rest of the actions follow
an optimal policy for
$\mathbf{P}\big(\U\setminus\{i\}, \topk(\av[1:k-1] \cup \{v_i\})\big)$
(Equality~4). This constructs a policy for
$\mathbf{P}(\U, (\av[1:k-1], 0))$, so its utility is at most
$\OPT(\U, (\av[1:k-1], 0))$ (Inequality~5). By
\Cref{obs:monotone}, the inequality is in fact an equality. This concludes the
first step of the proof.

\begin{align}
\OPT\big(\U, (\av[1:k-1], \tau)\big)
&= -c_i + \mathbb{E}_{v_i \sim F_i}\Big[\OPT\big(\U\setminus\{i\},
   \topk(\av[1:k-1] \cup \{\tau, v_i\})\big)\Big] \tag{1}\\
&= -c_i + \mathbb{E}\Big[\OPT\big(\U\setminus\{i\},
   (\av[1:k-1], \max\{\tau, v_i\})\big) \,\Big|\, v_i \le \tilde{\tau}\Big]
   \cdot \Pr[v_i \le \tilde{\tau}] \nonumber\\
&\quad + \mathbb{E}\Big[\OPT\big(\U\setminus\{i\},
   \topk(\av[1:k-1] \cup \{v_i\})\big) \,\Big|\, v_i > \tilde{\tau}\Big]
   \cdot \Pr[v_i > \tilde{\tau}] \tag{2}\\
&= -c_i + \OPT\big(\U\setminus\{i\}, (\av[1:k-1], 0)\big)
   \cdot \Pr[v_i \le \tilde{\tau}] \nonumber\\
&\quad + \mathbb{E}\Big[\OPT\big(\U\setminus\{i\},
   \topk(\av[1:k-1] \cup \{v_i\})\big) \,\Big|\, v_i > \tilde{\tau}\Big]
   \cdot \Pr[v_i > \tilde{\tau}] \tag{3}\\
&= -c_i + \mathbb{E}_{v_i \sim F_i}\Big[\OPT\big(\U\setminus\{i\},
   \topk(\av[1:k-1] \cup \{v_i\})\big)\Big] \tag{4}\\
&\le \OPT\big(\U, (\av[1:k-1], 0)\big). \tag{5}
\end{align}

Equalities~(1)--(4) and Inequality~(5) give
$\OPT\big(\U, (\av[1:k-1], \tau)\big)
\le \OPT\big(\U, (\av[1:k-1], 0)\big)$, and the reverse
inequality holds by \Cref{obs:monotone}, so the two are equal. By \Cref{obs:monotone}
again, for every $\alpha_k \in [0, \tau]$,
\[
\OPT\big(\U, (\av[1:k-1], 0)\big)
\le \OPT(\U, \av)
\le \OPT\big(\U, (\av[1:k-1], \tau)\big)
= \OPT\big(\U, (\av[1:k-1], 0)\big).
\]
Since every $\alpha_k$ at which some optimal policy claims a box closed is at most
$\tau$, $\U$ has the phase flatness property. Together with
\Cref{lem:delta} for $\U$, whose proof uses only the induction
hypothesis for smaller sets of boxes, this completes the induction and the
first step.

\medskip

Recall that
\[
\rho = \max\bigl\{ x \in [0, \alpha_{k-1}] :
\OPT\bigl(\U, (\av[1:k-1], x)\bigr)
= \OPT\bigl(\U, (\av[1:k-1], 0)\bigr) \bigr\}.
\]
Since $\U$ has the phase flatness property by the first step,
\Cref{lem:max} shows that this set is the closed interval $[0, \rho]$.
We show $\tau \le \rho$, and $\tau = \rho$ if some optimal policy of $\mathbf{P}(\U, (\av[1:k-1], 0))$ claims a box closed with positive probability.

First, $\tau \le \rho$: by the first step,
$\OPT\bigl(\U, (\av[1:k-1], \tau)\bigr)
= \OPT\bigl(\U, (\av[1:k-1], 0)\bigr)$, so $\tau$
belongs to the set above; if no optimal policy claims a box closed at any value, $\tau = -\infty$. Second, suppose that some optimal policy of $\mathbf{P}(\U, (\av[1:k-1], 0))$ claims a box closed with positive probability; we show $\rho \le \tau$. Let $\pi^\ast$ be an optimal policy of
$\mathbf{P}\bigl(\U, (\av[1:k-1], 0)\bigr)$ that claims a box closed with positive probability, which exists by assumption, and fix
$x \in [0, \rho]$. Run $\pi^\ast$ on
$\mathbf{P}\bigl(\U, (\av[1:k-1], x)\bigr)$, taking the same
action at every history. A policy's actions depend only on the observed
history, and the boxes' value distributions do not involve the observed values, so the realization paths of $\pi^\ast$ and their probabilities are the
same in both problems; only the collected values can differ, and on every path
they are weakly larger with the $k$-th best observed value $x$ than with $0$. Hence the
utility of $\pi^\ast$ in
$\mathbf{P}\bigl(\U, (\av[1:k-1], x)\bigr)$ is at least
$\OPT\bigl(\U, (\av[1:k-1], 0)\bigr)
= \OPT\bigl(\U, (\av[1:k-1], x)\bigr)$, where the
equality holds because $x \le \rho$. So $\pi^\ast$ is optimal for
$\mathbf{P}\bigl(\U, (\av[1:k-1], x)\bigr)$. It still claims a box closed with positive probability: the paths on which it claims a box closed
are unchanged, and on each such path the claimed box still enters the top $k$.
Otherwise the utility on that path would be strictly larger than with last
observed value $0$, and since these paths have positive probability, the
utility of $\pi^\ast$ would be strictly larger than
$\OPT\bigl(\U, (\av[1:k-1], x)\bigr)$, a contradiction.

Therefore $\tau = \rho$ under this assumption. Moreover, the argument shows that for every value of the $k$-th best observed value $\alpha_k \in [0, \tau]$ there is an optimal policy of
$\mathbf{P}(\U, \av)$ that claims a box closed with positive
probability, namely $\pi^\ast$, while for $\alpha_k > \tau$ no optimal policy
uses one, by the definition of $\tau$. This concludes the proof.
\end{proof}

\rsCorThresholdForm*

\begin{proof}
The equality $\tau_1(\U, \av[1:k-1]) = \rho_1(\U, \av[1:k-1])$ is
\Cref{lem:tau-rho}, under the hypothesis. The formula for $\rho_1$ follows from
\Cref{lem:max} together with the continuity and monotonicity of
$\psi_{\U}$, and it holds for every prefix. For the monotonicity claim, $\Delta(\U, \av[1:k-1]) \ge \Delta(\U, \av'[1:k-1])$ by \Cref{lem:delta}, so the formula gives $\rho_1(\U, \av[1:k-1]) \ge \min\{\rho_1(\U, \av'[1:k-1]), \alpha_{k-1}\}$. Hence $\tau_1(\U, \av[1:k-1]) = \rho_1(\U, \av[1:k-1]) \ge \min\{\rho_1(\U, \av'[1:k-1]), \alpha_{k-1}\} \ge \min\{\tau_1(\U, \av'[1:k-1]), \alpha_{k-1}\}$, where the last step uses $\tau_1 \le \rho_1$ from \Cref{lem:tau-rho}, which needs no hypothesis on $\av'[1:k-1]$.
\end{proof}

\rsThmTwoPhase*

\begin{proof}
For each set of boxes $\U$ and sorted prefix $\av[1:k-1]$,
fix an optimal first action $A_0(\U, \av[1:k-1])$ of the zero
problem $\mathbf{P}(\U, (\av[1:k-1], 0))$. Define
$\pi^*$ at a state $(\U, \av)$ as follows: if
$\alpha_k > \tau$, follow the generalized Weitzman policy from $(\U, \av)$
on; otherwise take the action $A_0(\U, \av[1:k-1])$. If
$\alpha_k \le \tau$, then also $0 \le \tau$, so $\pi^*$ takes the same
action $A_0(\U, \av[1:k-1])$ at
$(\U, (\av[1:k-1], 0))$, as the first bullet requires. The
generalized Weitzman policy never claims a box closed, which gives the second bullet. It
remains to show that $\pi^*$ is optimal from every state, which we do
by induction on $|\U|$. For $\U = \emptyset$ the only action
is to stop, which is optimal.

If $\alpha_k > \tau$, no optimal policy of
$\mathbf{P}(\U, \av)$ claims a box closed with positive probability, so by
\Cref{lem:max},
$\OPT(\U, \av)
= \Wz(\U, \av)$, which the generalized Weitzman policy attains by \Cref{fact:weitzman}.

If $\alpha_k \le \tau$, then
$\OPT(\U, \av)
= \OPT(\U, (\av[1:k-1], 0))$ since $\alpha_k \le \tau \le \rho$ (\Cref{lem:tau-rho}). Let $a = A_0(\U, \av[1:k-1])$. If $a$ stops, its
utility at $\av$ is at least its utility at
$(\av[1:k-1], 0)$, since the observed values are coordinatewise
larger; the same holds if $a$ claims a box $b$ closed, whose utility at
$\av$ is $\sum_{l=1}^{k-1} \alpha_l + \max\{\alpha_k, \mathbb{E}[v_b]\}$.
If $a$ opens a box $j$, then for every revealed value $v_j$, the state reached
from $\av$ is coordinatewise at least the state reached from
$(\av[1:k-1], 0)$. By the induction hypothesis and
\Cref{obs:monotone}, continuing with $\pi^*$ from the former state yields
at least the optimal continuation of the zero problem from the latter. In all
cases, taking $a$ and then following $\pi^*$ attains at least
$\OPT(\U, (\av[1:k-1], 0))
= \OPT(\U, \av)$, so $\pi^*$ is optimal from
$(\U, \av)$.
\end{proof}

\rsCorAlg*

\begin{proof}
At every state, $\pi^*$ first compares $\alpha_k$ with $\tau$, and so does
\Cref{alg:two-phase}, after every opened box. Once $\alpha_k > \tau$, both
switch to the generalized Weitzman policy and follow it for the rest of the
run. While $\alpha_k \le \tau$, $\pi^*$ takes the action $A_0$ of the zero
problem. As long as the prefix is unchanged, the zero problem after opening
$i_1, \dots, i_j$ is
$\mathbf{P}(\U \setminus \{i_1, \dots, i_j\}, (\av[1:k-1], 0))$, whatever the
revealed values. So this action is to open $i_{j+1}$, or to claim $i^*$ closed
once the order is exhausted, which is exactly what the algorithm does. When
the prefix changes, both recompute from the new prefix.
\end{proof}

\end{document}